\documentclass[12pt]{article}
\usepackage{heck}
 \usepackage[utf8]{inputenc}
 
\usepackage{graphicx}
\usepackage{amsmath,amssymb}
\usepackage{CJK}
\usepackage{hyperref}
\usepackage{bm}
\usepackage{tikz}
\usepackage{cite}

\usepackage{enumitem}
\setlist{  
  listparindent=\parindent,
  parsep=0pt,
}

\graphicspath{{./Figures/}}

\usetikzlibrary{cd,arrows.meta,positioning}

\def\bbH{\mathbb{H}}

\def\bCA{\overline{\cal A}}

\def\CA{{\cal A}}

\def\CD{{\cal D}}

\def\CT{{\cal T}}

\newcommand{\bC}{\ensuremath{\mathbb{C}}}
\newcommand{\bR}{\ensuremath{\mathbb{R}}}

\newcommand{\bZ}{\ensuremath{\mathbb{Z}}}

\newcommand{\CN}{\ensuremath{\mathcal{N}}}

\def\SO{\mathrm{SO}}
\def\SU{\mathrm{SU}}
\def\U{\mathrm{U}}
\def\SL{\mathrm{SL}}
\def\PSL{\mathrm{PSL}}

\def\be#1\ee{\begin{align}\begin{split}#1\end{split}\end{align}}
\def\beq#1\eeq{\begin{align}\begin{split}#1\end{split}\end{align}}

\def\bhbar{\tilde{\hbar}}
\newcommand{\balpha}{\bar{\alpha}}
\newcommand{\btau}{\overline{\tau}}
\newcommand{\xbar}{\overline{x}}
\newcommand{\zbar}{\overline{z}}
\newcommand{\ztil}{\tilde{z}}

\begin{document}
\begin{CJK*}{UTF8}{min}

\preprint{RIKEN-iTHEMS-Report-26}

\title{Komaba Lectures on Chern-Simons \\ \medskip Theory with Complex Gauge Groups}

\authors{\centerline{Masahito Yamazaki (山崎雅人)}}

\date{\today}

\institution{UTokyo}{\centerline{Department of Physics, University of Tokyo, Tokyo 113-0033, Japan}}

\institution{IPMU}{\centerline{Kavli Institute for Physics and Mathematics of the Universe (Kavli IPMU), UTIAS,}\cr\centerline{University of Tokyo, Chiba 277-8583, Japan}}

\institution{TSQS}{\centerline{Trans-Scale Quantum Science Institute, University of Tokyo, Tokyo 113-0033, Japan}}

\institution{iTHEMS}{\centerline{Center for Interdisciplinary Theoretical and Mathematical Sciences (iTHEMS), RIKEN,}\cr\centerline{Saitama 351-0198, Japan}}

\abstract{This is a pedagogical introduction to the subject of the three-dimensional Chern-Simons theory with complex gauge groups, without assuming any prior familiarity with the subject. We explain from scratch the classical and quantum aspects of the theory, highlighting the role of the integration contours in the path integral. We also briefly comment on several related topics, such as the Kapustin-Witten equation, 4d $\mathcal{N}=4$ supersymmetric Yang-Mills theory, the 3d--3d correspondence, Teichm\"uller and Virasoro TQFTs, and the 4d Chern-Simons theory.
This is a write-up of the lectures for the mathematical physics summer school, Komaba, University of Tokyo, August 2018.}

\pagenumbering{Alph}
\begin{titlepage}
\maketitle
\thispagestyle{empty}
\end{titlepage}
\pagenumbering{arabic}

\tableofcontents

\section{Lecture 0: Introduction and Motivation} \label{sec.intro}

The goal of these lectures is to introduce the reader to the 
rich subject of ``Chern-Simons theory with non-compact gauge groups.''\footnote{For Japanese-proficient readers, the videos for the lectures are available at \url{https://www.youtube.com/watch?v=sfJo4NPrNOI&list=PLqgD11rbhHmlg8BxeK4dKxjWvDfeTsQov}.
I also recommend my review \cite{Yamazaki:2017cqu} (in Japanese) and my book \cite{Yamazaki:2026zfh} (an English translation of the Japanese book published in 2015), which deal with closely related materials from different viewpoints.} 
We assume only basic knowledge of quantum field theory,
and we do not assume any knowledge of supersymmetry, for example. I hope the lectures are accessible to a wide readership interested in this topic.\footnote{The summer school where the lectures took place was intended for a very broad audience: undergraduate students, graduate students, teachers, professionals in various disciplines, and anybody interested in mathematical physics. Here I need to assume some basic familiarity with gauge theories, such as the concepts of gauge fields and gauge groups.}

As discussed in other lectures in this summer school, the Chern-Simons (CS) theory is an example of a 
topological quantum field theory (TQFT), a quantum field theory that depends only on the topology of the manifold and hence is independent of the choice of the metric.
The study of the CS theory has a long history. For example,
the linking invariant discussed by Carl F.\ Gau\ss\ in the 19th century can be realized by an Abelian Chern-Simons theory, and can be regarded as one of the earliest examples of link invariants in the literature.
Over the past several decades, the CS theory has played a prominent role in
a broad range of topics in several disciplines, such as high energy physics, condensed matter physics, cosmology, quantum information, and many areas of mathematics.

Since CS theory is an example of a gauge theory, we need to specify the
gauge group $G$ in order to specify the theory. In most studies of the Chern-Simons theory
(and in fact in almost all studies of gauge theories in general),
the gauge group is taken to be compact, such as $\SU(2)$.\footnote{$\SU(2)$ as a group manifold is $S^3$,
which is compact and has finite volume.}

In these lectures we discuss a variant of the CS theory where the gauge group is 
taken to be non-compact \cite{Witten:1989ip}. For example, we can take the gauge group $G$ to be
$\SL(2, \mathbb{R})$ or $\SL(2,\bC)$.\footnote{The group $\SL(2,\mathbb{C})$ is a double cover of $\PSL(2, \mathbb{C})\simeq \SO^{+}(3,1)$, the identity component of the four-dimensional Lorentz group. Since there are boosts with arbitrary real rapidity, the group is non-compact and has infinite volume. It is useful to keep this example in mind as a source of intuition for non-compact groups.}

The non-compactness of the gauge group has important consequences,
and the theories come with subtleties and complications.
While much less is known about these theories, we already know that
there are surprising connections with
many different topics in physics and mathematics, many of which have been studied only recently.

Before coming to the detailed discussion of the theory, let me first spell out several motivations for studying the 
CS theory with non-compact gauge groups.\footnote{This hopefully gives readers extra motivations to tackle the subject. There is no need to dwell on details here.}

\begin{itemize}[wide, labelwidth=!, labelindent=10pt]
\item The three-dimensional pure quantum gravity can be (at least semiclassically) 
reformulated as CS theory with non-compact gauge groups \cite{Achucarro:1987vz,Witten:1988hc}. For example, the gauge group is $\SL(2, \bC)$ ($\SL(2,\bR)\times \SL(2, \bR)$) for a Euclidean (Lorentzian) signature spacetime with a negative cosmological constant. More generally,
CS theories with gauge groups $\SL(N, \bR)$ and $\SL(N, \bC)$ are studied in the context of higher-spin gravity,
where in addition to the spin-$2$ graviton we have higher-spin fields, with spins $3, \ldots, N$ \cite{Blencowe:1988gj,Bergshoeff:1989ns}.

\item The volume conjecture \cite{MurakamiMurakami,MMOTY} in mathematics
proposes a curious relation between knot invariants (such as the colored Jones polynomial, which is associated with the gauge group
$\SU(2)$) and the hyperbolic volume of the knot complement (more precisely, its complexification by the Chern-Simons invariant).
This relation can be explained by complex Chern-Simons theory.\footnote{At the semiclassical level
the story works well \cite{Gukov:2003na}, except that there are some subtleties associated with the choice of the integration contour, which are not yet completely resolved \cite{Witten:2010cx}.}

\item The general expectation from the theory of ``resurgence'' (see %
e.g.\ \cite{MR3526111,Aniceto:2018bis} for reviews)
is that the asymptotic growth of the perturbative expansions
around a classical saddle point in Chern-Simons theory with {\it compact} gauge groups 
is correlated with (in general {\it complex}) saddle points for the {\it complexified} CS theory (see e.g.\ \cite{MR2501849,Gukov:2016njj,Gang:2017hbs}).
This means that a full understanding of compact group CS theory requires
analytic continuation into complex gauge groups.\footnote{This point is related to the comment on the volume conjecture above.} 

\item 
Consider the 6d $(2,0)$ theory of type $A_{N-1}$ on $X_3\times M$, where $X_3$ and $M$ are 3-manifolds. When we shrink $X_3$ (for example a squashed three-sphere $S^3_b$), we obtain the Chern-Simons theory with complex gauge group $\SL(N, \bC)$ on $M$. %
Since 6d $(2,0)$ theory arises from string theory, we can now say that 
complex Chern-Simons theory is part of string/M-theory. When we instead shrink $M$,
we obtain a three-dimensional theory with $\mathcal{N}=2$ supersymmetry on $X_3$,
and this implies a surprising relation between the 3d complex pure Chern-Simons theory
and the 3d $\mathcal{N}=2$ supersymmetric gauge theory. Such a relation is known as the 3d--3d correspondence (see \cite{Terashima:2011qi,Terashima:2011xe,Dimofte:2011jd,Dimofte:2011ju,Dimofte:2011py,Cecotti:2011iy} for early references on the subject).

\item Chern-Simons theory on a certain ``integration contour'' (a term to be explained later) is closely related to
the so-called Teichm\"uller TQFT, which can be regarded as a three-dimensional counterpart of the quantum Teichm\"uller theory for two-manifolds. One quick way to anticipate this relation is
to note that in the Hamiltonian quantization of the 3d $\PSL(2, \mathbb{R})$ CS theory,
the phase space of the theory along a spatial 2-manifold is the
moduli space of flat $\PSL(2, \mathbb{R})$ connections. One of the connected components of this moduli space is the Teichm{\" u}ller space. Quantization of the Teichm\"uller  space is in turn closely related to the quantum Liouville theory and the Virasoro conformal blocks. More recently, this viewpoint led to the Virasoro TQFT, which has been proposed as an exact description of three-dimensional quantum gravity with a negative cosmological constant at fixed topology \cite{Collier:2023fwi,Collier:2024mgv}.

\end{itemize}

Finally, let us make a cautionary remark on the terminology.
In the literature several different names have been used
for our theories,
such as ``CS theory with complex gauge groups'',
``analytic continuation of CS theory'', ``Teichm\"uller/Virasoro TQFT'' etc.
As I will explain later, these names actually refer to different theories,
and it is important to distinguish them.
For the moment, however, we disregard the 
differences and use the term ``complex CS theory''.

The rest of these lectures is organized as follows.
In Lecture 1 (section \ref{sec.Lec1}) we discuss the classical aspects of the CS theory with compact and complex gauge groups, and its relation with three-dimensional gravity and hyperbolic geometry.
In Lecture 2 (section \ref{sec.Lec2}) we turn to the quantum aspects, and explain the important role played by the choice of the integration contour of the path integral; this leads us to the Kapustin-Witten equations.
In Lecture 3 (section \ref{sec.Lec3}) we explain that the 3d CS theory arises on the boundary of the topologically-twisted 4d $\mathcal{N}=4$ supersymmetric Yang-Mills theory.
In Lecture 4 (section \ref{sec.Lec4}) we briefly comment on more advanced topics: the realization from the 6d $(2,0)$ theory,
the 3d--3d correspondence, Teichm\"uller and Virasoro TQFTs, and the 4d CS theory.
In appendix \ref{app.integrals} we explain the finite-dimensional analogues of the integration contours and the Lefschetz thimbles,
which form the basis of the discussion in Lecture 2.

\section{Lecture 1: Classical Aspects} \label{sec.Lec1}

In this lecture we discuss Chern-Simons theory. 
This is a quantum field theory and of course contains interesting quantum corrections.
It is best, however, to first understand the classical theory in detail, before coming to complicated quantum corrections.

\subsection{Chern-Simons Theory with Compact Gauge Groups}\label{subsection.compact}

Before coming to complex Chern-Simons theory, let us start with the more standard Chern-Simons theory associated with a compact gauge group $G$ \cite{Witten:1988hf}.  Here the gauge group $G$ can be non-Abelian, for example $\SU(2)$. We denote the Lie algebra of $G$ by $\mathfrak{g}$.

For a physicist, one of the best ways to specify a theory is to write down its Lagrangian.
The Lagrangian, as defined on a closed oriented 3-manifold $M$, is given by
\begin{align}
\begin{split}
L_{\rm CS}[A]& =\frac{k}{4\pi }\int_M \textrm{Tr}\left(A \wedge dA+\frac{2}{3}
A\wedge A\wedge A\right)
\\
& =\frac{k}{8\pi }\int_M \epsilon^{ijk} \textrm{Tr}\left(A_i \left(\partial_j A_k-\partial_k A_j\right)+\frac{2}{3}
A_i [A_j, A_k] \right)\;.
\label{LCS_new}
\end{split}
\end{align}
Here $A$ is a gauge field, namely a connection on a principal $G$-bundle $E\to M$; in a local trivialization it is represented by a $\mathfrak{g}$-valued one-form. The connection itself is not a one-form, but the difference of two connections is an element of $\Omega^1(M, \textrm{ad}\, E)$, the one-forms valued in the adjoint bundle. (Accordingly, the fluctuation around a background connection in Lecture 2 is an adjoint-valued one-form, on which the covariant exterior derivative acts.) In the second line, we have chosen a local coordinate system $\{x_1, x_2, x_3\}$ on $M$ to write $A=\sum_{i=1}^3 A_i dx_i$, and $\epsilon^{ijk}$ is a totally anti-symmetric tensor with $\epsilon^{123}=1$.
The trace $\textrm{Tr}$ is the non-degenerate $\mathfrak{g}$-invariant quadratic form on $\mathfrak{g}$, and (as the notation suggests) can be regarded as a trace when we regard the elements of the Lie algebra $\mathfrak{g}$ as matrices.
Here and in the following we choose the Euclidean signature for the 3-manifold $M$.

The partition function of the theory is defined by the path-integral
\beq
Z[M] = \int \mathcal{D} A\,\,\, e^{i L_{\rm CS}[A]} \;,
\label{Z_CS}
\eeq
where $\mathcal{D} A$ is the path-integral measure for the gauge field.
While the path integral is unfortunately not defined rigorously in mathematics,
it has been used by physicists for a long time and gives valuable insights which are hard to obtain otherwise.

One peculiar feature of the Lagrangian \eqref{LCS_new} is that it involves the gauge field $A$ directly, 
and this makes it non-trivial to see if the Lagrangian is consistent with the gauge transformation 
\begin{align}
A\to g^{-1} A g+ g^{-1} dg \;.
\label{A_gauge}
\end{align}
By contrast the Lagrangian of the standard Yang-Mills theory 
\begin{align}
L_{\rm YM}[A]& = -\frac{1}{4g_{\rm YM}^2} \int \textrm{Tr} (F_{\mu \nu} F^{\mu\nu} )
\end{align}
 is given in terms of the field strength $F=dA+ A\wedge A$.
Since the field strength transforms under the gauge transformation \eqref{A_gauge} as
\begin{align}
 F\to g^{-1} F g\;,
\end{align}
we can use the cyclicity of the trace to see that
the Lagrangian is manifestly invariant under the gauge transformation.

Fortunately, we find that the exponentiated Lagrangian $\exp(i L_{\rm CS}[A])$,
rather than the Lagrangian itself, is invariant  under the gauge transformation if the coefficient $k$ is quantized to be an integer: $k\in \mathbb{Z}$. 
Since the Lagrangian is always exponentiated inside the path-integral \eqref{Z_CS},
this is enough for the consistency of the theory.

It is easy to see this for an infinitesimal gauge transformation 
$\delta A= [A, \chi]+ d\chi$,
where $\chi$ is a zero-form (function).
Indeed, under such a transformation we have
\begin{align}
\begin{split}
\delta L_{\rm CS}[A]& =\frac{k}{2\pi }\int_M \textrm{Tr}\left(\delta A \wedge (dA+A\wedge A) \right)
\\
& =\frac{k}{2\pi }\int_M \textrm{Tr}\left( [A, \chi] \wedge  (dA+A\wedge A)+ d\chi \wedge  (dA+A\wedge A) \right)\;.
\end{split}
\label{check1}
\end{align}
In the second term we can integrate by parts: since $M$ is closed, we can move the derivative of $\chi$ to 
act on $dA+A\wedge A$, to get $d(dA+A\wedge A)=dA\wedge A-A\wedge dA$ (recall that $d^2=0$, and that we get a minus sign when
$d$ jumps over a one-form in the Leibniz rule).
We therefore get 
\begin{align}
\begin{split}
\delta L_{\rm CS}[A]& =\frac{k}{2\pi }\int_M \textrm{Tr}\left( [A, \chi]\wedge  (dA+A\wedge A) -  \chi  (dA\wedge A-A\wedge dA)\right) \\
& =\frac{k}{2\pi }\int_M \textrm{Tr}\left( A \chi\wedge  (dA+A\wedge A)-\chi A\wedge  (dA+A\wedge A) -  \chi  (dA\wedge A-A\wedge dA)\right)
\;.
\end{split}
\label{check2}
\end{align}
This vanishes thanks to the cyclicity of the trace.

While this computation ensures that the action is invariant under any gauge transformation connected to the identity, 
there are still gauge transformations not smoothly connected  to the identity. In physics these are called large gauge transformations.
To see the invariance under such a gauge transformation, we can use the following trick.\footnote{Another approach is to apply the finite gauge transformation \eqref{A_gauge} to the Lagrangian. Readers are encouraged to do this computation and discuss the quantization condition for the level $k$ in this way.}

Suppose that the 3-manifold $M$ is a boundary of a four-manifold $N$, and that we can extend the gauge field $A$
into the full four-manifold $N$.\footnote{This is always possible. For simply-connected $G$ such as $\SU(N)$, a principal $G$-bundle over a 3-manifold is trivial, and the existence of $N$ follows from the fact that every closed oriented 3-manifold bounds a compact oriented 4-manifold, namely that the three-dimensional oriented cobordism group vanishes: $\Omega_3^{\rm SO}=0$.}
We can now use Stokes' theorem to obtain\footnote{Historically, Chern and Simons arrived at the Chern-Simons three-form by 
solving the condition that its derivative gives the characteristic class $\textrm{Tr}\left(F \wedge F \right)$ \cite{MR0353327}.}
\begin{align}
\begin{split}
L_{\rm CS}[A]& =\frac{k}{4\pi }\int_{M=\partial N} \textrm{Tr}\left(A \wedge dA+\frac{2}{3}
A\wedge A\wedge A\right) \\
&=\frac{k}{4\pi }\int_{N}  d \,\textrm{Tr}\left(A \wedge dA+\frac{2}{3}
A\wedge A\wedge A\right)\\
&=\frac{k}{4\pi }\int_{N} \textrm{Tr}\left(F \wedge F \right) \;.
\end{split}
\label{AtoF}
\end{align}
The final expression is written in terms of the gauge-invariant field strength $F$ and is manifestly invariant under the gauge transformation.

\begin{figure}[htbp]
\centering
\includegraphics[scale=0.6]{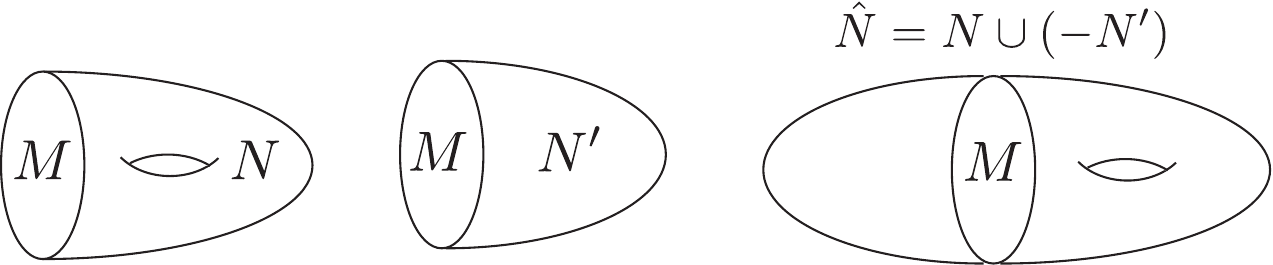}
\caption{Two 4-manifolds $N$ and $N'$ have the same 3-manifold $M$ as their boundary. We can combine $N$ and $N'$ into a single closed 4-manifold $\hat{N}=N\cup (-N')$, where $(-N')$ denotes $N'$ with its orientation reversed.}
\label{fig.MN}
\end{figure}

The caveat is that the answer now depends on a choice of the four-manifold $N$. The potential ambiguity comes when there are two four-manifolds $N$ and $N'$, both having $M$ as their boundary: $M=\partial N=\partial N'$. In this situation, we can glue $N$ and $-N'$ ($N'$ with the opposite orientation)
along the boundary $M$ to obtain a {\it closed} four-manifold $\hat{N }=N\cup (-N')$ (see Figure \ref{fig.MN}),
and the ambiguity can be computed as
\begin{align}
\begin{split}
\frac{k}{4\pi }\int_{N} \textrm{Tr}\left(F \wedge F \right) - \frac{k}{4\pi }\int_{N'} \textrm{Tr}\left(F \wedge F \right)
=\frac{k}{4\pi }\int_{\hat{N}} \textrm{Tr}\left(F \wedge F \right) \;.
\end{split}
\end{align}

It turns out that for a closed four-manifold this quantity is quantized in units of $2\pi$, as long as $k$ is an integer.
Here and below we take $G=\SU(N)$, with $\textrm{Tr}$ the trace in the fundamental representation (with the sign fixed as in \eqref{TrTT}).
With this normalization, the four-form $\textrm{Tr}\left(F \wedge F \right) / (8\pi^2)$ represents, up to a sign, an integral characteristic class, namely the second Chern class $c_2$ of the associated rank-$N$ vector bundle. As is known from the Chern-Weil construction of characteristic classes (see e.g.\ the textbook \cite{MR2001829}), its integral over a closed oriented four-manifold is therefore always an integer.\footnote{For other gauge groups, the corresponding statement holds once the invariant form $\textrm{Tr}$ is normalized appropriately.}
This verifies that the exponentiated action
$\exp(iL_{\rm CS}[A])$ is indeed invariant under a large gauge transformation.

The integer parameter $k$ is known as the {\it level} of the Chern-Simons theory.
This is an overall multiplicative factor in the action,
and hence plays the role of the inverse Planck constant $\hbar$ of the theory:
\be
\frac{1}{\hbar}=\frac{k}{4\pi } \;.
\label{hbark}
\ee 
In particular the semi-classical limit $\hbar\to 0$ corresponds to the limit of large level $k\to \infty$.\footnote{This is somewhat reminiscent of the hydrogen atom, where Bohr's correspondence principle with classical physics holds
in the limit of large principal quantum number $n$ (with energy spectrum $E_n\sim -1/n^2$).
It should be kept in mind, however, that the level $k$ is needed to specify the theory itself,
and this analogy is only partial and could be misleading in many other aspects.}

Some readers might be bothered by the fact that our Planck constant 
$\hbar$ is not really a continuous parameter since $k$ is quantized. 
If we wish to make the level a genuinely continuous parameter,
we need to consider an analytic continuation of the gauge group, as we shall discuss below.
One can take this as a small indication that an analytic continuation is needed for a better understanding of the theory with compact gauge groups.

In the classical limit, the dominant contribution to the path-integral comes from the solutions to the classical equations of motion. In our case we obtain the condition that the field strength vanishes:
\beq
\frac{\delta L_{\rm CS}[A]}{\delta A}=0 \longrightarrow
F=dA+A\wedge A=0 \;.
\label{CS_eom}
\eeq
This equation is also known as the flat connection equation.

In any local patch of the 3-manifold, this equation implies that the gauge field is pure gauge, namely 
the gauge field can be brought to the trivial gauge field $A=0$ by a suitable gauge transformation: $A=g^{-1} dg$.\footnote{The simplest example of this is the case of the Abelian gauge group $G=\U(1)$.
One then has $F=dA=0$, namely $A$ is closed, and the Poincar\'{e} lemma states that any such $A$ is also exact, $A=d\lambda$, and hence is trivial up to a gauge transformation, at least inside an open ball.} We can then move to a neighboring patch by applying a suitable gauge transformation, say $h$.
The gauge transformation of the pure gauge field is also pure gauge, namely after the $h$-gauge transformation $A=g^{-1} dg$ is mapped to  $h^{-1} A h + h^{-1} dh=h^{-1}g^{-1} (dg) h +h^{-1} dh= (gh)^{-1} d(gh)$. Continuing this to other neighboring patches, 
one might conclude that the only classical solution is the trivial connection.

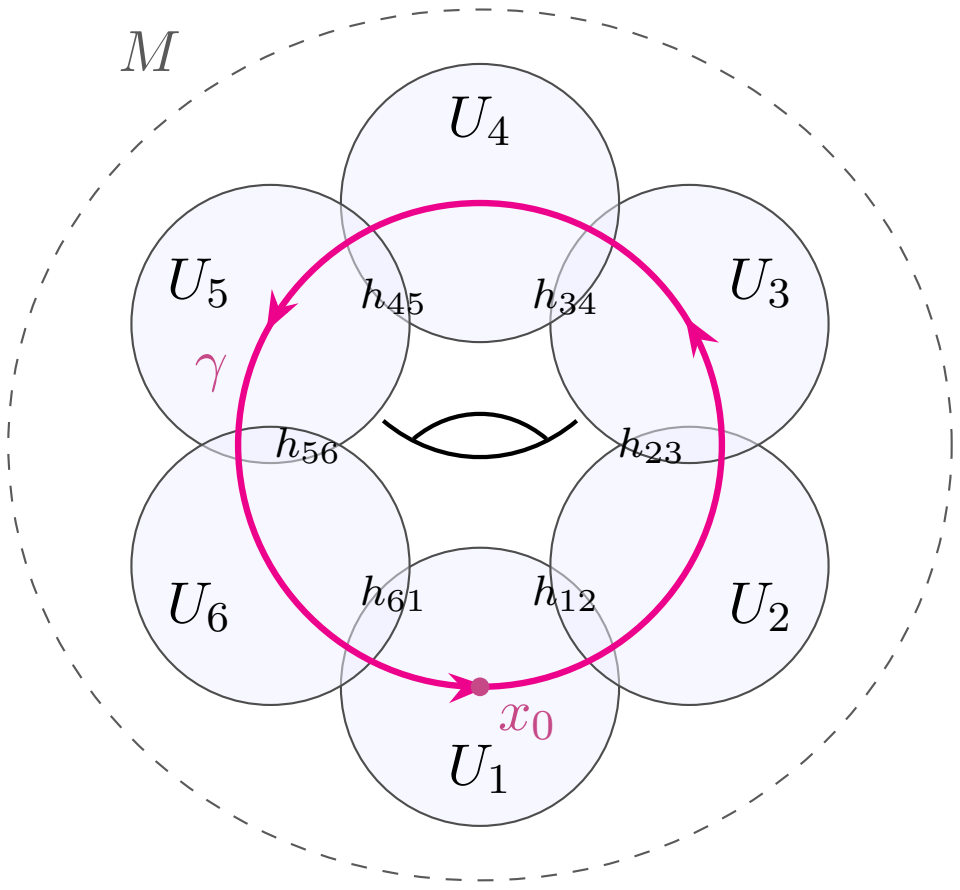
\begin{figure}[htbp]
\centering
\begin{tikzpicture}[scale=0.8, every node/.style={font=\small}]
\draw[dashed, gray!70!black] (0,0) ellipse (3.9cm and 3.6cm);
\node[gray!70!black] at (130:4.25) {$M$};
\draw[thick] (-0.8,0.2) to[bend right=40] (0.8,0.2);
\draw[thick] (-0.55,0.05) to[bend left=40] (0.55,0.05);
\foreach \a/\i in {270/1, 330/2, 30/3, 90/4, 150/5, 210/6} {
  \draw[gray!60!black, fill=blue!6, fill opacity=0.5] (\a:2) circle (1.15);
  \node at (\a:2.68) {$U_{\i}$};
}
\foreach \a/\l in {300/{12}, 0/{23}, 60/{34}, 120/{45}, 180/{56}, 240/{61}} {
  \node[font=\scriptsize] at (\a:1.42) {$h_{\l}$};
}
\draw[very thick, magenta] (0,0) circle (2);
\foreach \a in {0, 120, 240} {
  \draw[very thick, magenta, -{Stealth[length=2.6mm]}] (\a+268:2) arc (\a+268:\a+272:2);
}
\node[magenta!80!black] at (165:2.3) {$\gamma$};
\fill[magenta!80!black] (270:2) circle (2.2pt);
\node[magenta!80!black, below right=-1pt] at (270:2) {$x_0$};
\end{tikzpicture}
\caption{Monodromy of a flat connection (schematic). A non-contractible cycle $\gamma$ in $M$, starting and ending at the base point $x_0$, is covered by local patches $U_1, \dots, U_6$. In each patch the flat connection is pure gauge, $A=g_i^{-1} dg_i$, and neighboring patches are related by gauge transformations $h_{i\, i+1}$ on their overlaps, $g_{i+1}=g_i h_{i\, i+1}$. After going around $\gamma$ and coming back to $U_1$, the accumulated gauge transformation $h_{12} h_{23} \cdots h_{61}$ need not be trivial: this is the monodromy $M_{[\gamma]}$.}
\label{fig.monodromy}
\end{figure}

This is, however, not true globally on the 3-manifold $M$. 
Suppose that the 3-manifold $M$ has a non-contractible one-cycle, namely
that the fundamental group $\pi_1(M)$ is non-trivial.
When we continue going between different patches as before,
we might come back to the original coordinate patch along a non-contractible cycle (Figure \ref{fig.monodromy}).
The gauge field we started with and the gauge field we obtained after going around the non-contractible cycle
are related by a gauge transformation, which in general is non-trivial.

This shows that the non-trivial flat connections are specified by 
a monodromy element $M_{\gamma}$ of $G$ for each non-contractible cycle $\gamma$ of $M$.
Since $M_{\gamma}$ should be trivial for a contractible cycle, $M_{\gamma}$ depends only 
on the homotopy class $[\gamma]$ in the fundamental group $\pi_1(M)$, and we thus use the notation $M_{[\gamma]}$. 
Moreover, when we concatenate two paths $\gamma, \gamma'$ as $[\gamma] \cdot  [\gamma']=[\gamma \cdot  \gamma']$,
the corresponding group elements multiply: $M_{[\gamma]} \cdot M_{[\gamma']}=M_{[\gamma\cdot \gamma']}$.
This means that the monodromies $M_{[\gamma]}$ give the 
so-called monodromy representation of the fundamental group,
and the moduli space of flat connections is given by
\be
\mathcal{M}_{\rm flat}(M)=\textrm{Hom}( \pi_1(M), G) / \{ \textrm{conjugation by $G$}\} \;.
\label{Mflat}
\ee
Here we divided by conjugation by the gauge group $G$, since we still have a residual gauge transformation 
which simultaneously conjugates all the monodromies by an element of $G$.
Note that the moduli space of classical solutions \eqref{Mflat} identified above 
depends only on the fundamental group $\pi_1(M)$ of $M$, and no other data of $M$. 

We can be more explicit about the monodromy element. This can be obtained by solving the 
parallel transport equation along a closed path $\gamma$,
and the result is given by the path-ordered exponential:\footnote{When expanded in powers of $A$, this gives an iterated integral in the sense of K.-T.\ Chen.}
\beq
M_{[\gamma]}[A]=P\exp\left( \int_{\gamma} A \right) \;,
\label{M_def}
\eeq
where $P$ here stands for the path ordering, and means that when we expand the exponentials 
we order the gauge fields $A$ along the path $\gamma$. The path ordering ensures that
the monodromy matrix transforms as $M_{[\gamma]}[A] \to g^{-1} M_{[\gamma]}[A] g$
under the gauge transformation \eqref{A_gauge}.

By taking a trace of the monodromy matrix \eqref{M_def}
in a representation $R$ of the gauge group, we obtain 
the gauge-invariant Wilson line:
\beq
W_{R, \gamma}[A]=\textrm{Tr}_R\left[ P\exp\left( \int_{\gamma} A \right) \right]\;.
\label{WL_def}
\eeq
Since a conjugacy class of a (semisimple) matrix is determined by its traces in various representations,
the flat connections \eqref{Mflat} are characterized by the values of the Wilson lines.

Even at the quantum level the CS theory depends only on the topology of the 3-manifold $M$;
such a theory is known as a topological quantum field theory (TQFT).
Indeed, in the path-integral definition of the theory
we did not need to specify the metric on the 3-manifold $M$, and hence the theory is automatically independent of any such choice.\footnote{A careful reader might have noticed that 
we have used the differential structure on $M$ in many places, for example in the definition of differential forms. This is not a problem, since in three dimensions every topological manifold has a unique smooth structure. A more serious subtlety is that the quantization of the theory requires a gauge fixing, which introduces a metric dependence; this dependence cancels out except for the phase of the partition function, which depends on a choice of the framing of $M$ \cite{Witten:1988hf}. The axiomatic definition of a TQFT was formulated by Atiyah and Segal \cite{MR1001453,MR2079383}.}

In particular, the partition function \eqref{Z_CS} is a topological invariant of the three-manifold $M$. 
In the literature this is known as the Witten-Reshetikhin-Turaev (WRT) invariant, originally computed in physics by Witten \cite{Witten:1988hf},
and later constructed rigorously in mathematics (for example by using quantum groups at root of unity \cite{MR1091619}, or Heegaard splitting of the 3-manifold and the Knizhnik-Zamolodchikov equation \cite{MR1167165}).\footnote{That the partition function is a well-defined quantity might be a puzzling statement to those familiar with textbook discussions of quantum field theory, where the partition function
is ill-defined
(at the perturbative level it is the sum of vacuum bubble diagrams),
and only its ratios with the path-integrals for observables are well-defined.
We are, however, in three dimensions here, and the only counterterms come from the 
gravitational CS term, whose effect appears as the framing anomaly affecting the phase of the partition function.}

In addition to the partition function we can also consider gauge-invariant observables. There are no local gauge-invariant operators in the theory. We can, however, construct a gauge-invariant combination of the gauge field, namely the Wilson line \eqref{WL_def} discussed previously.
We can then consider its normalized vacuum expectation value (VEV):
\beq
\langle W_{R, \gamma} \rangle = \frac{1}{Z[M]}\int \mathcal{D} A\, \,\, W_{R, \gamma}[A] \,  e^{i L_{\rm CS}[A]} \;.
\eeq

\begin{figure}[htbp]
\centering\includegraphics[scale=0.2]{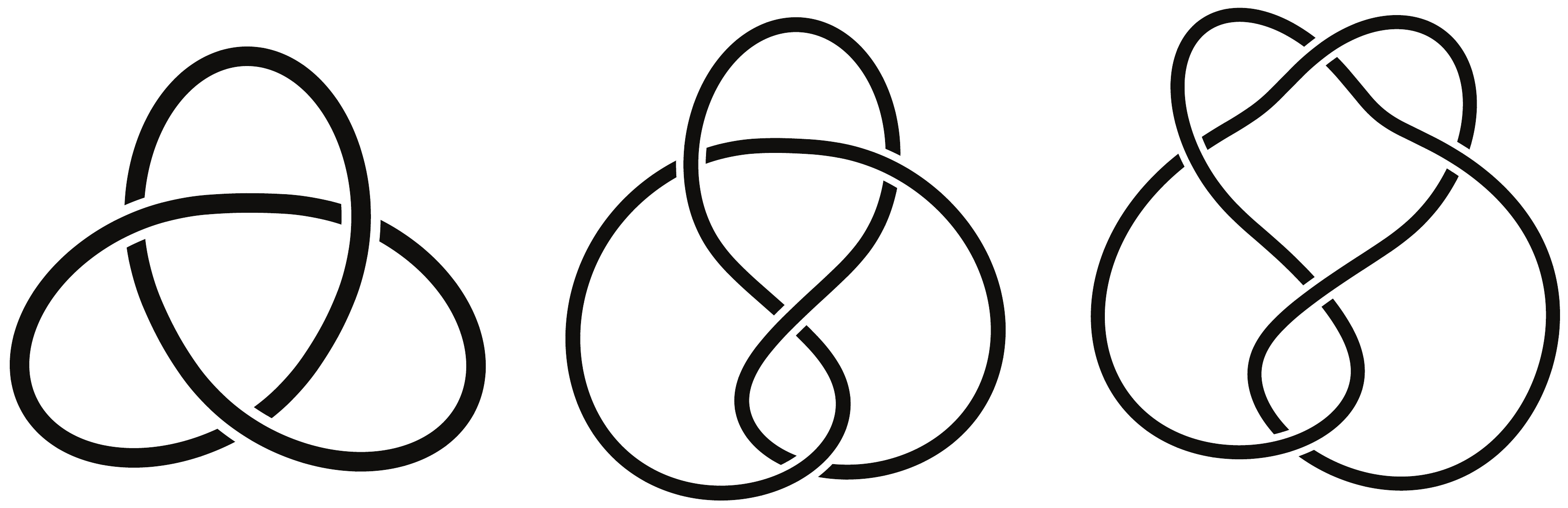}
\caption{Examples of a knot $\gamma$ inside $S^3$.}
\label{fig.knot}
\end{figure}

The VEV of the Wilson line is also a topological invariant, now of the pair of the 3-manifold
and the isotopy class of the one-cycle $\gamma$, namely a knot $\gamma$ inside $M$.
We can for example take $M=S^3$ and $\gamma$ to be a knot (as in Figure \ref{fig.knot}).
Then we obtain a knot invariant from CS theory \cite{Witten:1988hf}.
For $G=\SU(2)$ and $R$ the fundamental representation of $G$
the resulting knot invariant is the Jones polynomial \cite{MR766964}: more precisely, the ratio $\langle W_{R, \gamma} \rangle/\langle W_{R, \bigcirc} \rangle$, where $\bigcirc$ is the unknot, gives the Jones polynomial $V_{\gamma}(q)$ normalized as $V_{\bigcirc}=1$, evaluated at $q=e^{2\pi i/(k+2)}$. Here the knot should be equipped with a framing, which is needed to regularize the self-linking of the Wilson line; we use the standard (zero) framing, and a change of framing multiplies the answer by a phase \cite{Witten:1988hf}.
We can obtain many more knot invariants by changing the choice of the 
gauge group $G$ and the representation $R$. Moreover,
in this definition the knot invariance is automatic, whereas in many other definitions of knot invariants (e.g.\ in \cite{MR1501429,MR0258014,MR766964,MR776477,MR945888})
a non-trivial proof is required to show that the definition gives an invariant of the knot.\footnote{Typically one draws a knot diagram (a projection of the knot onto a plane) and verifies that the definition is invariant under the three Reidemeister moves of the diagram.}

\subsection{Chern-Simons Theory with Non-compact  Gauge Groups}

Let us now replace the compact gauge group by a non-compact gauge group \cite{Witten:1989ip}. 
One way to obtain a non-compact gauge group is to complexify the compact gauge group $G$
into $G_{\bC}$. Namely, if we denote the generators of the Lie algebra $\mathfrak{g}$ of $G$ by $T^a$ ($a=1, \dots, \textrm{dim}\, G$), then the Lie algebra $\mathfrak{g}_{\bC}$ of the complexification $G_{\bC}$ is 
given by $\mathfrak{g}_{\bC}=\mathfrak{g}\otimes_{\bR} \bC$ and is generated (over $\bR$) by $T^a$ and $i T^a$.

For example, the complexification of $G=\SU(N)$ is 
 $G_{\bC}=\SL(N,\bC)$.
 The complex gauge group $\SL(N, \bC)$ contains the original gauge group $\SU(N)$
 as the real locus fixed under the involution $T^a\to T^a,  i T^a\to -i T^a$.
Note that the choice of the reality condition is not unique. For example,  $G_{\bC}=\SL(N, \bC)$
contains $G_{\bR}=\SL(N, \bR)$ as another real locus, where the reality condition is defined by
the involution acting as the complex conjugation on the entries of $N\times N$ matrices.
In other words, both $\SU(N)$ and $\SL(N, \bR)$ give the same complexification $\SL(N, \bC)$.
In the following we will mostly discuss the case of $G_{\bC}=\SL(N, \bC)$.

Once one complexifies the gauge group
one needs to complexify the gauge field $A$.
Let us write the complexified gauge field as $\CA=A+ i \phi$, where $\phi$ is the new imaginary part of the connection. We can also introduce a complex conjugate connection 
$\overline{\CA}=A- i \phi$. Note that $\phi$ here is not a scalar field but a one-form
on $M$, just as $A$ is.

Complexification of the gauge field might be an unfamiliar idea to most readers,
and there is a reason for this.
Recall that for a compact gauge group
there is a non-degenerate positive-definite invariant quadratic form (minus the Killing form), and we can choose a basis such that
\begin{align}
\textrm{Tr}(T^a T^b)= \delta_{ab} \;,
\label{TrTT}
\end{align}
and hence the kinetic term for the gauge field is positive:
\begin{align}
\int \textrm{Tr} F_{\mu\nu} F^{\mu\nu}
=\sum_{a=1}^{\dim G} \int  F^a_{\mu\nu} F^{a, \mu\nu} \;.
\end{align}

For non-compact gauge groups, while we still have a non-degenerate invariant quadratic form,
it in general has the form 
\begin{align}
\textrm{Tr}(T^a T^b)= \epsilon_a \delta_{ab} 
\end{align}
with $\epsilon_a=\pm 1$, and 
we cannot make all the $\epsilon_a$ positive (this is not surprising since
the sign of \eqref{TrTT} flips when we send $T^a$ to $i T^a$).
This means that the standard kinetic term is given by
\begin{align}
\int \textrm{Tr} F_{\mu\nu} F^{\mu\nu}
= \sum_{a=1}^{\dim G} \int  \epsilon_a F^a_{\mu\nu} F^{a, \mu\nu}  \;,
\end{align}
with indefinite signs,
and the energy is not bounded from below in some directions of the gauge field,
which is catastrophic.

The situation is different if the Hamiltonian vanishes. The energy is then automatically bounded from below,
since the energy (an eigenvalue of the Hamiltonian) is zero. 
This happens in CS theory, where the theory is topological and hence the Hamiltonian should be trivial.
Indeed, if the Hamiltonian of the CS theory is non-trivial then it would have a non-zero eigenvalue
and hence we would have a non-trivial scale, as measured in units of the size of the three-manifold $M$. This contradicts the fact that the theory is topological, and in particular scale invariant.

We can also verify this directly.
While the full covariant analysis requires the machinery for the quantization of constrained systems,
we can use the temporal gauge $A_t=0$. The Lagrangian density in this gauge is given by (in coordinates $t,x, y$, and up to an overall normalization)
\be
\mathcal{L}=\textrm{Tr} ( - A_x \dot{A}_y +A_y \dot{A}_x ) \;,
\ee
where the dot denotes the time derivative. The canonically-conjugate momenta are
$p_y=-A_x, p_x=A_y$, so that the Hamiltonian density is
\be 
\mathcal{H}=\textrm{Tr}(p_x \dot{A}_x+p_y \dot{A}_y)
-\mathcal{L}=0 \;.
\ee 

There are other special features of the CS theory with complex gauge groups. 
For example, a non-compact simple gauge group does not have any non-trivial finite-dimensional unitary representations.\footnote{A good example is the spin-$j$ representation of $\SU(2)$. This can be promoted to a representation of the complexified gauge group $\SL(2, \bC)$, but
the resulting representation is no longer unitary.} This in itself is not a problem,
since we can consider infinite-dimensional representations if needed.

The Lagrangian for the complex Chern-Simons theory is given by
naively complexifying the action:
\begin{align}
\begin{split}
L_{\textrm{CS}}[\CA, \overline{\CA}] & = \frac{1}{\hbar } L_{\textrm{CS}}[\CA]+  \frac{1}{\bhbar} L_{\textrm{CS}}[\overline{\CA}]
\\
& = \frac{1}{\hbar}\int_M \textrm{Tr}\left(\mathcal{A} \wedge d\mathcal{A}+\frac{2}{3}
\mathcal{A}\wedge \mathcal{A}\wedge \mathcal{A}\right)
 +
\frac{1}{\bhbar} \int_M \textrm{Tr}\left(\overline{\mathcal{A}} \wedge d\overline{\mathcal{A}}+\frac{2}{3}
\overline{\mathcal{A}}\wedge \overline{\mathcal{A}}\wedge
 \overline{\mathcal{A}}\right) \;.
\label{LcCS}
\end{split}
\end{align}
Here we have introduced two ``Planck constants'' $\hbar, \bhbar$, for $\CA$ and $\bCA$,
with respect to which we do the perturbative expansion.
The partition function of the theory is then ``defined'' by
\begin{align}
Z_{\textrm{CS}}[M]: =\int \CD \CA \, \CD \bCA \,\,\,  e^{ i
  L_{\textrm{CS}}[\CA, \bCA]}  \;.
\label{ZAA}
\end{align}
Here, as usual in gauge theories, we implicitly divide by the volume of the group of gauge transformations.
As we will discuss in the next lecture, this integral in itself has ambiguities and 
needs clarification. For the moment we leave this integral as it is
and proceed.

To understand what we have obtained, 
it is useful to express the Lagrangian 
in terms of the real and imaginary parts $A$ and $\phi$.
Then the Lagrangian reads
\begin{align}
\begin{split}
L_{\textrm{CS}}[A, \phi]=&\frac{k}{4\pi}
\int_M
\textrm{Tr}\left(
  A\wedge dA+\frac{2}{3} A\wedge A\wedge A-
\phi \wedge d_A \phi
\right) 
\\
& 
\quad -\frac{\sigma}{2\pi}
\int_M
\textrm{Tr}\left(
 F \wedge \phi-\frac{1}{3} \phi\wedge \phi\wedge \phi
\right) \;,
\end{split}
\label{LcCS_re_im}
\end{align}
Here $d_A$ is the covariant exterior derivative for $A$ ($d_A:=d+[A, -]$, with the graded commutator), 
and $F:=dA+A\wedge A$ is the field strength for the gauge field $A$.
Also, we have traded the two Planck constants $\hbar, \bhbar$ 
for two parameters $k, \sigma$:
\be
\frac{1}{\hbar}
=\frac{k+i\sigma}{8\pi } \;, \quad
\frac{1}{\bhbar} 
=\frac{k - i\sigma}{8\pi } \;.
\label{hh}
\ee
These formulas should be compared with \eqref{hbark}.
The factor of $8 \pi $ is chosen such that 
the Lagrangian \eqref{LcCS_re_im} reduces to the Lagrangian \eqref{LCS_new} for the compact group Chern-Simons theory when we set $\phi=0$.

Since the Lagrangian contains the gauge field itself, we still need to make sure that the 
exponentiated action is invariant under the gauge transformation.
Repeating the manipulations for compact gauge groups (\eqref{check1} and \eqref{check2}), we can easily check that the 
action is invariant under infinitesimal gauge transformations.
Since the gauge group $G_{\bC}=\SL(N, \mathbb{C})$
is homotopy equivalent to its maximal compact subgroup $G=\SU(N)$,
the only remaining task is to check the invariance under the 
large gauge transformation for the compact group part $G=\SU(N)$, namely the part with $\phi=0$.
The argument is then the same as in the case of compact gauge groups (recall the discussion around \eqref{AtoF}), and we learn that the value of $k$
should be an integer.

We might wish to impose unitarity.
In Euclidean signature the analog of unitarity is reflection positivity.
The ``reflection'' part of reflection positivity requires 
that the action is preserved under simultaneous complex conjugation
and orientation reversal on $M$.\footnote{To motivate this, note that in quantum mechanics a unitary operator $\exp(iH t)$ for the time evolution via the  Hamiltonian $H$ is preserved by the simultaneous action of the complex conjugation $i\to - i$ and the orientation reversal $t\to -t$.}

Since both the complex conjugation and the orientation reversal are $\mathbb{Z}_2$ operations,
we can only get $\pm$-signs.
Since the term proportional to $k$ in \eqref{LcCS_re_im}
has both quadratic and cubic terms in the gauge field $A$, 
$A$ should be fixed by the orientation reversal.
This leaves us with two choices \cite{Witten:1989ip}:
we have either\footnote{The two choices meet at the special point $\sigma=0$, as far as the complexified levels are concerned.}

(1) $\sigma\in \bR$ if $(A, \phi)\to (A, \phi)$ upon orientation-reversal on $M$,
or 

(2) $\sigma\in i \bR$ if $(A, \phi)\to (A, -\phi)$ upon orientation-reversal on $M$.

The first choice is the more standard one.
In the second choice, the orientation-reversal is accompanied by 
an involution of the complex gauge group $G_{\mathbb{C}}$ fixing 
its real slice $G$. In this case, the action is not real, and 
the two Planck constants $\hbar$ and 
$\bhbar$ are not complex conjugates of each other:
this is why we write $\bhbar$ instead of $\overline{\hbar}$.
In either case there is no quantization condition on the value of $\sigma$.

Assume that both complex levels $k+i\sigma$ and $k-i\sigma$ are nonzero. Varying the two connections independently in the complexified action \eqref{LcCS} then gives the flatness equations
\be
\frac{\delta L_{\rm CS}[\CA, \bCA]}{\delta \CA}=\frac{\delta L_{\rm CS}[\CA, \bCA]}{\delta \bCA}=0 \longrightarrow
\mathcal{F}=d\CA+\CA\wedge \CA=0\;, \quad
\overline{\mathcal{F}}=d\bCA+\bCA\wedge \bCA=0 \;.
\label{cCS_eom}
\ee
We thus find that the space of solutions to the classical equation of motion is given by the moduli space of flat $G_{\bC}$ connections, which as in \eqref{Mflat} can be written as
\begin{align}
\mathcal{M}_{\rm flat}(M): =\textrm{Hom}(\pi_1(M), G_{\mathbb{C}})
/ \textrm{ \{ conjugation by $G_{\mathbb{C}}$ \} } \;. 
\label{cM_flat}
\end{align}
Since $G_{\bC}$ is not compact, the quotient here requires some care. The naive space of orbits is not Hausdorff: for example, for $\pi_1(M)=\bZ$ the representation sending the generator to $\begin{pmatrix} 1 & 1\\ 0 & 1\end{pmatrix}\in \SL(2, \bC)$ is not conjugate to the trivial representation, but the closure of its orbit contains the trivial representation. In the following we take the quotient in \eqref{cM_flat} to be the GIT quotient (the character variety), whose points are in one-to-one correspondence with the conjugacy classes of completely reducible representations. We will come back to this point in Lecture 2, around \eqref{mu}.

\subsection{Geometric Flat Connections}\label{subsec.3d_as_classical}

Let us choose the special value $k=0$ in the Lagrangian \eqref{LcCS_re_im}.
What remains, namely the second term proportional to $\sigma$, might look familiar to some readers.
When we change the notation to $A=\omega, \phi=e$, this term reads
\begin{align}
L_{\textrm{CS}}[\omega, e]\Big|_{k=0}=
-\frac{\sigma}{2\pi }\int_M 
\textrm{Tr}
\left(
   (d\omega+\omega\wedge \omega) \wedge e-\frac{1}{3}e\wedge e\wedge e
\right) \;.
\end{align}
This is nothing but the Lagrangian for three-dimensional gravity
as determined by the spin connection $\omega$ and the 
dreibein $e$ (in the first-order formalism, where both $e$ and $\omega$ are regarded as independent dynamical variables):
\begin{align} 
L_{\textrm{3d gravity}}[\omega, e]=-\frac{1}{4\pi G_N}\int_M \textrm{Tr}
\left(
   R_{\omega} \wedge e+\frac{\Lambda}{3}e\wedge e\wedge e
\right)  \;,
\label{L_3d_gravity}
\end{align}
where the curvature two-form $R_{\omega}$ is defined as
\be
R_{\omega}:=d\omega+\omega \wedge \omega \;.
\ee
To fix the normalization of the first-order gravity action, take $G=\SU(2)$ and write $\omega=\omega^a T_a$, $e=e^a T_a$, with $T_a=-\frac{i}{2}\sigma_a$ ($a=1,2,3$), so that $[T_a, T_b]=\epsilon_{abc}T_c$ and $\textrm{Tr}(T_a T_b)=\frac{1}{2}\delta_{ab}$ for the trace in the fundamental representation (with the sign as in \eqref{TrTT}).
The metric is $g_{\mu\nu}=\delta_{ab}\, e^a_{\mu} e^b_{\nu}=2\, \textrm{Tr}(e_{\mu}e_{\nu})$, and the spin connection $\omega^{ab}$ in the vector representation of $\SO(3)$ is related to $\omega^a$ by $\omega^a=-\frac{1}{2}\epsilon_{abc}\,\omega^{bc}$. For an invertible dreibein compatible with the orientation of $M$, we find
\be
\textrm{Tr}\left(R_{\omega} \wedge e+\frac{\Lambda}{3}e\wedge e\wedge e\right)=-\frac{1}{4}\sqrt{g}\,(R(e,\omega)-2\Lambda)\, d^3x \;,
\ee
where $R(e,\omega)=e^{\mu}_a e^{\nu}_b R^{ab}_{\mu\nu}(\omega)$ is the contraction of the curvature of the independent spin connection with the inverse dreibein. Comparing the two actions,
the Newton constant $G_N$ and the cosmological constant $\Lambda$
are identified as
\begin{align}
G_{N}=\frac{1}{2\sigma} \ , \quad \Lambda=-1 \;.
\end{align}
Note that the first equation gives a real and positive Newton constant only when $\sigma$ is real and positive,
namely in the branch (1).
In this parameter identification, the weak coupling limit $G_N\to 0$ for gravity is translated into the limit $\sigma\to \infty$,
which according to the dictionary \eqref{hh} translates into the semiclassical limit of the 
complexified CS theory $\hbar, \bhbar\to 0$ (note we have $\hbar=-\bhbar$ for $k=0$).

The classical equations of motion of three-dimensional gravity,
as derived from the action \eqref{L_3d_gravity}, read
\begin{align}
R_{\omega}=-\Lambda e\wedge e\ , \quad  d_{\omega}e=de+\omega\wedge e+e\wedge \omega=0 \ .
\end{align}
For an invertible dreibein, the second equation fixes $\omega$ to be the torsion-free spin connection. Then $R(e,\omega)=R[g]$, the scalar curvature of the metric, and substituting this solution into \eqref{L_3d_gravity} gives the Einstein-Hilbert action $\frac{1}{16\pi G_N}\int_M \sqrt{g}\,(R[g]-2\Lambda)\, d^3x$.
The first equation is the condition that the metric has constant negative sectional curvature (normalized to be $-1$, since $\Lambda=-1$). A manifold which admits such a metric of constant negative curvature
is called a hyperbolic manifold, and hence the classical solution describes a hyperbolic manifold (see \cite{ThurstonReview} for a concise summary of the relevant material).

In three dimensions a hyperbolic manifold is 
locally identified with the three-dimensional hyperbolic space $\bbH^3$,
which is defined (in the Poincar\'e upper half-space model)
as the upper half-space
\begin{align}
\mathbb{R}^3_{> 0}: =\Big\{(x_1, x_2, y)\,\Big |\, x_1, x_2\in \mathbb{R}, y>0 \Big\} 
\end{align}
with the metric
\begin{align}
ds^2=\frac{(dx_1)^2+(dx_2)^2+dy^2}{y^2}  \;.
\label{H3metric}
\end{align}
The group of orientation-preserving isometries of this space is $\PSL(2, \bC)=\SL(2,\bC)/\{\pm 1\}$.\footnote{
An $\SL(2, \bC)$ matrix 
$\left( \begin{array}{cc}
a& b \\ c&d \end{array}\right)$
acts on the points $(x_1, x_2, y) \in \bbH^3$
by the Poincar\'e extension
$h\to (ah+b)(ch+d)^{-1}$, where we used the quaternion notation
$h =x_1+ x_2 i +y j$. It is an interesting exercise to work out this action explicitly for some choices of $\SL(2, \bC)$ elements, and to check that the metric \eqref{H3metric} is invariant.} 

Globally, it is known that a complete three-dimensional
hyperbolic structure can be written as a quotient\footnote{More physically, this is related to the fact that gravitons in three spacetime dimensions have no propagating degrees of freedom.}
\begin{align}
M=\mathbb{H}^3/\Gamma \;,
\label{H3_Gamma}
\end{align}
where $\Gamma$ is a torsion-free discrete subgroup of the isometry group $\PSL(2, \mathbb{C})$.\footnote{A discrete subgroup of $\PSL(2, \mathbb{C})$ is called a Kleinian group.} Here the torsion-free condition means that 
the action of $\Gamma$ has no fixed points,
and is needed for the quotient to be smooth.
The discrete subgroup $\Gamma$ completely determines the three-manifold,
and is identified with the fundamental group of $M$: $\Gamma=\pi_1(M)$.
Conversely, by the Mostow-Prasad rigidity theorem, a complete hyperbolic metric of finite volume on $M$ is unique up to isometry. Correspondingly, once we fix the orientation of $M$, the holonomy representation $\rho: \pi_1(M)\to \PSL(2, \bC)$ (whose image is $\Gamma$) is unique up to conjugation. An orientation-reversing isometry induces the complex conjugation, so that the representation for the opposite orientation is the complex conjugate $\overline{\rho}$, which in general is not conjugate to $\rho$.
This is consistent with our previous observation in \eqref{Mflat} and \eqref{cM_flat} that the 
moduli space of flat connections depends only on $\pi_1(M)$.

This geometric digression shows that, to identify CS theory with three-dimensional gravity, we should take the gauge group to be
$G_{\mathbb{C}}=\SL(2, \mathbb{C})\sim \SO(3,1)$.
In Euclidean signature,
we can identify this gauge symmetry as the $\SL(2, \bC)\sim \SO(3,1)$ isometry acting on the dreibeins
in hyperbolic space.

The discussion so far establishes the classical equivalence of the Lagrangians between 
$\SL(2, \bC)$ CS theory and three-dimensional gravity \cite{Witten:1988hc}.\footnote{The second term (proportional to $k$
in \eqref{LcCS_re_im}) is known as the gravitational CS term for the three-dimensional gravity, as discussed further below.}
One should be aware, however, that even at the classical level
not all the classical solutions of the $\SL(2, \bC)$ Chern-Simons theory
have counterparts in three-dimensional gravity.
In three-dimensional gravity one imposes the condition that
the metric is invertible. This for example excludes $e=\omega=0$, whereas
in $G_{\bC}$ Chern-Simons theory nothing prevents us from
considering $\CA=0$. 

One might argue optimistically that for a full non-perturbative formulation of quantum gravity
one should indeed include contributions from such saddle point configurations,
and that the correct formulation of three-dimensional quantum gravity
should be via the CS theory (cf.\ \cite{Witten:1988hc}). While this remains a possibility,
there are several pieces of evidence against it \cite{Witten:2007kt,Maloney:2007ud}. (See, however, the discussion of the Virasoro TQFT in section \ref{subsec.Virasoro}.)

In any case, in the following we will be interested in CS theory rather than in three-dimensional quantum gravity. The geometric intuition, however, will be useful when we discuss the semiclassical expansion around
the flat connection that has a well-defined geometric counterpart.

So far we have restricted ourselves to $k=0$. Let us now turn on $k\ne 0$.
In terms of the spin connection $\omega$ and the dreibein $e$, one has
\begin{align}
\begin{split}
L_{\textrm{grav-CS}}[\omega, e]=&\frac{k}{4\pi}
\int_M
\textrm{Tr}\left(
  \omega\wedge d\omega+\frac{2}{3} \omega \wedge \omega \wedge \omega-
e \wedge d_{\omega} e
\right) 
\;.
\end{split}
\label{grav_CS}
\end{align}
Since this contains the CS term for the spin connection,
this term is known as the gravitational CS term in the three-dimensional gravity. 
Such a term is odd under the orientation reversal, and hence breaks the parity symmetry of the gravity theory.

The presence of the gravitational CS term \eqref{grav_CS} will 
certainly affect many properties of the theory. However, in the semiclassical limit
\be
\sigma\to \infty \;, \quad \quad \textrm{while keeping} \quad  k \quad \textrm{finite} \;, 
\label{semiclassical_correct}
\ee
we expect that the gravitational CS term \eqref{grav_CS} is subleading compared with the 
action for the (non-chiral) 3d gravity \eqref{L_3d_gravity}. The flat connection corresponding to the hyperbolic metric discussed above therefore remains a classical saddle point in this limit. Whether this saddle point actually contributes to the partition function, and whether it dominates over the other flat connections, depends on the integration cycle, which we will specify in Lecture 2.
We use the limit \eqref{semiclassical_correct} in the saddle-point expansion of the complex CS theory in Lecture 2. In Lecture 4 we will encounter a different limit (see the comment below \eqref{t_S3}).

\subsection*{Suggested References}

The material for this lecture goes back to the early days of the 
complex CS theory. Witten's papers on 
three-dimensional gravity \cite{Witten:1988hc} and on complex CS theory \cite{Witten:1989ip},
although written in the late eighties, are still excellent references.
See also \cite{Witten:2007kt} for a later discussion of three-dimensional gravity, and \cite{ThurstonReview} for a concise summary of hyperbolic geometry in three dimensions.

\section{Lecture 2: Quantum Aspects} \label{sec.Lec2}

The materials from Lecture 1, concerning the classical aspects of the 
complex CS theory, were known mostly in the late eighties and early nineties.
While there was a lot of activity in the field during this period, the progress
seems to have slowed down afterwards. The complex CS theory
was often discussed in connection with three-dimensional gravity, 
but there have been surprisingly few papers on the complex CS theory per se.
The situation has been changing gradually in the 21st century,
as people have begun to get a better handle on the quantum aspects of the theory, especially its non-perturbative aspects. In this lecture we cover some of these developments.

\subsection{Non-Perturbative Aspects of Complex CS}

Since we have a well-defined Lagrangian \eqref{LcCS},
we can follow the standard procedure in quantum field theory textbooks,
and do the perturbation analysis
with respect to $\hbar$ and $\bhbar$ around a flat connection,
say $\CA=\CA_\alpha$ and $\bCA=\bCA_{\balpha}$.
Here and below we assume for simplicity that the flat connections are infinitesimally rigid, namely $H^1(M; \textrm{ad}\, \CA_{\alpha})=0$ for the cohomology of $d_{\CA_{\alpha}}$, so that the quadratic part of the action has no zero modes other than those from the gauge symmetry. This is stronger than requiring the flat connections to be isolated: an obstructed infinitesimal deformation gives a zero mode of the quadratic part even when there is no actual family of flat connections. The stabilizer of $\CA_{\alpha}$, related to $H^0(M; \textrm{ad}\, \CA_{\alpha})$, is discussed below.
Writing $\CA=\CA_{\alpha}+a$ on the closed manifold $M$, the term linear in $a$ vanishes by the flatness of $\CA_{\alpha}$, and we find
\be
\textrm{CS}(\CA_{\alpha}+a)-\textrm{CS}(\CA_{\alpha})
=\int_M \textrm{Tr}\left(a\wedge d_{\CA_{\alpha}} a+\frac{2}{3}\, a\wedge a\wedge a\right) \;,
\label{CS_expand}
\ee
where $d_{\CA_{\alpha}}=d+[\CA_{\alpha}, -]$, and similarly for $\bCA$.
We then define the propagator from the quadratic part $a\wedge d_{\CA_{\alpha}}a$, and the interaction vertices from the cubic part $a\wedge a\wedge a$.
Since the propagator involves $d_{\CA_{\alpha}}$, the one-loop contribution discussed below depends on $\alpha$.\footnote{More geometrically, this procedure can be thought of as a suitable quantization of the moduli space of flat connections \eqref{cM_flat}.}

One then finds that the holomorphic part $\CA$ and the anti-holomorphic part $\bCA$ completely 
decouple in perturbation theory, since 
the total Lagrangian is given by the sum of purely holomorphic and anti-holomorphic parts
and there is no coupling between them. Correspondingly, the partition function also factorizes at the perturbative level:
\be
Z[\hbar, \bhbar]\sim Z^{\rm (pert)}_{\alpha, \balpha}[\hbar, \bhbar] = Z^{\rm (pert)}_{\alpha}[\hbar] \, \overline{Z}^{\rm (pert)}_{\balpha}[\bhbar] \quad \textrm{(perturbative expansion around $(\alpha, \balpha)$)} \;,
\label{Z_factorize}
\ee
where the holomorphic part $Z^{\rm (pert)}_{\alpha}[\hbar]$
has a perturbative expansion
\be
Z^{\rm (pert)}_{\alpha}[\hbar] = \exp\left(
\frac{1}{\hbar} F^{(-1)}_{\alpha} +   n_{\alpha} \log \hbar+   F^{(0)}_{\alpha}
+ \sum_{n=1}^{\infty} F^{(n)}_{\alpha} \hbar^n 
\right)\;,
\label{Zpert}
\ee
and similarly for the anti-holomorphic part  $\overline{Z}_{\balpha}[\bhbar]$.

The leading piece $F^{(-1)}_{\alpha}$
is simply ($i$ times) the holomorphic part of the action 
evaluated at the flat connection $\alpha$:
\be
F^{(-1)}_{\alpha}=i\int_M \textrm{Tr}\left(\mathcal{A}_{\alpha}\wedge d\mathcal{A}_{\alpha}+\frac{2}{3}
\mathcal{A}_{\alpha}\wedge \mathcal{A}_{\alpha}\wedge \mathcal{A}_{\alpha}\right) \;.
\ee
This is known as the complexified Chern-Simons invariant of the three-manifold $M$.
It is not a number but is defined only up to the shift
\be
F^{(-1)}_{\alpha}\;\sim\; F^{(-1)}_{\alpha}+8\pi^2 i\, m \;, \qquad m\in \bZ \;,
\label{F_ambiguity}
\ee
where the ambiguity comes from the large gauge transformations discussed before (see also \eqref{CS_shift} below). This multi-valuedness becomes important in the non-perturbative discussion of section \ref{subsec.contours}.

The subleading piece $n_{\alpha} \log \hbar$ comes from the zero modes, which under our assumption $H^1=0$ arise from the residual gauge symmetry (the stabilizer) of the flat connection $\alpha$.
The piece constant in $\hbar$, namely $F^{(0)}_{\alpha}$, is essentially given by the Reidemeister-Ray-Singer torsion \cite{MR3069647,MR0295381,MR0383463},
another topological invariant of the three-manifold $M$. In general,
all the coefficients $F^{(n)}_{\alpha}$ are interesting perturbative topological invariants of 
the three-manifolds \cite{Dimofte:2009yn,Dimofte:2012qj,Gang:2017cwq}, and they contain number-theoretic information about the 3-manifold.

\paragraph{Trans-Series Expansion}

The discussion above applies to all orders in perturbation theory.
However, the story needs to be modified
once we take into account non-perturbative corrections.

Recall that when expanding with respect to the parameter $\hbar$,
perturbative corrections are given by power series in $\hbar, \bhbar$,
whereas non-perturbative corrections come with 
exponential suppression:
\be
\log Z[\hbar, \bhbar] = 
\log Z^{\rm (pert)}_{\alpha, \balpha}[\hbar, \bhbar] 
+ \left( 
   O(e^{-\frac{1}{\hbar}}, e^{-\frac{1}{\bhbar}}) \,  \textrm{non-perturbative contributions}
\right) \;.
\label{ZZZ}
\ee

Since this is a general feature of quantum-mechanical perturbation theory,
let us pause here to explain the general expectation.
Suppose that we have a quantum-mechanical system with an expansion parameter $\hbar$.
One then 
expects that the perturbative expansion in $\hbar$ (of say the partition function $Z$, or more generally some observable) around a classical solution 
$\alpha$ takes the form
\be
Z^{\rm (pert)}_{\alpha}[\hbar] =\exp\left(
\frac{F^{(-1)}_{\alpha} }{\hbar}
\right) \hbar^{n_{\alpha}} \exp\left(
\sum_{n=0}^{\infty} F^{(n)}_{\alpha} \hbar^{n} 
\right)\;.
\ee
This is only the perturbative part, and once we 
take into account non-perturbative corrections one expects that 
we have a more general expansion:
\be
Z^{\rm (full)}_{\alpha}[\hbar]
& = Z^{\rm (pert)}_{\alpha}[\hbar]
+\sum_{\beta} C_{(\alpha; \beta)}
Z^{\rm (pert)}_{\beta}[\hbar] \\
& = \exp\left(
\frac{F^{(-1)}_{\alpha} }{\hbar}
\right) \hbar^{n_{\alpha}} \exp\left(
\sum_{n=0}^{\infty} F^{(n)}_{\alpha} \hbar^{n} \right) \\
&\qquad \qquad +\sum_{\beta} C_{(\alpha; \beta)} \exp\left(
\frac{F^{(-1)}_{\beta} }{\hbar}
\right) \hbar^{n_{\beta}} \exp\left(
\sum_{n=0}^{\infty} F^{(n)}_{\beta} \hbar^{n} \right)\;, 
\label{transseries}
\ee
where $C_{(\alpha; \beta)}$ are some constants independent of $\hbar$ (within a fixed Stokes chamber; see section \ref{subsec.contours} for a refinement when the action is multi-valued).

Such an expansion can be thought of as a double power-series expansion 
with respect to $\hbar$ and $e^{-1/\hbar}$, and is known as 
a trans-series (see e.g.\ \cite{Aniceto:2018bis}).\footnote{In general a trans-series can contain
more general dependence, such as a double exponential in $\hbar$.}
While this in itself is still a formal expansion, one might 
hope that such an expansion can be summed up into a function of $\hbar$ well-defined 
in some region in the complex plane. We can then extend the function to the whole complex plane
by analytic continuation.
The theory of resurgence  \cite{Ecalle1,Ecalle2,MR3526111} is an attempt to guarantee this,
and while most of the mathematical results are limited to quantum mechanical cases 
one morally expects that the same would be true in CS theory.

We will come back to such an expansion later in this lecture,
when we discuss the integration contours.
In the meantime, note that the existence of
such non-perturbative corrections is well known in 
quantum mechanics and quantum field theories.
For example, in four-dimensional Yang-Mills theories such 
non-perturbative corrections arise from instantons, with the
suppression factor $e^{-S_{\rm inst}/\hbar}$ with $S_{\rm inst}$ being the instanton action.
Here an instanton is a solution to the classical equations of motion, and for a general theory
we expect a similar factor $e^{-S/\hbar}$ where $S$ is the value of the action for the saddle point configuration at hand.

In general, the non-perturbative corrections arise from classical saddle points
in the {\it complexified} field configurations. This is the case even when the original integral is over real field configurations. We will justify this later; for now let us only mention that this is 
well known, for example, in the study of matrix models.

Let us now come back to the CS theory.
In this case, the classical saddle points in the complexified field configurations are given by
holomorphic and anti-holomorphic flat connections, labeled by $(\beta, \overline{\beta})$.
This means that in order to take into account non-perturbative quantum corrections to 
the perturbative formula, one writes down the trans-series formula \eqref{transseries},
but the summation is over both $\beta$ and $\overline{\beta}$:
\be
Z[\hbar, \bhbar] = 
Z^{\rm (pert)}_{\alpha, \balpha}[\hbar, \bhbar]
+ \sum_{\beta, \overline{\beta}}
C_{(\alpha, \balpha; \beta, \overline{\beta})}%
Z^{\rm (pert)}_{\beta, \overline{\beta}}[\hbar, \bhbar] \;.
\label{Z_block}
\ee
As already observed, the perturbative expansion around the 
saddle point factorizes into holomorphic and anti-holomorphic parts
$Z^{\rm (pert)}_{\alpha, \balpha}[\hbar, \bhbar]=Z^{\rm (pert)}_{\alpha}[\hbar]Z^{\rm (pert)}_{\balpha}[\bhbar]$,
and the leading contribution to the holomorphic piece $Z^{\rm (pert)}_{\alpha}[\hbar]$
is given by $\exp(F_{\alpha}^{(-1)}/\hbar)$, where as we noticed before
$F_{\alpha}^{(-1)}$ is the action for the saddle point $\alpha$. This is consistent with the general expectation above.

Here we consider the situation in which a single pair of saddle points $(\alpha, \balpha)$ is exponentially dominant. If there are several pairs of the same order, all of them should be included in the leading term; this happens, for example, for real $k$ and $\sigma$ on the original real integration cycle (where $\bCA$ is the complex conjugate of $\CA$), since the total action is then real. The classical exponential factors then differ only in phase. The relative weights of the saddle contributions also depend on their thimble coefficients and perturbative prefactors. The general case is covered by the thimble decomposition of section~\ref{subsec.contours}.
In the situation of a single dominant pair, the terms for $(\beta, \overline{\beta})$ in \eqref{Z_block} represent non-perturbative corrections,
and should not alter the leading behavior as $\hbar, \bhbar\to 0$.
What we should compare here is the full exponent of each pair of saddle points: writing $F_{\balpha}^{(-1)}$ for the corresponding quantity of the anti-holomorphic part, the sum runs over those $(\beta, \overline{\beta})$ with
\be
\textrm{Re}\left( \frac{F_{\alpha}^{(-1)}}{\hbar}+\frac{F_{\balpha}^{(-1)}}{\bhbar}\right)
>\textrm{Re}\left( \frac{F_{\beta}^{(-1)}}{\hbar}+\frac{F_{\overline{\beta}}^{(-1)}}{\bhbar}\right) \;.
\label{saddle_compare}
\ee
This condition depends on the phases of $\hbar$ and $\bhbar$. For example, for $k=0$ and $\sigma>0$ we have $1/\hbar=i\sigma/(8\pi)$, so the size of the holomorphic factor is governed by $-\textrm{Im}\, F^{(-1)}$ rather than by $\textrm{Re}\, F^{(-1)}$. Also, \eqref{saddle_compare} constrains only the sum of the two exponents; the holomorphic and the anti-holomorphic factors need not be suppressed separately.
As we will see in section~\ref{subsec.contours}, which saddle points appear in the integration cycle is determined by intersection numbers, whereas the relative size of the contributions that do appear is determined by the direction in which we take the limit $\hbar, \bhbar\to 0$.

Finally, the expression \eqref{Z_block} implies that 
the factorization into holomorphic and anti-holomorphic parts in general breaks down due to 
non-perturbative contributions. To see this, write the full answer as $Z=\sum_{\beta, \overline{\beta}} N_{\beta \overline{\beta}}\, Z^{\rm (pert)}_{\beta}[\hbar]\, Z^{\rm (pert)}_{\overline{\beta}}[\bhbar]$, where the coefficient matrix $N$ includes the leading term ($N_{\alpha\balpha}=1$). The answer factorizes only when the full matrix $N$ is of rank one, $N_{\beta \overline{\beta}}=c_{\beta}\, \widetilde{c}_{\overline{\beta}}$. For example, $Z_a \widetilde{Z}_a + c\, Z_b \widetilde{Z}_b$ does not factorize for $c\neq 0$, even though the correction is a single term. See appendix \ref{subsec.complexification} for the finite-dimensional counterpart.

Let me also comment on the terminology: in the literature the word ``$G_{\bC}$ CS theory'' is 
sometimes loosely used both for the full partition function $Z[\hbar, \bhbar]$ and for the 
holomorphic part. In the following we refer to the former as the ``$G_{\bC}$ CS theory''. By the ``analytically-continued CS theory'' we mean the theory of the holomorphic connection $\CA$ alone, defined non-perturbatively as an integral over a Lefschetz thimble on the cover ($Z_{\alpha}[\hbar]$ in \eqref{Z_lift} below); its asymptotic expansion is the perturbative series $Z^{\rm (pert)}_{\alpha}[\hbar]$.

\subsection{Integration Contours} \label{subsec.contours}

While the discussion above points to a general non-perturbative answer,
it is not clear yet why such a trans-series expansion holds, or for example
how to compute the coefficient
$C_{(\alpha, \balpha; \beta, \overline{\beta})}$.

In order to discuss this issue one first needs to make sure that the theory 
is defined at the non-perturbative level. In fact, we have not 
given such a definition yet. Since we have complexified the 
gauge field and then allowed for complex levels,
the partition function in \eqref{ZAA}
does not converge in general.

Before going into the details, let us look at a simple example from appendix \ref{subsec.multivalued}, which already contains the main point of this lecture. For an integer $n$, Bessel's integral gives
\be
I_n=\int_0^{2\pi} d\theta\, e^{i(n\theta-\lambda \sin\theta)}=2\pi J_n(\lambda) \;.
\ee
Here the integrand is a function on the circle only because $n$ is an integer. These integer-level data admit different holomorphic interpolations in a complex variable $\nu$, and choosing an integration cycle selects one of them.
For example, if we regard $\theta$ as a coordinate on the real line rather than on the circle, the integral over the segment $[2\pi m, 2\pi(m+1)]$ is $e^{2\pi i \nu m}$ times the integral over $[0, 2\pi]$. Both are entire functions of $\nu$ and agree with $I_n$ at $\nu=n$, but they differ for general $\nu$.\footnote{To expand such integrals in Lefschetz thimbles one needs to complete the segment into a cycle; see appendix \ref{subsec.multivalued}.} The same happens in the CS theory, with $\nu$ replaced by the level $k$ and the translation by a large gauge transformation. This is why below we need to specify not only the flat connections, but also their lifts and the integration cycle.

The basic ideas are best explained for a finite-dimensional integral
(mathematically this is the Picard-Lefschetz theory), which we discuss in appendix \ref{app.integrals}.
Readers unfamiliar with Lefschetz thimbles are encouraged to read the appendix first.
In the following we follow closely the paper by Witten \cite{Witten:2010cx},
to which readers are referred for many more details.

\paragraph{Summary of the Finite-Dimensional Story}

Let us first summarize what we learned in appendix \ref{app.integrals}. Consider an integral $I_{\Gamma}=\int_{\Gamma} dx\, e^{iS(x)/\hbar}$ with a holomorphic function $S(x)$.
\begin{itemize}
\item In order for the integral to be well-defined, we need to choose an integration contour $\Gamma$ in the complexified space of the variables, such that the integral converges. There is in general no canonical choice of $\Gamma$, and the answer depends on the choice.
\item To each (non-degenerate) saddle point $x_{\alpha}$ of $S(x)$ we can associate a Lefschetz thimble $\Gamma_{\alpha}$, defined by the downward gradient flow of the Morse function $h=\textrm{Re}(iS/\hbar)$ starting from $x_{\alpha}$. The integral $I_{\Gamma_{\alpha}}$ over the thimble is always convergent, and its asymptotic expansion as $\hbar\to 0$ is the perturbative expansion around the saddle point $x_{\alpha}$.
\item The thimbles form a basis of the (relative) homology of convergent contours. Any contour can be written as $\Gamma=\sum_{\alpha} n_{\alpha} \Gamma_{\alpha}$ with integers $n_{\alpha}=\langle \Gamma, \Gamma^{\vee}_{\alpha}\rangle$ computed as intersection numbers with the dual thimbles $\Gamma^{\vee}_{\alpha}$, so that
\be
I_{\Gamma}=\sum_{\alpha} n_{\alpha} \, I_{\Gamma_{\alpha}} \;.
\label{I_thimble_decomp}
\ee
This is the same structure as the trans-series \eqref{transseries}.
\item Here we assume a generic phase of $\hbar$, so that no flow line connects two different saddle points. The integers $n_{\alpha}$ can jump when we vary the phase of $\hbar$ across such special values (the Stokes phenomenon), and this is the mechanism behind the resurgence.
\item When the action is multi-valued, the discussion above should be applied on a cover of the space of variables on which the action becomes single-valued. Each saddle point then lifts to infinitely many saddle points, and the coefficients of the thimble decomposition involve phases depending on the parameters (section \ref{subsec.multivalued}).
\end{itemize}

\paragraph{Lefschetz Thimbles in CS Theory}

Let us now come back to the CS theory. Again, 
one needs to specify the integration contour
$\Gamma$ such that the partition function
\beq
Z_{\Gamma}[M] = \int_{\Gamma} \mathcal{D} \CA\mathcal{D} \bCA\,\,  e^{i L_{\rm CS}[\CA, \bCA]}%
\label{Z_cCS}
\eeq
is convergent. Here the integration contour $\Gamma$ should be middle-dimensional
in the infinite-dimensional space of complexified gauge fields on $M$.
In our complexified setup there is no canonical choice of such $\Gamma$,
and the theory will in general depend on the choice of the integration contour.

We expect that the basis for such an integration contour is given by Lefschetz thimbles
associated with the saddle points in the complexified field configurations.
Since the complexification of a complex group is a product of two copies of the complex group
($(G_{\bC})_{\bC}=G_{\bC}\times G_{\bC}$; see section \ref{subsec.complexification} for the finite-dimensional counterpart), we can discuss holomorphic and anti-holomorphic pieces 
separately in the discussion of thimbles.

In order to specify the Lefschetz thimble, we should solve the downward gradient flow equation
for the Morse functional 
\be
h [\CA]= \textrm{Re}\left(\frac{i}{\hbar} \textrm{CS}(\CA)\right) \;, \quad \textrm{CS}(\CA):=\int_M \textrm{Tr}\left(\mathcal{A} \wedge d\mathcal{A}+\frac{2}{3}
\mathcal{A}\wedge \mathcal{A}\wedge \mathcal{A}\right)\;.
\label{ch_Morse}
\ee
In the following we set $\hbar$ to be real and positive for simplicity (a phase of $\hbar$ can be incorporated as in \eqref{h_alpha} below), and drop the positive factor $1/\hbar$, which does not affect the thimbles. Then $h[\CA]=-\textrm{Im}(\textrm{CS}(\CA))$, and 
in terms of the real and imaginary parts $A$ and $\phi$ (recall $\CA=A + i\phi$) this is given by
\be
h [A, \phi]=  -2 \int_M \textrm{Tr}\left(A \wedge d\phi + A\wedge A\wedge \phi-\frac{1}{3} \phi \wedge \phi \wedge \phi \right) \;. 
\label{Morse_CS}
\ee

\paragraph{Multi-Valuedness of the CS Functional}

Before proceeding, we need to address a point which we have glossed over so far.
Recall from Lecture 1 that the CS functional is not invariant under the large gauge transformations.
As in Lecture 1 we take $G=\SU(N)$, with the trace normalized in the fundamental representation.
For a closed connected oriented 3-manifold $M$,
the gauge transformations $g: M\to G$ are classified up to homotopy by their degree $m\in \pi_0(\mathcal{G})\simeq H^3(M, \bZ) \simeq \bZ$,\footnote{For a general simply-connected group a single integer is not enough: for $G=\SU(2)\times \SU(2)$ and $M=S^3$, for example, we have $[S^3, G]\simeq \bZ\oplus \bZ$, with one integer for each simple factor.} and in our normalization 
\be
\textrm{CS}(\CA^{g})=\textrm{CS}(\CA)+8\pi^2 m \;.
\label{CS_shift}
\ee
The CS functional is therefore a multi-valued function on the space $\mathcal{A}/\mathcal{G}$ of gauge fields modulo gauge transformations,
and only its exponential with a suitably quantized coefficient is single-valued.
For the compact gauge group this was the origin of the quantization of the level $k$.

This is harmless as long as we integrate over the original integration cycle with integer $k$.
For the Lefschetz thimbles, however, it causes some complications. All of the features discussed below can be checked by hand in the Bessel integral above (see also section \ref{subsec.multivalued}).

In the complexified theory the holomorphic and the anti-holomorphic gauge fields $\CA$ and $\widetilde{\CA}$ (the latter replacing $\bCA$ after the complexification) are independent, and so are their large gauge transformations, with degrees $m$ and $\widetilde{m}$.
Under such a transformation, the exponent of the path integral changes as (recall \eqref{hh})
\be
\frac{i}{\hbar}\textrm{CS}(\CA)+\frac{i}{\bhbar}\textrm{CS}(\widetilde{\CA})
\to 
\frac{i}{\hbar}\textrm{CS}(\CA)+\frac{i}{\bhbar}\textrm{CS}(\widetilde{\CA})
+ \pi i (k+i\sigma)\, m + \pi i (k-i\sigma)\, \widetilde{m} \;.
\label{exponent_shift}
\ee
Since the shift does not depend on the fields, the differential of the Morse function, and hence the flow equations below, are not affected. What is not well-defined on $\mathcal{A}/\mathcal{G}$ is the value of the exponent itself.
For real $k$ and $\sigma$, the real part of the shift, $-\pi \sigma (m-\widetilde{m})$, does not vanish when $m\ne \widetilde{m}$, so the Morse function is defined only up to additive constants.
This does not affect the convergence along a given flow: replacing $h$ by $h+C$ does not change the condition $h\to -\infty$, and the integral is only multiplied by a non-zero constant.
It does, however, affect the weight assigned to each critical point, and hence the relative coefficients of the contributions from different critical points.
Moreover, for non-integer $k$ the integrand itself is not single-valued, and this is the situation we are interested in when we analytically continue in the level (recall the comment below \eqref{hbark}).

The resolution \cite{Witten:2010cx} is to work on the cover $\widehat{\mathcal{A}/\mathcal{G}}=\mathcal{A}/\mathcal{G}_0$, where $\mathcal{G}_0$ is the group of gauge transformations of degree zero (for $\CA$ and $\widetilde{\CA}$ separately).
On this cover the CS functional and the Morse function are single-valued, and the discussion of the Lefschetz thimbles applies.
Each flat connection $\alpha$ now lifts to infinitely many critical points $(\alpha, m)$ with $m\in \bZ$, related to each other by the deck transformations \eqref{CS_shift}, with
\be
F^{(-1)}_{(\alpha, m)}=F^{(-1)}_{\alpha}+8\pi^2 i\, m \;.
\ee
The corresponding thimbles $\Gamma_{(\alpha, m)}$ are the translates of $\Gamma_{(\alpha, 0)}$ by the deck transformations, and the integrals over them differ by the multiplicative factor $e^{8\pi^2 i m/\hbar}=e^{\pi i (k+i\sigma) m}$. For real $\sigma$ the absolute value of this factor is $e^{-\pi\sigma m}$, so different lifts contribute with different magnitudes.
Expanding an integration cycle $\Gamma$ on the cover in terms of the thimbles of the holomorphic and the anti-holomorphic parts, we obtain
\be
Z_{\Gamma}[M]=\sum_{\alpha, \widetilde{\alpha}} \left( \sum_{m, \widetilde{m}\in \bZ} n_{(\alpha, m; \widetilde{\alpha}, \widetilde{m})}\, e^{\pi i (k+i\sigma)\, m + \pi i (k-i\sigma)\, \widetilde{m}} \right)
Z_{\alpha}[\hbar]\, \widetilde{Z}_{\widetilde{\alpha}}[\bhbar] \;,
\label{Z_lift}
\ee
where $Z_{\alpha}[\hbar]$ ($\widetilde{Z}_{\widetilde{\alpha}}[\bhbar]$) is the integral over the thimble $\Gamma_{(\alpha, 0)}$ ($\widetilde{\Gamma}_{(\widetilde{\alpha}, 0)}$), whose asymptotic expansion is the perturbative expansion \eqref{Zpert}, and $n_{(\alpha, m; \widetilde{\alpha}, \widetilde{m})}$ are integers.
Comparing with the trans-series \eqref{Z_block}, we see that the coefficients $C_{(\alpha, \balpha; \beta, \overline{\beta})}$ are built from integers and the factors $e^{\pi i (k\pm i\sigma) m}$. Note that these factors depend on $\hbar$, since $e^{\pi i (k+i\sigma) m}=e^{8\pi^2 i m/\hbar}$. If we count each lift $(\alpha, m)$ as a separate saddle point, the coefficients are $\hbar$-independent integers within a fixed Stokes chamber; once we group the lifts as in \eqref{Z_lift}, the coefficients depend on $\hbar$.

The lift also matters for the integration cycle. The original integration cycle consists of the real connections ($\widetilde{\CA}=\bCA$), and a large gauge transformation of the real connection acts on $\CA$ and $\widetilde{\CA}$ simultaneously, with $m=\widetilde{m}$. For integer $k$ the factor in \eqref{exponent_shift} with $m=\widetilde{m}$ is $e^{2\pi i k m}=1$, so that the integrand is invariant under these diagonal deck transformations. We can therefore work on the quotient of the cover by the diagonal deck transformations, where the original integration cycle is a closed cycle.
For non-integer $k$ this is no longer possible, and we have to work on the cover itself. There the original cycle does not lift to a closed cycle: just as the lift of the circle in the Bessel example is a segment with two different endpoints (appendix \ref{subsec.multivalued}), a path in $\mathcal{A}/\mathcal{G}$ that closes up only up to a large gauge transformation lifts to an open path on the cover. One therefore has to specify a convergent (relative) cycle on the cover, for example by completing the lifted segment as in the appendix, where we attached two half-lines to the segment. Different choices give different analytic continuations in $k$, and the analytic continuation of the CS theory away from integer levels is fixed only after we choose such a cycle.

\paragraph{Flow Equations}

Let us introduce a `time' parameter $s\in (-\infty, 0]$,
and consider a one-parameter family of complex gauge fields $\CA(s, x)=A(s,x)+ i \phi(s,x)$
on $(-\infty, 0]\times M$. In the following we often 
omit the $x$-dependence and write simply $A(s), \phi(s)$.
We use the downward flow as in appendix \ref{app.integrals}: $\CA(s)$ approaches a critical point (a flat connection, together with its lift to the cover) as $s\to -\infty$, and the thimble is the set of the values $\CA(0)$ at the other end.
In terms of $y:=-s$ the flow lives on $\bR_{\ge 0}\times M$, with the critical point at $y\to \infty$ and the end point at $y=0$; this is the half-space which will appear in Lecture 3.

The flow equations read
\be
\frac{\partial A(s)}{\partial s}&= -\star_3 \frac{\delta}{\delta A(s)} h[A(s), \phi(s)] \;, \\
\frac{\partial \phi(s)}{\partial s}&= -\star_3 \frac{\delta}{\delta \phi(s)} h[A(s), \phi(s)] \;,
\label{flow_Aphi}
\ee
where $\star_3$ denotes the Hodge star operator in three dimensions.\footnote{Recall also that the CS action, when written in components, has the totally anti-symmetric epsilon tensor \eqref{LCS_new}.
This gives the Hodge star $\star_3$, which ensures that both sides of  \eqref{flow_Aphi} are one-forms.}

Using the expression \eqref{Morse_CS} we obtain
\be
\frac{\partial A(s)}{\partial s} &= 2 \star_3\left( d\phi+A\wedge \phi + \phi\wedge A\right)=2 \star_3 d_A \phi   \;,\\
\frac{\partial \phi(s)}{\partial s}& = 2 \star_3 \left(dA +A\wedge A-\phi\wedge \phi \right)=2 \star_3 \left(F-\phi\wedge \phi \right) \;,
\ee
where $F=dA+ A\wedge A$, and $d_A=d+[A, -]$ with the graded commutator, so that $d_A\phi=d\phi+A\wedge\phi+\phi\wedge A$ for a one-form $\phi$. We can absorb the constant factor of $2$ by redefining the time $s$ (note that such a rescaling does not affect the Lefschetz thimble, which is determined by the flow lines and not by their parametrization), and we obtain
\be
\frac{\partial A}{\partial s} &=  \star_3 d_A \phi  \;,\\
\frac{\partial \phi}{\partial s}& =  \star_3 \left(F-\phi\wedge \phi\right) \;,
\label{CS_flow}
\ee

Let us next discuss the role of the complexified gauge group $G_{\bC}$.
The gradient is defined with the $L^2$ metric, which is invariant only under the compact gauge group $G$ (where $G$ is the compact real form of $G_{\bC}$). A general complex gauge transformation therefore does not map a solution of \eqref{CS_flow} to another solution, and we cannot simply divide the space of flows by $G_{\bC}$.
The complex gauge group enters only through the critical points.
These are the flat $G_{\bC}$ connections, which come in $G_{\bC}$-orbits, and the moduli space of flat connections is the quotient by $G_{\bC}$.
A variant of the standard theorem about the GIT quotient\footnote{It is useful to discuss this statement concretely in a simpler finite-dimensional example. The K\"ahler quotient construction of the conifold (reviewed e.g.\ in section 2.5.1 of \cite{Hashimoto:2014nwa}) is one such example.}
states that this quotient can be equivalently described as a quotient by $G$, once we add one more equation:
\be
\Big\{ F-\phi\wedge\phi=0,\ d_A\phi=0 \Big\} /\!\!/ G_{\bC}
=\Big\{ F-\phi\wedge\phi=0,\ d_A\phi=0, \,\, \mu=0  \Big\} / G \;.
\ee
Here $\mu$ is the moment map for the $G$ action (it transforms in the adjoint representation of $G$, so that its zero locus is preserved by $G$),
and is given by
\be
\mu= \star_3 \, d_A \star_3 \phi\;.
\label{mu}
\ee
In other words, in each $G_{\bC}$-orbit of flat connections we can find a representative with $\mu=0$, which is unique up to $G$.\footnote{More precisely, this statement holds only for polystable $G_{\bC}$-orbits, which for flat connections means that the holonomy is completely reducible. This is why the character variety, rather than the naive orbit space, appears in \eqref{cM_flat}.}

Next, the moment map is conserved along the flow. This is because its variation along the gradient of $h$ is the derivative of $h$ along an infinitesimal imaginary gauge transformation $\epsilon\to i\epsilon$ (this follows from \eqref{H_eq} below), and this vanishes because $\textrm{CS}(\CA)$ is invariant under infinitesimal $G_{\bC}$ gauge transformations.
Therefore a flow which starts from a critical point with $\mu=0$ stays on $\mu=0$.
Summarizing, we are led to consider
\be
\frac{\partial A}{\partial s} &=  \star_3 d_A \phi  \;,\\
\frac{\partial \phi}{\partial s}& =  \star_3 \left(F-\phi\wedge \phi\right) \;, \\
d_A \star_3 \phi &=0 \;,
\label{KW_reduced}
\ee
modulo the (time-independent) $G$ gauge transformations, which do preserve the flow equations.

We still need to explain the expression for the moment map \eqref{mu}.
First, on the space of $(A, \phi)$ we can define a symplectic form by
\be
\omega= \int_M \textrm{Tr} (\delta A\wedge \star_3 \delta \phi) \;.
\label{omega}
\ee
Here $\delta A$ and $\delta \phi$
represent the infinitesimal variations 
of $A$ and $\phi$, respectively (we use the symbol $\delta$ to distinguish it from the exterior derivative $d$ on $M$).
The metric is given by
\be
ds^2=\int_M \textrm{Tr} (\delta \mathcal{A}\wedge \star_3 \delta \overline{\mathcal{A}}) \;.
\ee

In other words, $A$ and $\phi$ are canonically conjugate variables, just like the momentum $p$ and the coordinate $x$ with the symplectic form $\omega=dp\wedge dx$ (so that $A$ corresponds to $p$ and $\phi$ to $x$).
Note that the symplectic form \eqref{omega} is preserved by $G$, but not necessarily by a general element of $G_{\bC}$.

Now the moment map generates the $G$-gauge transformation on $(A, \phi)$.
By decomposing the complex version of the gauge transformation
$\delta_{\epsilon} \CA= d\epsilon+[\CA, \epsilon]$
into real and imaginary parts (recall that $\epsilon$ here takes values in the Lie algebra $\mathfrak{g}$ of $G$, not of $G_{\bC}$),
we find 
$\delta_{\epsilon} A= d_A \epsilon, \delta_{\epsilon} \phi=[\phi, \epsilon]$.

This means that the moment map $\mu$, or more precisely the Hamiltonian
\be
H_{\epsilon}:=\int_M \textrm{Tr}(\epsilon\, \mu)\, \textrm{vol}_M=\int_M \textrm{Tr}(\epsilon\, d_A \star_3 \phi) \;,
\label{H_eps}
\ee
should generate this transformation through Hamilton's equations\footnote{
In the textbook description of the moment map we need to carefully distinguish between the Lie algebra $\mathfrak{g}$
of $G$, and the dual $\mathfrak{g}^{*}$ of $\mathfrak{g}$. For us this is unnecessary since we identify $\mathfrak{g}$ and its dual by the Killing form \eqref{TrTT}. Note that we are discussing the $G$-action, not the $G_{\bC}$-action.} \footnote{If these equations look unfamiliar, recall the textbook form of Hamilton's equations
\be
&\frac{\partial H(x,p)}{\partial x} = - \frac{dp}{d t} \;, \quad
\frac{\partial H(x,p)}{\partial p}  =  \frac{dx}{d t}  \;,
\ee
with $\phi$ playing the role of $x$ and $A$ that of $p$.}
\be
\delta H_{\epsilon}=\int_M \textrm{Tr}\left(\delta A\wedge \star_3\, \delta_{\epsilon}\phi\right)-\int_M \textrm{Tr}\left(\delta\phi\wedge \star_3\, \delta_{\epsilon}A\right)
\label{H_eq}
\ee
for arbitrary variations $\delta A$ and $\delta\phi$; schematically, $\partial H_{\epsilon}/\partial A=\delta_{\epsilon}\phi=[\phi, \epsilon]$ and $\partial H_{\epsilon}/\partial \phi=-\delta_{\epsilon}A=-d_A\epsilon$.
In \eqref{H_eps} we used $\star_3\, \mu=d_A\star_3\phi$; note that the integrand is now a three-form, as it should be.

Let us check that \eqref{mu} satisfies \eqref{H_eq}. Integrating by parts on the closed manifold $M$, we have
\be
H_{\epsilon}=\int_M \textrm{Tr}(\epsilon\, d_A \star_3 \phi)=-\int_M \textrm{Tr}(d_A \epsilon\wedge \star_3 \phi) \;.
\ee
The variation with respect to $\phi$ gives $-\int_M \textrm{Tr}(d_A\epsilon \wedge\star_3 \delta\phi)=-\int_M \textrm{Tr}(\delta\phi \wedge\star_3 d_A\epsilon)$, which is the second term of \eqref{H_eq}.
For the variation with respect to $A$ we use $\delta(d_A\epsilon)=[\delta A, \epsilon]$, and find
$-\int_M \textrm{Tr}([\delta A, \epsilon]\wedge \star_3\phi)=\int_M \textrm{Tr}(\delta A\wedge \star_3[\phi, \epsilon])$, which is the first term.

Interestingly, the three-dimensional equations  \eqref{KW_reduced} can be cast in a more four-dimensional manner \cite{Witten:2010cx,Witten:2010zr}.
Let us as before choose the coordinates of $N:=(-\infty, 0]\times M$ to be 
$s, x=(x^1, x^2, x^3)$. Then \eqref{KW_reduced} can be written as
\be
&F-\phi\wedge \phi-\star_4 d_A \phi=0 \;, \\
&d_A \star_4 \phi =0 \;.
\label{KW_simple}
\ee
Here $\star_4$ is the four-dimensional Hodge star operator, defined with respect to the volume form
$ds\wedge dx^1\wedge dx^2\wedge dx^3$, so that for example $\star_4 (dx^1\wedge dx^2)=ds \wedge dx^3$ and $\star_4 (ds\wedge dx^3)=dx^1\wedge dx^2$.\footnote{With this orientation, the boundary $\{s=0\}\times M$ of $N$, with the outward normal $\partial_s$, carries the original orientation of $M$, so that Stokes' theorem $\int_N d\omega=\int_M \omega$ holds without an extra sign. This will be important in Lecture 3.}
Both $A$ and $\phi$ are now regarded as four-dimensional one-forms, 
and \eqref{KW_simple} is covariant in four dimensions.
In order to go back to \eqref{CS_flow}, we need to break part of this four-dimensional covariance, and 
set the time components to zero: $A_s=\phi_s=0$. Here $A_s=0$ is a gauge choice (the temporal gauge), whereas $\phi_s$ transforms in the adjoint representation and cannot be removed by a gauge transformation. That $\phi_s=0$ for the solutions relevant to us follows instead from a vanishing theorem, given suitable boundary conditions \cite[section 4.1]{Witten:2010cx}; see also Lecture 3. 

Let us check this for the flat metric.
The $x^1x^2$-component of the first equation of \eqref{KW_simple} reads
\be
(F-\phi\wedge \phi)_{12}=(\star_4 d_A \phi)_{12}=(d \phi+A\wedge \phi+ \phi\wedge A)_{s3} \;.
\ee
Since $A_s=\phi_s=0$, we have $(A\wedge \phi+\phi\wedge A )_{s3}=0$ and $(d \phi)_{s3}=\partial_s \phi_3-\partial_3\phi_s=\partial_s \phi_3$,
leading to 
\be
(F-\phi\wedge \phi)_{12}=\partial_s \phi_3 \;.
\ee
This is the $x^3$-component of the second equation of \eqref{CS_flow}, since $(\star_3 B)_3=B_{12}$ for a two-form $B$ on $M$.
Similarly, the $sx^3$-component gives $F_{s3}=\partial_s A_3=(d_A\phi)_{12}$, which is the first equation of \eqref{CS_flow}.
Finally, since $\star_4\phi=-ds\wedge \star_3\phi$ for $\phi_s=0$, the second equation of \eqref{KW_simple} reduces to the moment map condition $d_A\star_3\phi=0$.

We can make the discussion slightly more general by replacing the Morse function by
\be
h^{\alpha} [\CA]= \textrm{Re}(i e^{i\alpha} \textrm{CS}(\CA)) = - \textrm{Im}(e^{i\alpha} \textrm{CS}(\CA)) \;.
\label{h_alpha}
\ee
This amounts to an overall phase rotation $e^{i\alpha}$ of the action, or equivalently
an overall rotation $e^{-i\alpha}$ of the Planck constant $\hbar$. 
Repeating similar computations, we eventually find a
one-parameter family of differential equations,
known as the Kapustin-Witten (KW) equations \cite{Kapustin:2006pk}:\footnote{One finds that the KW equations (with appropriate boundary conditions) define an elliptic boundary-value problem.
This means that the analysis of the Lefschetz thimbles in our infinite-dimensional setup is similar to the finite-dimensional examples discussed before.}
\be
&\mathcal{V}^+:=(F-\phi\wedge \phi +t d_A \phi)^{+}=0 \;,\\
&\mathcal{V}^-:=(F-\phi\wedge \phi-t^{-1} d_A \phi)^{-}=0 \;, \\
&\mathcal{V}^0:=d_A \star_4 \phi=0 \;.
\label{KW}
\ee
Here for a two-form $B$ we define its self-dual (anti-self-dual) part $B^+$ ($B^-$) by
$B^+=(B+\star_4 B)/2$ ($B^-=(B-\star_4 B)/2$).
This equation contains a complex parameter $t$, and we leave it as an exercise to 
identify the relation between the parameter $\alpha$ in \eqref{h_alpha}
and $t$. Note that for $t=-1$ this reduces to the equation \eqref{KW_simple} above.
The three-dimensional equations \eqref{KW_reduced}
are sometimes called the reduced KW equations.

When $\phi=0$ the KW equations reduce to $F^{+}=F^{-}=0$, namely the flatness of the four-dimensional connection. For general $\phi$, the KW equations can be regarded as a generalization of the familiar instanton equations $F^{+}=0$ (or $F^{-}=0$), now coupled to the additional one-form field $\phi$. Just as in the case of instantons, the moduli spaces of solutions to the KW equations are expected to produce interesting invariants of the underlying manifolds \cite{Witten:2011zz,Gagliardo:2012uhl,Bleher:2024ins}. For us, what matters is that the solutions to the KW equations on $\bR_{\ge 0}\times M$ (with the boundary conditions discussed in Lecture 3) describe the Lefschetz thimbles of the CS path integral.

\subsection*{Suggested References}

The discussion of this lecture follows closely the paper by Witten \cite{Witten:2010cx}, which contains a detailed discussion of the integration contours in complex CS theory. 
For the resurgence and trans-series see e.g.\ \cite{MR3526111,Aniceto:2018bis}, and for the application of the resurgence to the CS theory see e.g.\ \cite{Gukov:2016njj,Gang:2017hbs}.
The perturbative invariants $F^{(n)}_{\alpha}$ of complex CS theory are discussed e.g.\ in \cite{Dimofte:2009yn,Dimofte:2012qj,Gang:2017cwq}.

\section{Lecture 3: 3d CS as a Boundary Theory of 4d $\mathcal{N}=4$ SYM} \label{sec.Lec3}

In the previous lecture we found that the Lefschetz thimbles for the 3d complex CS theory on $M$ are determined by the 
KW equations on the four-manifold $\bR_{\ge 0} \times M$. 
This suggests that the 3d CS theory is closely related to a four-dimensional theory. This is indeed the case:
the KW equations are the equations for a certain topologically-twisted version of the 4d $\mathcal{N}=4$ supersymmetric Yang-Mills theory,
and the 3d CS theory arises on its boundary.

The KW equations arise as the BPS equations for the 
``topologically-twisted 4d $\mathcal{N}=4$ supersymmetric Yang-Mills theory (SYM)''
on $\mathbb{R}\times M$. To save space, let us call this theory the KW theory, although this naming may not be standard.
Historically such a topological twist
was introduced in the study of the geometric Langlands correspondence 
via the S-duality of 4d $\CN=4$ theory \cite{Kapustin:2006pk}, and for this reason this twist is sometimes called
the geometric Langlands (GL) twist.
The parameter $t$ in \eqref{KW} parametrizes the choice of this topological twist.\footnote{Here is a remark for those who are familiar with the concept of the topological twist. In the topological twist (discussed first by \cite{Marcus:1995mq,Blau:1996bx}) we mix the $\SO(4)$ rotation symmetry
of the four-manifold with part of the $\SO(6)\supset \SO(2)\times \SO(4)$
R-symmetry, by identifying the rotation group $\SO(4)$ with the $\SO(4)$ subgroup of the R-symmetry. Under the decomposition $\SO(6)\supset \SO(4)\times \SO(2)$, 
the $\bm{4}$ representation of $\SO(6)\simeq \SU(4)$
decomposes as $(\bm{2}, \bm{1})_{1} \oplus (\bm{1}, \bm{2})_{-1}$ under $\SO(4)\times \SO(2)\simeq \SU(2)\times \SU(2)\times \U(1)$, and the
$\bm{6}=\wedge^2 \bm{4}$ representation as $(\bm{2}, \bm{2})_0\oplus (\bm{1}, \bm{1})_{2}\oplus (\bm{1}, \bm{1})_{-2}$. After the twist, the four scalars in $(\bm{2}, \bm{2})_0$ become the one-form $\phi$, while the remaining two scalars form the complex scalar mentioned below.
The twisted theory has two scalar supercharges, and the parameter $t$ specifies which linear combination of them we use. More geometrically, $t$ parametrizes the $\mathbb{CP}^1$-worth of complex structure in the Hitchin moduli space, which is known to be hyperK\"ahler.}

In these lectures we will not discuss the details of this theory. Let us nevertheless make a few comments
which are helpful for a minimal understanding of our setup.

First, the bosonic fields of the KW theory are given by $A$ and $\phi$, which are one-forms on the four-manifold $N$,
as we have discussed so far.\footnote{The actual KW theory contains an extra complex scalar, but this scalar does not play any role in these lectures.}
In this lecture we follow the conventions of \cite{Kapustin:2006pk}: the gauge field is anti-hermitian, and $\textrm{Tr}$ is the trace in the fundamental representation, which is negative-definite (this differs in sign from \eqref{TrTT}). The bosonic part of the action is then
\be
I=&-\frac{1}{g_{\rm YM}^2}\int_{N} d^4x\, \sqrt{g} \, \textrm{Tr} 
\left(
\frac{1}{2} F_{\mu\nu} F^{\mu \nu}+ D_{\mu}\phi_{\nu} D^{\mu} \phi^{\nu}
+R_{\mu\nu} \phi^{\mu}\phi^{\nu} +\frac{1}{2} [\phi_{\mu}, \phi_{\nu}]^2 
\right) \\
&+\frac{i\theta}{8\pi^2}\int_N \textrm{Tr}\, F\wedge F \;,
\label{I_SYM}
\ee
where $\mu, \nu$ are four-dimensional indices, $g$ is the metric on $N$, $R_{\mu\nu}$ is its Ricci tensor, $g_{\rm YM}$ is the Yang-Mills gauge coupling constant and $\theta$ is the theta angle.

To see the relation with the KW equations, let us write the curvature of the complex connection $\CA=A+i\phi$ as
\be
\mathcal{F}:=d\CA+\CA\wedge \CA=\Phi+i\Psi \;, \quad \Phi:=F-\phi\wedge\phi \;, \quad \Psi:=d_A\phi \;,
\ee
so that $\mathcal{V}^{+}=(\Phi+t\Psi)^{+}$ and $\mathcal{V}^{-}=(\Phi-t^{-1}\Psi)^{-}$.
Using $\int \textrm{Tr}(B^{+}\wedge \star_4 C^{-})=0$ and 
$\int \textrm{Tr}(B\wedge B)=\int \textrm{Tr}(B^{+}\wedge \star_4 B^{+})-\int \textrm{Tr}(B^{-}\wedge \star_4 B^{-})$
for two-forms $B, C$, a short computation gives
\be
&\int_N \textrm{Tr}\left(
\frac{2t^{-1}}{t+t^{-1}}\, \mathcal{V}^{+}\wedge \star_4 \mathcal{V}^{+}
+\frac{2t}{t+t^{-1}}\, \mathcal{V}^{-}\wedge \star_4 \mathcal{V}^{-}
\right) \\
&\quad =\int_N \textrm{Tr}\left(\Phi\wedge \star_4\Phi+\Psi\wedge \star_4\Psi\right) 
 -\frac{t-t^{-1}}{t+t^{-1}} \int_N \textrm{Tr}\left(\Phi\wedge\Phi-\Psi\wedge\Psi\right)
+\frac{4}{t+t^{-1}}\int_N \textrm{Tr}\left(\Phi\wedge\Psi\right) \;.
\label{KW_squares}
\ee
After adding $\int_N \textrm{Tr}(\mathcal{V}^{0}\wedge \star_4\mathcal{V}^{0})$ to both sides, the first term on the right-hand side reproduces the bracket in \eqref{I_SYM}, up to a total derivative. A direct computation shows
\be
&\textrm{Tr}\left(\Phi\wedge \star_4\Phi+\Psi\wedge \star_4\Psi+\mathcal{V}^{0}\wedge \star_4\mathcal{V}^{0}\right) \\
&\quad =\textrm{Tr}
\left(
\frac{1}{2} F_{\mu\nu} F^{\mu \nu}+ D_{\mu}\phi_{\nu} D^{\mu} \phi^{\nu}
+R_{\mu\nu} \phi^{\mu}\phi^{\nu} +\frac{1}{2} [\phi_{\mu}, \phi_{\nu}]^2 
\right) \sqrt{g}\, d^4x
+ \nabla_{\mu} J^{\mu} \, \sqrt{g}\, d^4x \;, \\
&J^{\mu}:= \textrm{Tr}\left(\phi^{\mu} D_{\nu}\phi^{\nu} - \phi_{\nu} D^{\nu}\phi^{\mu}\right) \;.
\label{J_current}
\ee
To derive this, integrate by parts the cross term $-\textrm{Tr}(D_{\mu}\phi_{\nu}D^{\nu}\phi^{\mu})$ in $\Psi\wedge\star_4\Psi$ and the term $\textrm{Tr}(D_{\mu}\phi^{\mu})^2$, and use $[D_{\mu}, D_{\nu}]\phi^{\rho}=[F_{\mu\nu}, \phi^{\rho}]+R^{\rho}{}_{\sigma\mu\nu}\phi^{\sigma}$: the Riemann tensor gives the Ricci term, while the $F$-term cancels the cross term $-\textrm{Tr}(F^{\mu\nu}[\phi_{\mu}, \phi_{\nu}])$ in $\Phi\wedge\star_4\Phi$ \cite{Kapustin:2006pk}. Note that \eqref{KW_squares} itself holds pointwise, without any total derivative. The other two terms are locally total derivatives, since they are the real and imaginary parts of
\be
\textrm{Tr}(\mathcal{F}\wedge \mathcal{F})=\textrm{Tr}(\Phi\wedge\Phi-\Psi\wedge\Psi)+2i\, \textrm{Tr}(\Phi\wedge\Psi)
=d\, \textrm{Tr}\left(\CA\wedge d\CA+\frac{2}{3}\CA\wedge\CA\wedge\CA\right) \;.
\label{FF_complex}
\ee
Here the last equality holds locally, in a trivialization of the bundle; on a non-trivial bundle $\textrm{Tr}(\mathcal{F}\wedge \mathcal{F})$ is closed and need not be globally exact. Its de Rham class is the obstruction to exactness, and its periods enter the level quantization in Lecture 1. What is globally exact is the difference $\textrm{Tr}(\mathcal{F}\wedge \mathcal{F})-\textrm{Tr}(F\wedge F)$, which is $d$ of a gauge-invariant three-form, since $\CA-A=i\phi$ is a globally defined adjoint-valued one-form. Therefore, on a closed four-manifold the integral of \eqref{FF_complex} is a characteristic number, which does not change under the deformation from $A$ to $\CA$, and we have $\int_N\textrm{Tr}(\Phi\wedge\Phi-\Psi\wedge\Psi)=\int_N \textrm{Tr}(F\wedge F)$ and $\int_N \textrm{Tr}(\Phi\wedge\Psi)=0$.
Putting everything together, on a closed four-manifold we obtain
\be
I=&-\frac{1}{g_{\rm YM}^2}\int_{N} \textrm{Tr}
\left(
\frac{2t^{-1}}{t+t^{-1}}\, \mathcal{V}^{+}\wedge \star_4 \mathcal{V}^{+}
+\frac{2t}{t+t^{-1}}\, \mathcal{V}^{-}\wedge \star_4 \mathcal{V}^{-}
+\mathcal{V}^{0}\wedge \star_4 \mathcal{V}^{0}
\right) \\
&+\frac{i\mathcal{K}}{4\pi} \int_{N} \textrm{Tr}\, F\wedge F \;,
\label{L_KW}
\ee
where
\be
\mathcal{K}
:=\frac{\theta}{2\pi}+ i \frac{4\pi }{g_{\rm YM}^2} \left( \frac{t-t^{-1}}{t+t^{-1}} \right)
=\frac{\tau+\btau}{2}+ \frac{\tau-\btau}{2} \left( \frac{t-t^{-1}}{t+t^{-1}} \right) \;,
\ee
and we defined the complexified gauge coupling $\tau$ by
\be
\tau=\frac{\theta}{2\pi}+i \frac{4\pi }{g_{\rm YM}^2} \;.
\label{tau}
\ee
For $\phi=0$ and $t=1$, for example, the first term of \eqref{L_KW} becomes the Yang-Mills action $-g_{\rm YM}^{-2}\int_N \textrm{Tr}(F\wedge\star_4 F)$, and the $t$-dependent topological term vanishes.
For real $t$ the coefficients $2t^{-1}/(t+t^{-1})=2/(t^2+1)$ and $2t/(t+t^{-1})=2t^2/(t^2+1)$ are positive. The first term of \eqref{L_KW} is then a sum of squares and is non-negative, so the solutions of the KW equations minimize the action in each topological sector, and are in particular its saddle points.\footnote{This is the same argument as for the pure Yang-Mills theory. There, the action $\int \textrm{Tr}\, F\wedge \star_4 F$ can be written as $2\int \textrm{Tr}\, F^{+}\wedge \star_4 F^{+}$ up to the topological term $\int \textrm{Tr}\, F\wedge F$, so that the 
anti-self-dual connections (instantons) satisfying $F^{+}=0$ minimize the action in each topological sector.}
While the metric on $N$ appears in \eqref{L_KW}, the theory is actually independent of the 
choice of the metric, since the KW theory is a TQFT.
The parameter $\mathcal{K}$ (denoted by $\Psi$ in \cite{Kapustin:2006pk}) is the only combination of $\tau$ and $t$ on which the twisted theory depends.

Let us now put the theory on $N=\bR_{\ge 0}\times M$. To avoid confusion with the twisting parameter $t$, we use the coordinate $s=-y\le 0$ of Lecture 2, with the orientation $ds\wedge dx^1\wedge dx^2\wedge dx^3$, so that the boundary $\{s=0\}\times M$ carries the original orientation of $M$.
Let us first cut the half-line to a finite interval $-L\le s\le 0$. The total derivatives in \eqref{KW_squares}, which we dropped for closed $N$, now give boundary terms at both ends. For example, by Stokes' theorem the topological term in \eqref{L_KW} gives
\be
\frac{i\mathcal{K}}{4\pi} \int_{[-L, 0] \times M} \textrm{Tr}\, F\wedge F 
=\frac{i\mathcal{K}}{4\pi}\Big( \textrm{CS}(A)\big|_{s=0}- \textrm{CS}(A)\big|_{s=-L} \Big)\;, 
\label{KCS}
\ee
with $\textrm{CS}(A)=\int_M \textrm{Tr}(A\wedge dA+\frac{2}{3}A\wedge A\wedge A)$ as before.
At first sight \eqref{KCS} is what we want: it has the form of the CS action \eqref{LCS_new}, with the level $k$ replaced by the complex parameter $\mathcal{K}$ (we have performed the same manipulation in \eqref{AtoF}, but now in the opposite direction).
However, this is not the end of the story. In Lecture 2 we found that the analytically-continued CS theory is a theory of the \emph{complex} connection $\CA=A+i\phi$, integrated over a Lefschetz thimble, whereas \eqref{KCS} is the CS functional of the \emph{real} connection $A$ and does not know about $\phi$ at all.
What is missing here are the other total derivatives in \eqref{KW_squares}. On a closed four-manifold they integrate to zero, and this is why only $\int \textrm{Tr}\, F\wedge F$ survived in \eqref{L_KW}. On a manifold with boundary they no longer drop out, and they give boundary terms that depend on $\phi$. We will see that these terms complete \eqref{KCS} into a functional of $\CA$, and that the 4d theory on the half-space reproduces the thimble integral of Lecture 2.
For simplicity we set $\theta=0$ from now on, as in \cite{Witten:2010zr}; we comment on $\theta\neq 0$ at the end of this lecture.

\paragraph{Warm-Up: Quantum Mechanics on a Half-Line}

Let us first explain the idea in finite dimensions. Consider a particle moving in $\mathbb{C}^n$, with complex coordinates $z=(z^1, \dots, z^n)$, and let $S(z)$ be a holomorphic function as in Appendix \ref{app.integrals}. We use the flat metric on $\mathbb{C}^n\simeq \mathbb{R}^{2n}$, and write $\nabla h$ for the gradient of the Morse function $h=\textrm{Re}(iS/\hbar)$.
Let the particle live on the half-line $s\in (-\infty, 0]$, with the Euclidean action
\be
I_{\rm QM}=\int_{-\infty}^{0} ds\, \frac{1}{2}\left( \left|\frac{dz}{ds}\right|^2 + |\nabla h|^2 \right) \;,
\ee
and require $z(s)$ to approach a critical point $z_{\alpha}$ of $S$ as $s\to -\infty$, while the boundary value $z(0)$ is left free.
Completing the square, we find
\be
I_{\rm QM}=\int_{-\infty}^{0} ds\, \frac{1}{2}\left| \frac{dz}{ds}+\nabla h \right|^2 - \int_{-\infty}^{0} ds\, \frac{dh}{ds}
=\int_{-\infty}^{0} ds\, \frac{1}{2}\left| \frac{dz}{ds}+\nabla h \right|^2 + h(z_{\alpha}) - h(z(0)) \;.
\label{QM_Bogomolny}
\ee
From this identity we learn two things.
\begin{itemize}
\item For any boundary value $z(0)$, the identity gives the lower bound $I_{\rm QM}\ge h(z_{\alpha})-h(z(0))$. The bound is attained if and only if $z(s)$ solves the downward gradient flow equation $dz/ds=-\nabla h$, which requires a flow line from $z_{\alpha}$ ending at $z(0)$. The set of such boundary values is the Lefschetz thimble $\Gamma_{\alpha}$.
\item On these solutions the action does not vanish, but is given by the boundary term: $e^{-I_{\rm QM}}=e^{h(z(0))-h(z_{\alpha})}$. This is a real weight. However, $\textrm{Im}(iS/\hbar)$ is constant along the flow (Appendix \ref{app.integrals}), so that on $\Gamma_{\alpha}$ we have $h(z)-h(z_{\alpha})=iS(z)/\hbar-iS(z_{\alpha})/\hbar$. Therefore, on the thimble the real weight coincides with the holomorphic weight:
\be
e^{-I_{\rm QM}}\big|_{\rm flow}=e^{iS(z(0))/\hbar}\, e^{-iS(z_{\alpha})/\hbar} \;.
\ee
\end{itemize}
If, moreover, the path integral of the quantum mechanics localizes on the solutions of the flow equation, we obtain
\be
\int \mathcal{D}z\, e^{-I_{\rm QM}} \;\propto\; \int_{\Gamma_{\alpha}} dz\, e^{iS(z)/\hbar} \;.
\ee
Such a localization does not hold for the bosonic quantum mechanics above, but it does hold for its supersymmetric extension, where the fluctuation determinants of the bosons are cancelled by those of the fermions \cite{Witten:2010zr}; we will not discuss this point further.
We thus find that the finite-dimensional integral over a thimble is reproduced by a one-dimensional theory on a half-line: the ``time'' $s$ is the flow parameter, the condition at $s=-\infty$ chooses the thimble, and the boundary value at $s=0$ becomes the integration variable.

\paragraph{Back to Four Dimensions}

The 4d theory on $N=\bR_{\le 0}\times M$ is an infinite-dimensional version of this quantum mechanics, where the role of $z$ is played by the complex connection $\CA=A+i\phi$ on $M$, and the role of $S$ by $\textrm{CS}(\CA)$.
To see this, let us keep the total derivatives in \eqref{KW_squares}. Up to an overall sign, the second and third terms on its right-hand side combine into
\be
\frac{t-t^{-1}}{t+t^{-1}}\, \textrm{Tr}\left(\Phi\wedge\Phi-\Psi\wedge\Psi\right) - \frac{4}{t+t^{-1}}\, \textrm{Tr}\left(\Phi\wedge\Psi\right)
=\textrm{Re}\left( e^{i\beta}\, \textrm{Tr}(\mathcal{F}\wedge \mathcal{F}) \right) \;, \quad
e^{i\beta}:=\frac{t+i}{t-i} \;,
\ee
where we used \eqref{FF_complex}. For real $t$, $e^{i\beta}$ is a phase. Since $\textrm{Tr}(\mathcal{F}\wedge\mathcal{F})=d\, \textrm{CS}(\CA)$ by \eqref{FF_complex}, Stokes' theorem gives, for $\theta=0$ and on $N=[-L, 0]\times M$ (with the boundary condition $\phi_s|_{s=0}=0$ explained below),
\be
I=&-\frac{1}{g_{\rm YM}^2}\int_{N} \textrm{Tr}
\left(
\frac{2t^{-1}}{t+t^{-1}}\, \mathcal{V}^{+}\wedge \star_4 \mathcal{V}^{+}
+\frac{2t}{t+t^{-1}}\, \mathcal{V}^{-}\wedge \star_4 \mathcal{V}^{-}
+\mathcal{V}^{0}\wedge \star_4 \mathcal{V}^{0}
\right) \\
&- \Big( h_t[\CA]\big|_{s=0} - h_t[\CA]\big|_{s=-L} \Big) \;,
\qquad h_t[\CA]:=\frac{1}{g_{\rm YM}^2}\, \textrm{Re}\left( e^{i\beta}\, \textrm{CS}(\CA) \right) \;.
\label{I_boundary}
\ee
Here $\CA$ in $h_t$ denotes the pull-back of the four-dimensional complex connection to $M$, namely its components along $M$. In \eqref{I_boundary} we have dropped the contribution of the total derivative $\nabla_{\mu}J^{\mu}$ in \eqref{J_current}, which is not topological. Let us check that this is justified. With the outward normal $\partial_s$ at $s=0$ and the product metric on $N$, it gives the boundary term
\be
&\frac{1}{g_{\rm YM}^2}\int_M \sqrt{g_M}\, d^3x\, J^{s}\Big|_{s=-L}^{s=0} \;, \\
&\int_M \sqrt{g_M}\, d^3x\, J^{s}
=\int_M \sqrt{g_M}\, d^3x\, \textrm{Tr}\left(\phi_s D^i\phi_i-\phi^i D_i\phi_s\right)
=2\int_M \sqrt{g_M}\, d^3x\, \textrm{Tr}\left(\phi_s D^i\phi_i\right) \;,
\ee
where $i$ runs over the directions along $M$, and we integrated by parts on the closed manifold $M$ in the last step. This vanishes if either $\phi_s$ or the moment map $\mu$ in \eqref{mu}, $\mu \propto D^i\phi_i$, vanishes on the boundary. At $s=-L\to -\infty$ it vanishes since the critical point $\alpha$ satisfies $\mu=0$. At $s=0$ we impose $\phi_s|_{s=0}=0$. Unlike $A_s$, the component $\phi_s$ is not a gauge degree of freedom, and this boundary condition alone does not determine $\phi_s$ in the interior. For solutions of the KW equations, however, it implies $\phi_s=0$ everywhere, by a vanishing theorem \cite[section 4.1]{Witten:2010cx}. Indeed, the KW equations imply a second-order equation for $\phi_s$; multiplying it by $\phi_s$ and integrating by parts over $N$ (with the product metric), we obtain
\be
\int_N \sqrt{g}\, d^4x\, \left( |D_{\mu}\phi_s|^2 + \sum_{i}\big|[\phi_i, \phi_s]\big|^2 \right)=0 \;,
\ee
where the boundary terms vanish because of $\phi_s|_{s=0}=0$ and the decay of $\phi_s$ as $s\to -\infty$. Hence $\phi_s=0$. The equation $\mathcal{V}^0=0$ then gives $D^i\phi_i=0$, namely $\mu=0$ on each slice of constant $s$, and the KW equations reduce to the gradient flow equations of Lecture 2.

The structure of \eqref{I_boundary} is the same as that of \eqref{QM_Bogomolny}, with $h$ replaced by $h_t$, which is a Morse function of the form \eqref{h_alpha} (up to normalization, and recalling that the sign of $\textrm{Tr}$ differs from that in Lecture 2). The first line is the infinite-dimensional counterpart of $\int ds\, |dz/ds+\nabla h|^2$, and its vanishing gives the KW equations, which are the gradient flow equations of $h_t$, as we saw in Lecture 2.

We can now see why the gauge field is complexified. When we complete the square, the squares $\mathcal{V}^{\pm}$ mix $F$ and $d_A\phi$, and the remaining cross terms combine into $\textrm{Tr}(\mathcal{F}\wedge\mathcal{F})$ for the complex curvature $\mathcal{F}$, rather than into $\textrm{Tr}(F\wedge F)$. Consequently, the boundary term is a functional of $\CA=A+i\phi$, and not of $A$ alone. The part of $h_t$ proportional to $\textrm{CS}(A)$ reproduces \eqref{KCS}: indeed $\textrm{Re}(e^{i\beta})=(t-t^{-1})/(t+t^{-1})$, so that $-\frac{1}{g_{\rm YM}^2}\textrm{Re}(e^{i\beta})\, \textrm{CS}(A)=\frac{i\mathcal{K}}{4\pi}\textrm{CS}(A)$ for $\theta=0$. The rest of $h_t$ comes from the difference
\be
\textrm{CS}(A+i\phi)-\textrm{CS}(A)=\int_M \textrm{Tr}\left( 2i\, \phi\wedge F - \phi\wedge d_A\phi - \frac{2i}{3}\, \phi\wedge\phi\wedge\phi \right) \;,
\ee
which is the integral of a local, gauge-invariant density on $M$. Such terms cannot be detected on a closed four-manifold, and this is why the discussion leading to \eqref{L_KW} missed them. For $t=-1$, the case of \eqref{KW_simple}, we have $e^{i\beta}=-i$ and hence $\mathcal{K}=0$. In this case \eqref{KCS} vanishes, and $h_t=\frac{1}{g_{\rm YM}^2}\textrm{Im}\, \textrm{CS}(\CA)$ comes entirely from these terms.

Let us now take $L\to \infty$, and require the fields to approach a flat complex connection $\alpha$ (with $\mu=0$, together with its lift to the cover discussed in Lecture 2) as $s\to -\infty$. As in the quantum mechanics example, \eqref{I_boundary} gives the lower bound $I\ge h_t[\alpha]-h_t[\CA|_{s=0}]$ for any boundary value, and the bound is attained if and only if there is a solution of the KW equations with the given boundary value; the set of such boundary values is the Lefschetz thimble $\Gamma_{\alpha}$. Since $\textrm{Im}(e^{i\beta}\textrm{CS}(\CA))$ is constant along the flow, we obtain
\be
e^{-I}\big|_{\rm KW}=\exp\left( \frac{e^{i\beta}}{g_{\rm YM}^2}\, \textrm{CS}(\CA|_{s=0}) \right) \exp\left(- \frac{e^{i\beta}}{g_{\rm YM}^2}\, \textrm{CS}(\alpha) \right)\;,
\ee
which is the holomorphic CS weight for the complex connection $\CA$. In the notation $e^{i\textrm{CS}(\CA)/\hbar}$ of Lecture 2 (with the trace of Lecture 2, which has the opposite sign), this corresponds to
\be
\hbar=-i\, g_{\rm YM}^2\, e^{-i\beta}=-i\, g_{\rm YM}^2\, \frac{t-i}{t+i} \;.
\ee
For $t=-1$ this gives $\hbar=g_{\rm YM}^2$, real and positive, in agreement with Lecture 2. For general $t$ the coupling $\hbar$ is complex, with its phase controlled by $t$. Note that $1/\hbar$ is not quantized; there is no contradiction, since the integral is over a thimble rather than over the real cycle (Lecture 2).

Finally, as in the quantum mechanics example, we need the 4d path integral to localize on the solutions of the KW equations. For this the fermions of the 4d $\mathcal{N}=4$ SYM, which we have not discussed, are essential \cite{Witten:2010zr}; here we simply assume the localization. For the localization argument to work, the weight at the boundary should be a holomorphic function of $\CA|_{s=0}$. The real weight $e^{h_t[\CA|_{s=0}]}$ is not holomorphic. Following the idea of \cite{Witten:2010zr}, we therefore insert at the boundary the phase
\be
\exp\left( i\, \textrm{Im}\, W \right) \;, \qquad W:=\frac{e^{i\beta}}{g_{\rm YM}^2}\, \textrm{CS}(\CA|_{s=0}) \;,
\ee
which turns the real weight $e^{\textrm{Re}\, W}=e^{h_t[\CA|_{s=0}]}$ into the holomorphic weight $e^{W}$. This insertion is constant only on a single thimble; in the 4d path integral before localization it is a boundary observable, and has to be included explicitly. (Equivalently, we can include $-i\, \textrm{Im}\, W$ as a boundary term in the 4d action.) We then arrive at
\be
\int_{\alpha\ {\rm at}\ s=-\infty} \mathcal{D}A\, \mathcal{D}\phi\, (\cdots)\, e^{-I}\, e^{i\, \textrm{Im}\, W}
\;\propto\; \int_{\Gamma_{\alpha}} \mathcal{D}\CA\, \exp\left( \frac{e^{i\beta}}{g_{\rm YM}^2}\, \textrm{CS}(\CA) \right) \;,
\label{4d_to_3d}
\ee
where on the left $(\cdots)$ denotes the remaining fields of the $\mathcal{N}=4$ theory, and the critical point contributes the factor $e^{-\textrm{Re}\,W(\alpha)}$. Indeed, on a KW solution the weight including the boundary insertion is $e^{-I}e^{i\,\textrm{Im}\,W}=e^{-\textrm{Re}\,W(\alpha)}e^W$. The right-hand side is the holomorphic part $Z_{\alpha}[\hbar]$ in \eqref{Z_lift} of Lecture 2, namely the integral of the holomorphic CS weight over the thimble, with $\hbar$ given above. This is a single holomorphic block: the full $G_{\bC}$ CS partition function requires both the holomorphic and the anti-holomorphic blocks, together with the integration cycle which specifies how they are combined, as in \eqref{Z_lift}. The boundary condition at $s=-\infty$ determines the integration cycle: a general cycle $\Gamma=\sum_{\alpha}n_{\alpha}\Gamma_{\alpha}$ corresponds to the superposition of the boundary conditions with the coefficients $n_{\alpha}$. We can also insert Wilson lines $W_{R,\gamma}(\CA)$ for the complex connection along knots $\gamma\subset M$ at $s=0$, obtaining the thimble integral with Wilson lines on the right-hand side \cite{Witten:2010zr}.

In Lecture 2 the analytic continuation of the 3d CS theory led us to the 4d KW equations. In this lecture we went in the opposite direction, from the 4d KW theory on a half-space back to the 3d CS theory: the flow parameter of Lecture 2 has become the fourth direction, the critical point at $s=-\infty$ chooses the thimble, and the boundary value of $\CA$ at $s=0$ becomes the integration variable of the 3d theory.
Let us also note that the boundary condition at $s=0$ is a choice. In \cite{Witten:2011zz} a different boundary condition, realized by D3-branes ending on an NS5-brane with $\theta\neq 0$, is used. This boundary condition comes with additional boundary couplings, and the total boundary term becomes $\frac{i\mathcal{K}}{4\pi}\textrm{CS}(A+w\phi)$ for a complex number $w$: it is holomorphic from the outset, with the coefficient given by $\mathcal{K}$ as in \eqref{KCS}. In both cases, the complex connection appears because the boundary terms coming from \eqref{KW_squares} depend on $\phi$.

\subsection*{Suggested References}

The KW equations and the GL twist were introduced in \cite{Kapustin:2006pk} in the context of the geometric Langlands program.
Their role in the analytic continuation of the CS theory is explained in \cite{Witten:2010cx,Witten:2010zr}, and 
the application to the knot invariants and Khovanov homology is discussed in \cite{Witten:2011zz,Gaiotto:2011nm}.
For more mathematical discussions of the KW equations see e.g.\ \cite{Gagliardo:2012uhl,Bleher:2024ins}.

\section{Lecture 4: Some Advanced Topics} \label{sec.Lec4}

In the previous lecture we explained that 3d 
analytically-continued Chern-Simons theory on a 3-manifold $M$
arises on the boundary of the 4d $\mathcal{N}=4$ SYM 
(or more precisely its topologically-twisted version, the KW theory)
on $\mathbb{R}_{\ge 0}\times M$:
\be
&\textrm{4d $\CN=4$ SYM with gauge group $G$ on $\bR_{\ge 0} \times M$ (+ boundary condition)}  \\
&\qquad \longrightarrow \textrm{3d analytically-continued CS with gauge group $G$ on $M\simeq \{ 0\}\times M$} \;.
\ee

This is the beginning of a fun story. Since 4d $\CN=4$ SYM
can be realized in string theory, we can embed the whole setup and discuss
3d analytically-continued CS theory in the framework of string/M-theory.

In this lecture we try to give you a flavor of such exciting developments.
Unlike in the previous lectures, we will sometimes use some jargon and results from
supersymmetric gauge theories and string/M-theory. However,
I will try to keep the presentation down-to-earth, at the cost of possibly making some 
explanations somewhat sketchy. Interested readers are encouraged to explore the references further.
We first discuss the realization of the complex CS theory from the 6d $(2,0)$ theory, which leads us to the 3d--3d correspondence.
We then comment on the Teichm\"uller and Virasoro TQFTs, and finally on the 4d CS theory.

In the following we choose the gauge group to be $G=\SU(N)$.

\subsection{Realization from 6d}

Let us start with the observation that 4d $\CN=4$ $\SU(N)$ SYM is obtained as the 
compactification of a 6d theory on $T^2$. The 6d theory in question is called
the 6d $(2,0)$ theory of type $A_{N-1}$:
\be
&\textrm{6d $\CN=(2,0)$ theory of type $A_{N-1}$ on $T^2$} \\
&\qquad \longrightarrow\textrm{4d $\CN=4$ $\SU(N)$ SYM} \;.
\label{6to4}
\ee

This 6d theory is mysterious, and in fact not much is known about it. It is a superconformal field theory
which does not have a conventional Lagrangian description. We can nevertheless comment on two facts.
First, the 6d $(2,0)$ theory of type $A_{N-1}$ is the world-volume theory of $N$ coincident M5-branes in M-theory.
Second, in the relation \eqref{6to4} the complexified gauge coupling $\tau$
of the 4d $\CN=4$ SYM is identified with the complex structure modulus of $T^2$.
This geometrizes the $\SL(2,\bZ)$ S-duality of 4d $\CN=4$ SYM. (More precisely, $\SL(2,\bZ)$ acts on the family of theories with the gauge algebra $\mathfrak{su}(N)$, which differ in the global form of the gauge group and in discrete theta angles; for example, $S$ exchanges the $\SU(N)$ and $\textrm{PSU}(N)$ theories \cite{Aharony:2013hda}.) Historically this was one of the pieces of evidence for the existence of the 6d theory.

Let us now consider a variant of \eqref{6to4},
where the 6d theory is now placed on $S^1\times D_2 \times M$,
where $D_2$ is a 2-disc and $M$ is as before a 3-manifold.
Since $D_2$ can be thought of as the $S^1$-fibration 
over a half-line $\mathbb{R}_{\ge 0}$, $S^1\times D_2$ can be thought of as 
a $T^2$-fibration over $\mathbb{R}_{\ge 0}$. We therefore expect, by 
applying \eqref{6to4} to each point on $M$,\footnote{In string/M-theory, this idea of applying the known duality fiberwise is often invoked. The argument is that the duality should work when the base manifold, in this case $M$, is very flat and hence its effect can be neglected; and then one argues that we can change the geometry of $M$ adiabatically, without spoiling the duality.}
\begin{align}
\begin{split}
&\textrm{6d $(2,0)$ theory } S^1\times D_2 \times M \quad \textrm{(+boundary condition)}  \\
& \qquad \longrightarrow \textrm{4d $\mathcal{N}=4$ theory: } \mathbb{R}_{\ge 0}\times M \quad  \textrm{(+boundary condition)}   \\
& \qquad \longrightarrow \textrm{3d analytically-continued CS on $M$}   \;.
\end{split}
\label{6onD2}
\end{align}
We have thus learned that the 3d CS theory is realized from the 6d theory!

There is a variant of this construction. Instead of the 
2-disc $D_2$ we can consider the two-sphere $S^2$. Like $D_2$, the two-sphere $S^2$ can be thought of as an
$S^1$-fibration over an interval $I=[0,1]$.
Following similar logic as before, we arrive at the conclusion
\begin{align}
\begin{split}
&\textrm{6d $(2,0)$ theory } S^1\times S^2 \times M   \\
& \qquad \longrightarrow \textrm{4d $\mathcal{N}=4$ theory: } I\times M    \\
& \qquad \longrightarrow \textrm{3d complex CS on $M$ with opposite CS levels}   \;.
\end{split}
\label{6onS2}
\end{align}

Perhaps the last line of \eqref{6onS2} requires explanation.
Since the interval $I=[0,1]$ has two endpoints, the integrating-by-parts manipulation as in 
\eqref{KCS} will produce two contributions, one from $\{0\}\times M$ and another from $\{1\}\times M$.
Since the two endpoints are oppositely oriented, Stokes' theorem gives the difference of the CS functionals evaluated at the two endpoints, and hence the two CS terms come with opposite signs.
The orientation, however, does not determine which complex combinations of $A$ and $\phi$ appear at the two endpoints. The localization computation on $S^2\times M$ discussed below \cite{Lee:2013ida,Yagi:2013fda,Cordova:2013cea} shows that one endpoint gives a holomorphic CS theory for $\CA=A+i\phi$ with a complex level $\kappa$, and the other an anti-holomorphic CS theory for $\bCA=A-i\phi$.
In this computation the level is $\kappa=-8\pi^2 i\, r/g^2$, where $r$ is the radius of $S^2$ and $g$ is the 5d gauge coupling, in the normalization of \cite{Lee:2013ida}. Thus $k=0$ and $\kappa$ is purely imaginary, so that the level of the anti-holomorphic part can be written as $\overline{\kappa}=-\kappa$, with the bar denoting the usual complex conjugation. (As in Lecture 3, the relation between the CS coupling and the 4d parameter $\mathcal{K}$ depends on the boundary condition.)

Can we provide a more direct derivation of \eqref{6onS2}?
Unfortunately, this is a tall order in our current understanding, since,
as I mentioned before, very little is known about the 6d $(2,0)$ theory.

A way around this is to compactify along the $S^1$ direction first. We then know a statement similar to \eqref{6to4}, but 
now in 5d:\footnote{In this correspondence, the size $R$ of $S^1$ is identified with the 
gauge coupling constant of the 5d theory $g_{\rm 5d}$ as $g^2_{\rm 5d}\sim R$. Many people believe that this relation can be used to define the 6d $(2,0)$ theory: if one can show that there is a UV fixed point along the inverse renormalization group flow for the 5d theory, then there the gauge coupling $g_{\rm 5d}$ becomes large and the 
5d theory decompactifies into 6d, and the 6d theory is identified with the theory for the UV fixed point. This is analogous to how the 10d Type IIA superstring decompactifies into the 11d M-theory in the strong coupling limit.}
\be
&\textrm{6d $\CN=(2,0)$ theory of type $A_{N-1}$ on $S^1$}  \\
&\qquad \longrightarrow \textrm{5d $\CN=2$ $\SU(N)$ SYM} \;.
\label{6to5}
\ee
Here 5d $\CN=2$ SYM is again the maximally-supersymmetric SYM in five dimensions.
The statement \eqref{6onS2} then becomes the following statement:
\begin{align}
\begin{split}
&\textrm{5d $\CN=2$ $\SU(N)$ SYM } S^2 \times M   \\
& \qquad \longrightarrow \textrm{3d complex $\SL(N, \bC)$ CS on $M$ with opposite CS levels}   \;.
\end{split}
\label{5onS2}
\end{align}
Since 5d $\CN=2$ $\SU(N)$ SYM is a known theory, in particular with a very concrete Lagrangian,
this is in principle a well-defined and checkable problem. 

In fact, such a computation was carried out
in \cite{Lee:2013ida} (see also \cite{Yagi:2013fda}). There one starts with the 5d $\CN=2$ SYM
on a curved manifold $S^2\times M$ (with the help of a suitable partial topological twist),
and uses the power of the so-called supersymmetric localization to 
do the path-integral along the $S^2$ direction exactly, to obtain a 3d CS path-integral along $M$.
This is a rather direct verification of \eqref{5onS2}, and can be thought of as an uplift of the 
localization computation of the 2d theory on $S^2$ \cite{Benini:2012ui,Doroud:2012xw,Gomis:2012wy}, or of the 4d KW theory on an interval \cite{Witten:2010cx,Witten:2010zr}.

\begin{figure}[htbp]
\centering
\begin{tikzpicture}[
  every node/.style={font=\small},
  box/.style={draw, rounded corners=4pt, thick, align=center, minimum height=1.05cm, text width=3.6cm, inner sep=4pt},
  top/.style={box, fill=gray!12, draw=gray!70!black},
  gauge/.style={box, fill=blue!7, draw=blue!55!black},
  susy/.style={box, fill=orange!10, draw=orange!70!black},
  arr/.style={-{Stealth[length=2.6mm]}, thick},
  lab/.style={font=\footnotesize, fill=white, inner sep=1.5pt}
]
\node[top]   (six)  at (0,0)       {6d $(2,0)$ theory \\ on $S^1\times S^2\times M$};
\node[gauge] (five) at (4.0,-1.9)  {5d $\CN=2$ SYM \\ on $S^2\times M$};
\node[gauge] (four) at (4.0,-3.8)  {4d $\CN=4$ SYM (KW) \\ on $I\times M$};
\node[gauge] (cs)   at (4.0,-5.7)  {3d complex CS \\ on $M$};
\node[susy]  (t3)   at (-4.0,-5.7) {3d $\CN=2$ theory $\CT[M]$ \\ on $S^1\times S^2$};
\node[susy]  (t2)   at (-4.0,-7.6) {2d theory $\CT[M]$ \\ on $S^2$};
\draw[arr] (six.south east) -- node[lab, above right=-2pt] {$S^1$} (five.north);
\draw[arr] (five) -- node[lab, right=2pt] {$S^1\subset S^2$} (four);
\draw[arr] (four) -- node[lab, right=2pt] {$I$} (cs);
\draw[arr] (six.south west) -- node[lab, above left=-2pt] {$M$} (t3.north);
\draw[arr] (t3) -- node[lab, left=2pt] {$S^1$} (t2);
\draw[arr, dashed] (five.east) to[out=0, in=90] (6.6,-5.7) to[out=-90, in=0] node[lab, pos=0.55] {$M$} (t2.east);
\draw[{Implies}-{Implies}, double, double distance=2.5pt, thick, red!70!black] (t3.east) -- node[above=3pt, align=center, font=\footnotesize\bfseries, red!70!black] {3d--3d\\ correspondence} (cs.west);
\end{tikzpicture}
\caption{Compactifications of the 6d $(2,0)$ theory. Reducing along $S^1\times S^2$ (right column) gives the 3d complex CS theory on $M$, while reducing along $M$ (left column) gives the 3d $\CN=2$ theory $\CT[M]$. The equivalence of the two results is the 3d--3d correspondence.}
\label{fig.reduction}
\end{figure}
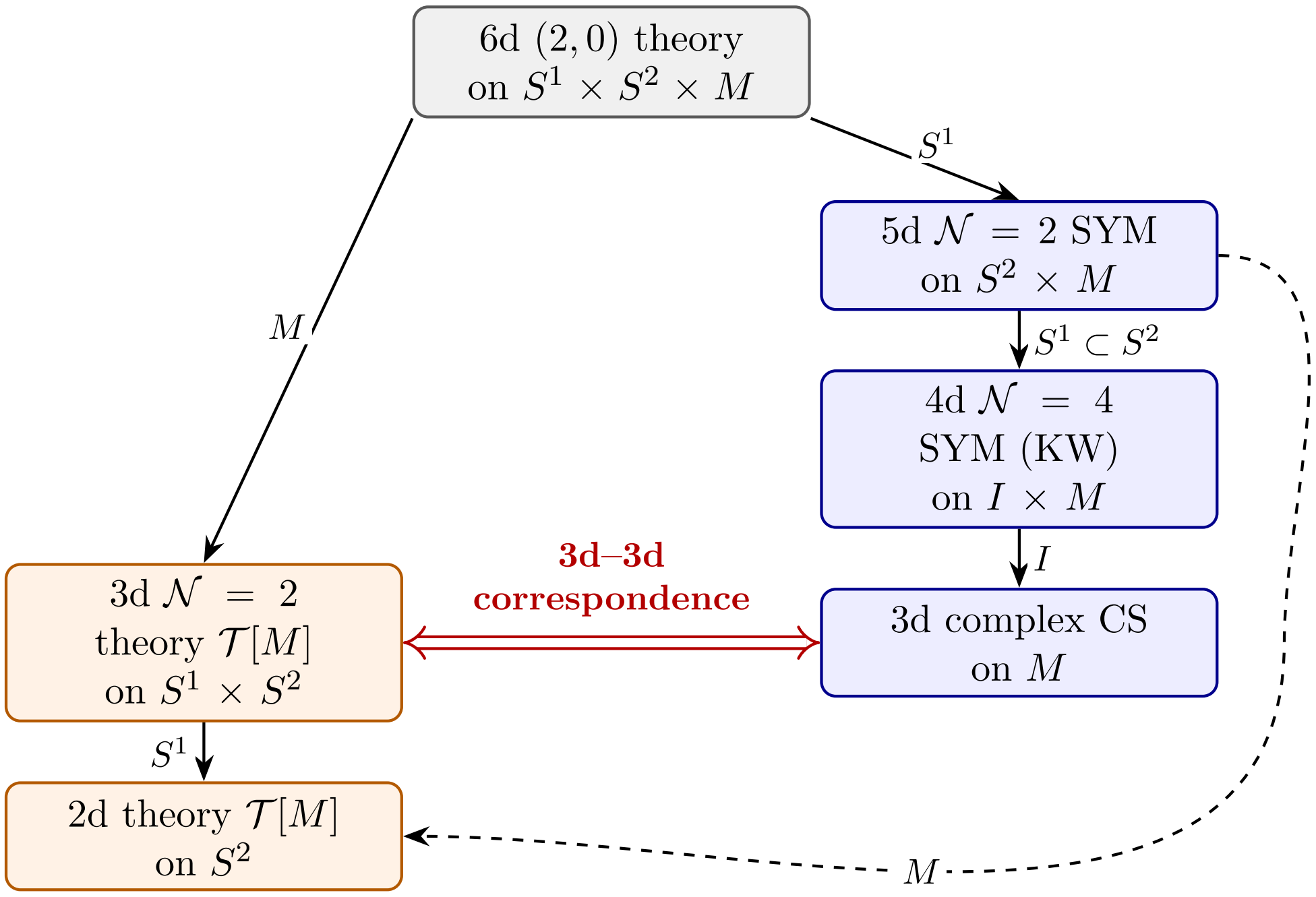

What we discussed so far is summarized in the right column of Figure \ref{fig.reduction}.
The rest of the figure will be explained in the next subsection.

In the discussion we assumed that $S^1$ is fibered trivially over $S^2$.
However, there is a variant of our construction in which $S^1$ is fibered non-trivially over $S^2$;
a good example is the $3$-sphere $S^3$, which has the Hopf fibration:
\begin{equation}
\begin{tikzcd}
  S^1 \arrow[r]& S^3 \arrow[d, "\pi"] \\
    &S^2 
\end{tikzcd}
\;.
\end{equation}

The partition function on $S^3$ is known to depend on the choice of the transversely holomorphic foliation (THF) \cite{Closset:2013vra}.
On $S^3$ there is a one-parameter family of THFs, which can be realized concretely by a
squashing of the three-sphere
\be
S^3_b:=\Big\{(z_1, z_2) \in \bC^2 \,\Big|\, b^2 |z_1|^2+ b^{-2} |z_2|^2=r^2  \Big\} \;,
\label{S3b}
\ee
where $r$ is the radius of the three-sphere. 

We can still reduce the 6d theory along the fiber $S^1$ of the Hopf fibration,
and then one obtains 5d $\CN=2$ SYM on $S^2\times M$, but now
with an additional coupling to the background.
The relevant term is not a CS term of the dynamical 5d gauge field itself, but the mixed coupling
\be
\frac{1}{8\pi^2}\int C\wedge \textrm{Tr}(F\wedge F) \;,
\ee
where $C$ is the graviphoton of the background 5d supergravity, which arises as the Kaluza-Klein gauge field of the Hopf fibration \cite{Cordova:2013cea}. Note that the reduction in \cite{Cordova:2013cea} is performed for the $\SU(2)\times \U(1)$-symmetric squashed sphere $S^3_{\ell}$, whose squashing parameter $\ell$ is different from $b$ in \eqref{S3b}. To relate this to the ellipsoid $S^3_b$, we use the fact that the supersymmetric partition functions on the two backgrounds coincide for $\ell=2/(b+b^{-1})$ \cite{Hama:2011ea,Imamura:2011wg}, consistent with the fact that the partition function depends only on the THF \cite{Closset:2013vra}. Integrating the mixed coupling by parts gives $dC\wedge \textrm{CS}(A)$. Since the Hopf fibration carries a single unit of graviphoton flux through $S^2$, $|\int_{S^2}dC|=2\pi$, the reduction on $S^2$ produces the 3d CS term $\frac{1}{4\pi}\int \textrm{Tr}(A\wedge dA+\frac{2}{3}A\wedge A\wedge A)$, namely a CS term at level one (the sign of the level can be fixed by a choice of orientation). This is the origin of $k=1$ below, while for the trivial fibration $S^1\times S^2$ discussed above $dC=0$ and this term is absent.
After doing the supersymmetric localization computation as before,
one finds that the parameter $b$ appears on the CS side as \cite{Cordova:2013cea}\footnote{We have here corrected
a factor of $i$ in \cite{Cordova:2013cea}, where the coefficient of the holomorphic CS term is $1+i\sqrt{1-\ell^2}$ with $\ell=2/(b+b^{-1})$. For real $b>0$ we have $\sqrt{1-\ell^2}=|1-b^2|/(1+b^2)$; we fix the branch by $0<b\le 1$, so that this corresponds to $\sigma=(1-b^2)/(1+b^2)$ in our conventions, while $b\leftrightarrow b^{-1}$ flips the sign of $\sigma$ and exchanges the two levels in \eqref{t_S3}. The factor of $i$ is a separate issue from this choice of the branch. The value \eqref{ksigma} agrees with the analysis of the squashed lens spaces in \cite{Dimofte:2014zga}, where the levels are written as $t=k+\sigma'$ so that $\sigma'=i\sigma$; see also \cite{Gang:2014ema}.}
\begin{align}
k=1 \  , \quad 
\sigma=-i\frac{1-b^{2}}{1+b^{2}}
 \;,
\label{ksigma}
\end{align}
so that one obtains (recall \eqref{hh})
\begin{align}
\frac{8\pi }{\hbar}=1+\frac{1-b^{2}}{1+b^{2}} = \frac{2}{1+b^{2}} \ ,\quad
\frac{8\pi }{\bhbar}=1- \frac{1-b^{2}}{1+b^{2}} = \frac{2}{1+b^{-2}} \;.
\label{t_S3}
\end{align}
The limit $b\to 0$ is different from the semiclassical limit \eqref{semiclassical_correct} of Lecture 1. For $b\to 0$ we have $k=1$, $\sigma\to -i$, $\hbar=4\pi(1+b^2)\to 4\pi$ and $\bhbar=4\pi(1+b^{-2})\to \infty$. In terms of the quantum Teichm\"uller theory discussed below, this is the limit in which $q=e^{i\pi b^2}\to 1$, and it is this limit that appears in the volume conjecture for the Teichm\"uller TQFT in section \ref{subsec.Virasoro}.

As we discussed in Lecture 1, unitarity requires $\sigma$ to be either real or pure imaginary. 
From \eqref{ksigma} we see that there are two branches: 
$b\in \bR$ gives $\sigma\in i\bR$ (branch (2)), while $b=e^{i\theta}$ with $|b|=1$ gives $\sigma=-\tan\theta \in \bR$ (branch (1)).
The geometry \eqref{S3b} in itself is well-defined only when $b^2>0$, and branch (1) is reached only after analytic continuation in $b$. The levels \eqref{ksigma}, \eqref{t_S3} are rational functions of $b$ with poles at $b=\pm i$. On the partition function side, the basic building block is Faddeev's quantum dilogarithm, which is analytic for $\textrm{Re}\, b>0$; this region contains both branch (2) ($b>0$) and branch (1) ($b=e^{i\theta}$ with $|\theta|<\pi/2$), and avoids $b=\pm i$. Whether a given partition function, defined as an integral, continues to the whole of this region requires a separate analysis of the convergence of the integral.

\subsection{3d--3d Correspondence}

In the reduction \eqref{6onS2} we compactified the 6d theory along $S^1\times S^2$ and kept the 3-manifold $M$.
But what happens if we instead compactify along $M$ and then keep $S^1\times S^2$?
Or similarly, what happens if we consider 6d theory on $\bR^3\times M$ and 
compactify along $M$?

By keeping track of the supersymmetries, we 
find that the theory on the residual $\bR^3$ has 3d $\CN=2$ supersymmetry (4 supercharges).
Since the theory depends on the choice of the 3-manifold $M$, let us denote this theory $\CT[M]$.

This simple observation is the starting point of the rich subject of the 3d--3d correspondence (see \cite{Terashima:2011qi,Terashima:2011xe,Dimofte:2011jd,Dimofte:2011ju,Dimofte:2011py,Cecotti:2011iy} for early references). On the one hand 
we obtain the 3d complex CS theory on $M$ if we first shrink $S^1\times S^2$ or $S^3_b$, and on the other hand we have the 3d $\CN=2$ theory $\CT[M]$ on $S^1\times S^2$ or $S^3_b$ if we first shrink $M$.

One should emphasize that the 3d--3d correspondence is a relation between two subjects which are completely different in nature. On the 
CS side one has bosonic pure CS theory (with only the gauge field, no matter), which is a TQFT defined on a 3-manifold $M$.
As we have seen this ``quantizes'' geometries of hyperbolic 3-manifolds and the moduli space of flat connections.
On the other side 
one has a 3d $\CN=2$ supersymmetric theory $\CT[M]$ (placed e.g.\ on $S^3_b$), which in general has both gauge fields (often with Chern-Simons terms) and matter fields, 
both bosons and fermions, and flows to a strongly-coupled fixed point in the IR along the renormalization group flow. 

A particularly surprising feature of the correspondence is that the role of the 3-manifold $M$ is completely different on the two sides:
on the CS side we place the CS theory on the geometry $M$, whereas in the 3d $\CN=2$ theory side
$M$ is rather part of the defining data of the theory itself. This means that many interesting geometrical facts on $M$
can be translated into statements on 3d $\CN=2$ theories (and vice versa).

A concrete prediction of the 3d--3d correspondence concerns the partition functions:
\begin{align}
Z_{\rm CS}[M]=Z_{\textrm{$\CT[M]$}}[\textrm{$S^3_b$}] \;,
\label{Z3d3d}
\end{align}
under the parameter identification as in \eqref{ksigma}. 

It is a challenging problem in general to verify \eqref{Z3d3d}.
In some examples for $G=\SU(2)$ we can identify the theory $\CT[M]$, compute both sides of 
\eqref{Z3d3d} explicitly, and verify the identity \eqref{Z3d3d}. For example, in the early days of the subject Y.\ Terashima and I \cite{Terashima:2011qi,Terashima:2011xe} studied the setup where the 3-manifold $M$ is taken to be a mapping torus\footnote{We can also consider a mapping cylinder $(\Sigma \times [0,1])_{\varphi}$.}
\be
M=(\Sigma\times S^1)_{\varphi}  =\Big\{ (x,t) \in \Sigma\times[ 0,1]\, \Big|\, (x,0) \sim (\varphi(x), 1) \Big\}\;,
\label{mapping}
\ee
where $\Sigma$ is a 2-manifold and  $\varphi$ is an element of the mapping class group (large coordinate transformation).

This $\varphi$ can be thought of as an element of the generalized S-duality group in 
the 4d $\CN=2$ theory $T[\Sigma]$ associated with the 2-manifold $\Sigma$ \cite{Gaiotto:2009we}.
For the mapping cylinder, the 3d $\CN=2$ theory is identified as a $1/2$-BPS duality domain wall theory \cite{Gaiotto:2008ak,Terashima:2011qi} associated with the S-duality element $\varphi$. Its
$S^3_b$ partition function can be computed with the help of supersymmetric localization \cite{Jafferis:2010un,Hama:2010av,Hama:2011ea}, and is a kernel which depends on the boundary data on the two sides of the wall. The theory $\CT[M]$ for the mapping torus is obtained by identifying the two sides, namely by gauging the diagonal subgroup of the flavor symmetries associated with the two sides. Correspondingly, its partition function is obtained by identifying the boundary data on the two sides and integrating over them, which is the trace of the kernel.
Unfortunately we do not have time to cover the details here; see \cite{Yamazaki:2026zfh}.

On the 3d CS side the partition function can be computed for example with the help of the quantum Teichm\"uller theory \cite{Chekhov:1999tn,KashaevQuantization,Teschner:2003at,Teschner:2005bz}, as we shall discuss in the next subsection. In the geometry \eqref{mapping} it is natural to think of the $S^1$-direction as the time direction and choose the Hamiltonian perspective. On the spatial slice $\Sigma$ (for a fixed value of $t\in S^1$) the geometrical flat connections span the Teichm\"uller space, which is quantized in the quantum 
Teichm\"uller theory.\footnote{The Teichm\"uller space is only one of the connected components of the moduli space of flat $\PSL(2, \bR)$ connections; we will come back to this point in section \ref{subsec.Virasoro}.}
In this construction, the mapping class group element $\varphi$ is promoted to an operator $\hat{\varphi}$ acting on the
Hilbert space of the quantum Teichm\"uller theory. The mapping cylinder $\Sigma\times[0,1]$, with its two ends identified with $\Sigma$ via $\varphi$ and via the identity, defines the operator $\hat{\varphi}$, and gluing its two ends gives the mapping torus \eqref{mapping}. The partition function on the mapping torus is therefore the trace $\textrm{Tr}_{\mathcal{H}}\, \hat{\varphi}$. Since the Hilbert space is infinite-dimensional, this trace needs to be regularized.

The results of the two computations agree, which provides a non-trivial consistency check of the story. This computation was later generalized in \cite{Gang:2012ff,Gang:2015wya,Terashima:2013fg}.

The subject of the 3d--3d correspondence is rather rich by now and requires a separate set of lectures to be discussed properly;
see e.g.\ \cite{Dimofte:2014ija,Yamazaki:2026zfh} for reviews.

\subsection{Teichm\"uller and Virasoro TQFTs} \label{subsec.Virasoro}

In the previous subsection we encountered the quantum Teichm\"uller theory in the computation of the CS side of the 3d--3d correspondence.
Let us comment more on the three-dimensional TQFTs constructed from the quantization of the Teichm\"uller space, and their relation with the complex CS theory and with three-dimensional gravity.

\paragraph{Teichm\"uller Space}

Let $\Sigma$ be a Riemann surface of genus $g$ with $n$ punctures, with $2g-2+n>0$.
For $n>0$ we also need to specify the holonomies around the punctures. We take them to be parabolic, which corresponds to cusps of complete hyperbolic metrics of finite area.
The moduli space of flat $\PSL(2, \bR)$ connections on $\Sigma$ with this condition has several connected components, labeled by the (relative) Euler class of the associated bundle.
The two components with the maximal absolute value of the Euler class (related by the orientation reversal) are given by the holonomies of the complete hyperbolic metrics of finite area on $\Sigma$:
by the uniformization theorem we can write $\Sigma=\mathbb{H}^2/\Gamma$ with $\Gamma\subset \PSL(2, \bR)$ a Fuchsian group, which is the two-dimensional counterpart of \eqref{H3_Gamma}.
Each of them is a copy of the Teichm\"uller space $\mathcal{T}(\Sigma)$. It is topologically a ball of real dimension $6g-6+2n$, and the symplectic form inherited from the CS theory coincides with the Weil-Petersson symplectic form.
The mapping class group of $\Sigma$ acts on $\mathcal{T}(\Sigma)$, and the quotient is the moduli space of Riemann surfaces.

The Teichm\"uller space can be quantized \cite{Chekhov:1999tn,KashaevQuantization}. 
For $n>0$, one chooses an ideal triangulation of $\Sigma$ with vertices at the punctures, and introduces the shear coordinates associated with the edges of the triangulation;
their Poisson brackets are constant, so that they can be quantized into a Weyl algebra with a quantum parameter $b$ ($q=e^{i\pi b^2}$).
A change of the triangulation (a flip) is implemented by a unitary operator constructed from Faddeev's quantum dilogarithm function $\Phi_b(x)$, and this gives a projective unitary representation of the mapping class group on the Hilbert space $\mathcal{H}(\Sigma)\simeq L^2(\bR^{3g-3+n})$; this is the representation used in the computation of the previous subsection. (This construction uses the punctures; closed surfaces can be treated, for example, through the relation to the Virasoro conformal blocks discussed below.)
The shear coordinates and their transformations under the flips provide an example of a (quantum) cluster algebra \cite{FockGoncharovQuantumCluster}, and the action of a mapping class group element is represented as a sequence of cluster mutations. Each mutation can be interpreted geometrically as gluing an ideal tetrahedron, and this leads to a relation between cluster algebras and the ideal triangulations of hyperbolic 3-manifolds such as the mapping tori \eqref{mapping} \cite{Nagao:2011aa}, as well as with the 3d $\mathcal{N}=2$ theories $\CT[M]$ \cite{Terashima:2013fg}.
An alternative approach, going back to H.~Verlinde \cite{Verlinde:1989ua}, identifies the Hilbert space with the space of Virasoro conformal blocks on $\Sigma$ with the central charge
\be
c=1+6Q^2 \;, \quad Q=b+b^{-1} \;,
\label{c_Liouville}
\ee
which is the central charge of the Liouville theory. The equivalence of the two approaches was shown by Teschner \cite{Teschner:2003at,Teschner:2005bz}.

\paragraph{Teichm\"uller TQFT}

Andersen and Kashaev \cite{Andersen:2011bt,Andersen:2013msa} constructed a three-dimensional TQFT, the Teichm\"uller TQFT, from the quantum Teichm\"uller theory.
One decomposes the 3-manifold into ideal tetrahedra, assigns Faddeev's quantum dilogarithm to each tetrahedron, and integrates over the variables associated with the shapes of the tetrahedra.
The resulting ``state integral'' is invariant under the change of the triangulation (the 2--3 Pachner move), thanks to the pentagon identity of the quantum dilogarithm.
Andersen and Kashaev formulated a version of the volume conjecture mentioned in Lecture 0 for this theory \cite{Andersen:2011bt}. For a hyperbolic knot $K$ in $S^3$, with suitable boundary data and normalization, the partition function $Z_b(M)$ of the knot complement $M=S^3\setminus K$ is conjectured to satisfy
\be
\lim_{b\to 0}\, 2\pi b^2 \log \left| Z_b(M)\right| = -\textrm{Vol}(M) \;.
\ee
This statement concerns only the leading behavior of $\log|Z_b(M)|$, and does not determine the phase or the one-loop factor.
The conjecture was proven by Andersen and Kashaev for the knots $4_1$ and $5_2$ \cite{Andersen:2011bt}, and later for the twist knots \cite{Aribi:2023dzt}, for the knot $7_3$ \cite{Uemura:2023svw}, and more generally for knot complements with FAMED geometric triangulations \cite{Aribi:2024weg}.
For a generalization to the quantum super Teichm\"uller theory, which leads to a TQFT for spin 3-manifolds, see \cite{Aghaei:2020otq}.

For a 3-manifold $M$ with an ideal triangulation (such as a hyperbolic knot complement), and with matching boundary data (the boundary holonomies and the choice of polarization), the state integrals of the Teichm\"uller TQFT coincide with the $S^3_b$ partition functions of the 3d $\mathcal{N}=2$ theories $\CT_{\Delta}[M]$ constructed from the triangulation $\Delta$ \cite{Dimofte:2011ju,Dimofte:2014ija}, and hence by the 3d--3d correspondence with the partition functions of the complex $\SL(2, \bC)$ CS theory with the parameters \eqref{ksigma}, on a specific integration cycle. However, the theory constructed from a triangulation sees only those flat connections which can be described by the triangulation, and in general captures only a sector of the full theory $\CT[M]$ \cite{Chung:2014qpa}. This is consistent with the fact that the Teichm\"uller TQFT is the $k=1$ case of a family of state integrals labeled by the integer level $k$ \cite{Andersen:2014aoa}.
Since the Teichm\"uller space is only one of the components of the moduli space of flat connections, it is a priori not clear how the Teichm\"uller TQFT is related to the CS theory with a non-compact gauge group. This point was clarified in \cite{Mikhaylov:2017ngi}, which related the two by an S-duality transformation in the brane setup discussed earlier in this lecture: the Teichm\"uller TQFT is a complex CS theory on a particular integration contour.
The choice of the integration contour is thus part of the definition of the theory.

\paragraph{Virasoro TQFT}

More recently, Collier, Eberhardt and Zhang proposed the Virasoro TQFT \cite{Collier:2023fwi,Collier:2024mgv}.
In this theory the Hilbert space $\mathcal{H}(\Sigma)$ is the space of Virasoro conformal blocks on $\Sigma$ with the central charge \eqref{c_Liouville} with real $b$ (so that $c\ge 25$), in the spirit of H.~Verlinde.
The inner product on the conformal blocks is fixed by requiring that the mapping class group, which acts on the blocks by the crossing (fusion and modular) kernels \cite{Ponsot:2000mt,Teschner:2003at}, is represented unitarily; the resulting normalization is closely related to the DOZZ structure constants of the Liouville theory \cite{Dorn:1994xn,Zamolodchikov:1995aa} (see \cite{Kupiainen:2017eaw} for a rigorous proof of the DOZZ formula).
The partition function on a 3-manifold $M$ with boundary is a vector in $\mathcal{H}(\partial M)$, and can be computed by cutting and gluing, using the standard surgery techniques of TQFTs.
Since the Hilbert spaces are infinite-dimensional and the identity (vacuum) block is not normalizable, the Virasoro TQFT is not a TQFT in the strict sense of the Atiyah-Segal axioms \cite{MR1001453,MR2079383}; for example, the partition functions for some closed 3-manifolds are not well-defined. The theory is nevertheless well-defined for many 3-manifolds of interest.

The main motivation for the Virasoro TQFT is three-dimensional quantum gravity with a negative cosmological constant, discussed classically in Lecture 1.
The proposal of \cite{Collier:2023fwi} is that the gravity partition function on a fixed topology $M$ is given by
\be
Z_{\rm grav}(M)=\sum_{\gamma \in \textrm{Map}(M)\backslash \textrm{Map}(\partial M)} \left| Z_{\rm Vir}(M^{\gamma}) \right|^2 \;,
\label{Z_grav_Vir}
\ee
where the sum is over the mapping class group of the boundary, modulo those elements extending into the bulk, and $M^{\gamma}$ denotes $M$ with the boundary identification twisted by $\gamma$. The central charge is identified with the Brown-Henneaux central charge $c=3/(2G_N)$ \cite{Brown:1986nw} (in units of the AdS radius), and the semiclassical limit $G_N\to 0$ corresponds to $b\to 0$.
For example, when $M$ is a solid torus, $Z_{\rm Vir}$ is the Virasoro vacuum character, and \eqref{Z_grav_Vir} reproduces the sum over the modular images of the vacuum character studied in the earlier literature on 3d gravity.
In the semiclassical limit, the leading behavior of $Z_{\rm Vir}(M)$ for a hyperbolic 3-manifold is expected to be governed by the gravity action evaluated on the hyperbolic metric, and hence by the hyperbolic volume of $M$, as in the Teichm\"uller TQFT.

The structure $|Z_{\rm Vir}|^2$ in \eqref{Z_grav_Vir} is reminiscent of the holomorphic factorization \eqref{Z_factorize} of the complex CS theory. In the complex CS theory, however, the factorization holds only perturbatively, and is in general broken by non-perturbative effects. In the Virasoro TQFT the factorization is built in for each topology, and the failure of factorization comes only from the sum over the mapping class group (and over topologies).

The Virasoro TQFT is closely related to, but not equivalent to, the $\PSL(2, \bR)$ CS theory \cite{Collier:2023fwi}: only the Teichm\"uller component of the moduli space of flat connections is quantized, which ensures that the metric is non-degenerate. In both theories the mapping class group acts on the Hilbert space but is not gauged, whereas in gravity it is part of the gauge symmetry; this is taken care of by the sum over the mapping class group in \eqref{Z_grav_Vir}, after quantization. This is one way to avoid the difficulties of formulating 3d gravity as a CS theory mentioned in Lecture 1 \cite{Witten:2007kt}.

Finally, the Teichm\"uller TQFT and the Virasoro TQFT both come from the quantization of the Teichm\"uller space with the same parameter $b$, and share many ingredients such as the quantum dilogarithm. The two theories are formulated rather differently: the Teichm\"uller TQFT of Andersen and Kashaev is defined as a state integral using special classes of triangulations \cite{Andersen:2011bt,Andersen:2013msa}, while the Virasoro TQFT is formulated in terms of the Virasoro conformal blocks. Nevertheless, the two theories are expected to be equivalent \cite{Collier:2023fwi}. As evidence, it was shown in \cite{Collier:2024mgv} that the two theories give the same partition function for the complement of the figure-eight knot.

\subsection{Four-Dimensional Chern-Simons Theory} \label{subsec.4dCS}

Let us close these lectures with a brief comment on a four-dimensional cousin of the three-dimensional CS theory, the four-dimensional CS theory \cite{Costello:2013zra,Witten:2016spx,Costello:2017dso,Costello:2018gyb,Costello:2019tri}.
We will be very brief here; see \cite{Yamazaki:2025gti} for a short overview and \cite{Costello:2017dso,Costello:2018gyb} for details.

The action of the theory is given by
\be
S[A] = \frac{1}{2\pi \hbar} \int_{\bR^2_{x,y}\times \bC_z} dz \wedge
 \textrm{Tr}\left( A \wedge dA 
 + \frac{2}{3} A\wedge A\wedge A \right) \;.
\label{4dCS}
\ee
More generally, we can replace $\bR^2$ by a two-manifold $\Sigma$, and $\bC_z$ together with the one-form $dz$ by a Riemann surface $C$ together with a meromorphic one-form $\omega$; the choices $C=\bC, \bC^{\times}$ and an elliptic curve (with $\omega=dz$, $dz/z$ and $dz$, respectively) correspond to the rational, trigonometric and elliptic cases.
Because of the factor $dz$, the $dz$-component of the gauge field drops out of the action, and we consider the partial connection $A=A_x dx + A_y dy + A_{\zbar} d\zbar$.
The equations of motion state that the gauge field is flat along $\Sigma$ and holomorphic along $C$, and correspondingly the theory is topological along $\Sigma$ and holomorphic along $C$.

Let us mention a few features of the theory related to the earlier lectures.
Since the action \eqref{4dCS} contains $dz$, it is complex, and the gauge field is naturally $\mathfrak{g}_{\bC}$-valued, namely the gauge group is the complex group $G_{\bC}$. As in Lecture 2, one therefore needs to specify an integration contour for the path integral. This can again be done by regarding the theory as a boundary theory of a partially (topological-holomorphically) twisted five-dimensional maximally supersymmetric Yang-Mills theory \cite{Ashwinkumar:2018tmm} (see also \cite{Costello:2018txb} for a realization from an $\Omega$-deformed six-dimensional theory), much as the 3d CS theory arises from the 4d $\mathcal{N}=4$ SYM in Lecture 3.

The natural observables are the Wilson lines along curves in $\Sigma$, placed at points $z\in C$. Just as the Wilson lines of the 3d CS theory give knot invariants (Lecture 1), the crossing of two Wilson lines at $z_1$ and $z_2$ gives an R-matrix $R(z_1-z_2)$, with the spectral parameter identified with the position along $C$. The topological invariance along $\Sigma$ then implies the Yang-Baxter equation, and a lattice of Wilson lines gives an integrable lattice model.
The underlying algebraic structure, the Yangian in the rational case, can be derived from perturbative Feynman diagram computations.

The 4d theory is also related to the 3d CS theory by a field-theoretic analogue of T-duality: in the trigonometric case $C=\bC^{\times}$, the quantum affine algebra arising from the 4d theory reduces to the quantum group which governs the 3d CS theory and the knot invariants \cite{Yamazaki:2019prm}.
CS-type gauge theories with complex actions and suitable integration contours are therefore relevant to integrable models as well.

\subsection*{Suggested References}

The realization of the complex CS theory from the 6d $(2,0)$ theory is discussed in \cite{Lee:2013ida,Yagi:2013fda,Cordova:2013cea}.
For the 3d--3d correspondence, see the reviews \cite{Dimofte:2014ija,Yamazaki:2026zfh} and the references therein.
For the Teichm\"uller TQFT volume conjecture see \cite{Andersen:2011bt,Aribi:2023dzt,Uemura:2023svw,Aribi:2024weg}. For the quantum Teichm\"uller theory see \cite{Chekhov:1999tn,KashaevQuantization,Teschner:2003at,Teschner:2005bz},
for the Teichm\"uller TQFT see \cite{Andersen:2011bt,Andersen:2013msa,Andersen:2014aoa,Mikhaylov:2017ngi},
and for the Virasoro TQFT see \cite{Collier:2023fwi,Collier:2024mgv}.
For the 4d CS theory see \cite{Costello:2013zra,Witten:2016spx,Costello:2017dso,Costello:2018gyb,Costello:2019tri} and the overview \cite{Yamazaki:2025gti}.

\section*{Acknowledgements}

These lectures were originally prepared for the Summer School on Mathematical Physics, University of Tokyo, Komaba, August 2018.
I would like to thank the organizers and the audience for their useful feedback.
M.Y.\ was supported in part by the World Premier International Research Center Initiative
(WPI), MEXT, Japan; JSPS KAKENHI Grant No.\ 23K25865; JST, Japan (CREST Grant
No.\ JPMJCR26XA, Moonshot R\&D Grant No.\ JPMJMS256E); and IBM-UTokyo sponsored
research.

\section*{Tool Use}

This manuscript was typeset in \LaTeX. Figures were drawn with TikZ and Adobe Illustrator.
While the bulk of these lecture notes was written in 2018 and was published in the proceedings of the Summer School, 
the author has taken the opportunity to revise and expand the notes, and to add new materials, over the years. In the final stages of this project, the author used large language models (Anthropic Claude and OpenAI ChatGPT) in the preparation of these lecture notes, in the following ways:
(i) language editing, grammar and style corrections of the text written by the author;
(ii) checking the manuscript for typos, inconsistencies in notation, and errors in equations and arguments;
(iii) expanding and completing parts of the text based on the author's original lecture notes;
(iv) generating and debugging \LaTeX/TikZ code for some of the figures;
(v) assisting in updating references.
All AI-generated or AI-modified content was reviewed and checked by the author,
who takes full responsibility for the content of these lecture notes.

\appendix

\section{Complex Integrals and Lefschetz Thimbles} \label{app.integrals}

In the complex CS theory the partition function is defined by the path integral \eqref{ZAA}, and
we indicated in Lecture 2 that there is a subtlety in this integral: the choice of the integration contour. To simplify the discussion,
it is useful to start with a 
finite-dimensional integral, instead of an infinite-dimensional integral.
In this appendix we explain the relevant material, following \cite{Witten:2010cx}.

\subsection{Finite-Dimensional Analogue}

Let us consider an integral
\be
I=\int_{\bR} dx \,\, e^{\frac{i}{\hbar} S(x)} \;,
\label{intS}
\ee
where $S(x)$ is a degree $d$ polynomial in $x$ with complex coefficients: 
\be
S(x)=x^d+\sum_{k=0}^{d-1} c_k x^k  \;, \quad c_k \in \mathbb{C} \;.
\ee
We have set the coefficient of the leading term $x^d$ to be $1$, since a change of this coefficient can be 
absorbed by the redefinition of the complex  Planck constant $\hbar$.
When $S(x)$ is cubic in $x$, this is somewhat analogous to the CS theory,
whose Lagrangian is cubic in the gauge field.

We can do a perturbative analysis for the integral in the semiclassical limit $\hbar\to 0$.
This is a finite-dimensional analog of the Feynman diagram computation. One starts with a
solution of the saddle point equation
\be
\frac{dS(x)}{dx}\Bigg|_{x=x_{\alpha}} = 0 \;.
\ee
Let us assume that the second derivative at this saddle point is non-zero, 
$S''(x_{\alpha})\ne 0$, which is the case for a generic choice of the polynomial $S(x)$.
Writing $x=x_{\alpha}+y$, we can expand the integrand as
\be
I& \sim \int dy \,\, e^{\frac{i}{\hbar} \left[ S(x_{\alpha}) + \frac{1}{2}  S''(x_{\alpha})y^2+ \frac{1}{6}  S'''(x_{\alpha})y^3 +\dots \right] } \\
& =e^{\frac{i}{\hbar}  S(x_{\alpha}) } \int dy \,\, e^{\frac{i}{2\hbar} S''(x_{\alpha})y^2 }
 \left(1+ \frac{i}{6\hbar}  S'''(x_{\alpha})y^3 +\frac{i}{24\hbar}  S''''(x_{\alpha})y^4 -\frac{1}{72\hbar^2}  S'''(x_{\alpha})^2 y^6 +\dots \right) \\
 &= e^{\frac{i}{\hbar}  S(x_{\alpha}) } \sqrt{\frac{2\pi i \hbar}{S''(x_{\alpha})}} \Big(1+ O(\hbar) \Big)
 \;.
\label{I_pert}
\ee
Since $y$ scales as $\hbar^{1/2}$ in the Gaussian integral, each term can be evaluated as a Gaussian integral, and we obtain 
a power series in the Planck constant $\hbar$. This expansion should be compared with \eqref{Zpert}.

Such a perturbative analysis is not enough if one is interested in the full non-perturbative
value of the integral.
For this purpose one has to make sense of the integral \eqref{intS}.
In fact, for general coefficients $c_k$ and a general complex $\hbar$, the integral \eqref{intS} 
is not even convergent.

One way to make sense of this is to complexify the integration variable,
and integrate along a real one-dimensional cycle $\Gamma$ in the complex plane,
coming in from infinity and going off to infinity:
\be
I_{\Gamma}=\int_{\Gamma\subset \mathbb{C}} dx \, e^{\frac{i}{\hbar} S(x)} \;.
\label{intSGamma}
\ee
The polynomial $S(x)$ is now regarded as a holomorphic function of $x\in \bC$.

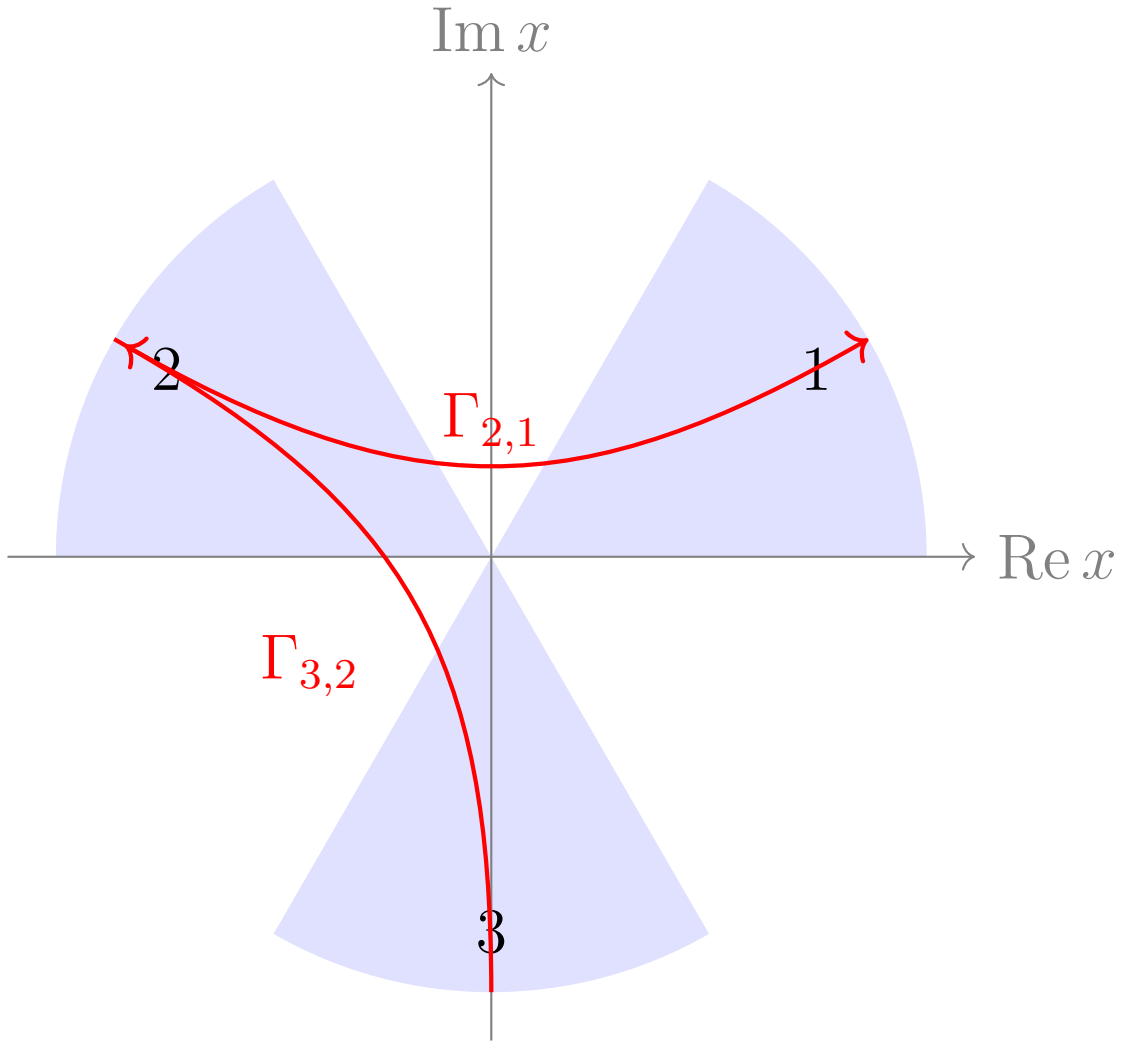
\begin{figure}[htbp]
\centering
\begin{tikzpicture}[scale=1.6]
\foreach \c/\l in {30/1, 150/2, 270/3} {
  \fill[blue!12] (0,0) -- (\c-30:1.8) arc (\c-30:\c+30:1.8) -- cycle;
  \node at (\c:1.55) {$\l$};
}
\draw[->,gray] (-2,0) -- (2,0) node[right] {$\textrm{Re}\, x$};
\draw[->,gray] (0,-2) -- (0,2) node[above] {$\textrm{Im}\, x$};
\draw[thick,red,->] (150:1.8) .. controls (150:0.4) and (30:0.4) .. (30:1.8);
\node[red] at (0,0.55) {$\Gamma_{2,1}$};
\draw[thick,red,->] (270:1.8) .. controls (270:0.4) and (150:0.4) .. (150:1.75);
\node[red] at (-0.75,-0.45) {$\Gamma_{3,2}$};
\end{tikzpicture}
\caption{The asymptotic regions (shaded) where the integral \eqref{intSGamma} converges, for $d=3$ and $\hbar>0$. Convergent integration contours, such as $\Gamma_{2,1}$ and $\Gamma_{3,2}$, come in from one of these regions and go off to another. This picture rotates when we rotate the phase of 
the complex Planck constant $\hbar$.}
\label{fig.contour}
\end{figure}

Of course, the integral  $I_{\Gamma}$ depends on the choice of the integration contour.
For the convergence of the integral, the contour should go to infinity in the regions where $\textrm{Re}(i x^d/\hbar)\to -\infty$.
When the degree of the polynomial is $d$ we have $d$ such asymptotic regions at infinity, 
which we label by $i=1,2,\ldots, d$ in a counterclockwise manner (see Figure \ref{fig.contour}).
We can then choose an integration contour $\Gamma_{i,j}$ (with $1\le i,j\le d$ and $i\ne j$) where we come in from the asymptotic region $i$ and then go off to the asymptotic region $j$. Once we specify the pair $(i,j)$, the answer
$I_{\Gamma_{i,j}}$ is unique thanks to Cauchy's theorem.

Since we have the relations $I_{\Gamma_{j,i}}=-I_{\Gamma_{i,j}}$
and $I_{\Gamma_{i,j}}+I_{\Gamma_{j,k}}=I_{\Gamma_{i,k}}$ (again by Cauchy's theorem),
one finds that the independent answers are given by $I_{\Gamma_{i,i+1}}$ (with $1\le i\le d-1$),
and there are $d-1$ of them. Any other convergent contour can be 
written as $[\Gamma]=\sum_{i=1}^{d-1} c_i [\Gamma_{i,i+1}]$ with integer $c_i$, where
$[\Gamma]$ denotes the (relative) homology class represented by the contour $\Gamma$.

The answer is therefore not unique.
In some special situations there is a canonical choice for the integration contour,
for example by imposing some reality properties, or by deforming the real axis only infinitesimally at infinity 
for convergence. In general, however, there is no unique choice, and such a choice 
is needed for a full non-perturbative definition of the integral.

\subsection{Lefschetz Thimbles}

While the discussion so far exhausts the non-perturbative
ambiguities in the integral \eqref{intS},
it obscures the connection with the semiclassical
perturbative analysis.
A better basis of integration contours is provided by the {\it Lefschetz thimbles},
which we now explain.\footnote{The name comes from the Picard-Lefschetz theory, where the thimble is a disk-like cycle whose boundary is a ``vanishing cycle''; its shape resembles a thimble used in sewing.}

Suppose that the polynomial $S(x)$ is generic, so that 
its saddle points (solutions $x=x_\alpha$ to $dS(x)/dx|_{x=x_\alpha}=0$) are all non-degenerate.
Since $S'(x)$ is a polynomial of degree $d-1$, we have $d-1$ such saddle points, 
which we label by $\alpha=1, \dots, d-1$.

The idea is to regard the real part of the exponent
\be
h(x,\overline{x}) =\textrm{Re}\left[ \frac{i S(x)}{\hbar} \right]\;
\label{h_Morse}
\ee
as a Morse function on the complex $x$-plane, and consider its downward gradient flow.
Recall that in Morse theory, for a manifold with coordinates $x^i$
with a Riemannian metric $g_{ij}$, and a function $h(x)$, the downward gradient flow equation reads
\be
\frac{dx^i(t)}{dt}&=-g^{ij} \frac{\partial h(x)}{\partial x^j} \;.
\ee
Along the flow the value of the Morse function decreases:
\be
\frac{d h(x(t))}{dt} =\frac{\partial h(x)}{\partial x^i} \frac{d x^i(t)}{dt} = -g_{ij} \frac{d x^i(t)}{dt} \frac{d x^j(t)}{dt} \le 0 \;,
\ee
since the metric $g_{ij}$ is positive-definite. The equality holds
only when $d x^i(t)/dt=0$ for all $i$, namely when we are located at one of the critical points of $h$.

In our case we choose the flat metric $ds^2=|dx|^2$ on the complex plane. The flow equation then reads
\be
\frac{dx(t)}{dt}= -2\frac{\partial h}{\partial \xbar} = -\overline{\left(\frac{i}{\hbar}\frac{dS(x)}{dx}\right)} \;,
\label{flow_eq}
\ee
and we can directly verify
\be
\frac{d}{dt} \left(\frac{iS(x(t))}{\hbar} \right)= \frac{i}{\hbar}\frac{dS}{dx} \frac{dx(t)}{dt} = - \left| \frac{dx(t)}{dt} \right|^2 \;.
\ee
The real part of this equation shows that $h$ decreases monotonically along the flow, and the equality holds if and only if $dx/dt=0$, namely
when we are at a saddle point of $S(x)$. Thus the critical points of $h$ coincide with the saddle points of $S(x)$; this is because the Morse function \eqref{h_Morse} is the real part of a holomorphic function.
The imaginary part of the equation shows that 
$\textrm{Im}(iS(x)/\hbar)$, namely the phase of the integrand, is constant along the flow.\footnote{This property is useful for practical numerical evaluations of the integral, since it alleviates the 
sign problem: the oscillating phase of the integrand leads to large cancellations, which make numerical computations difficult.}

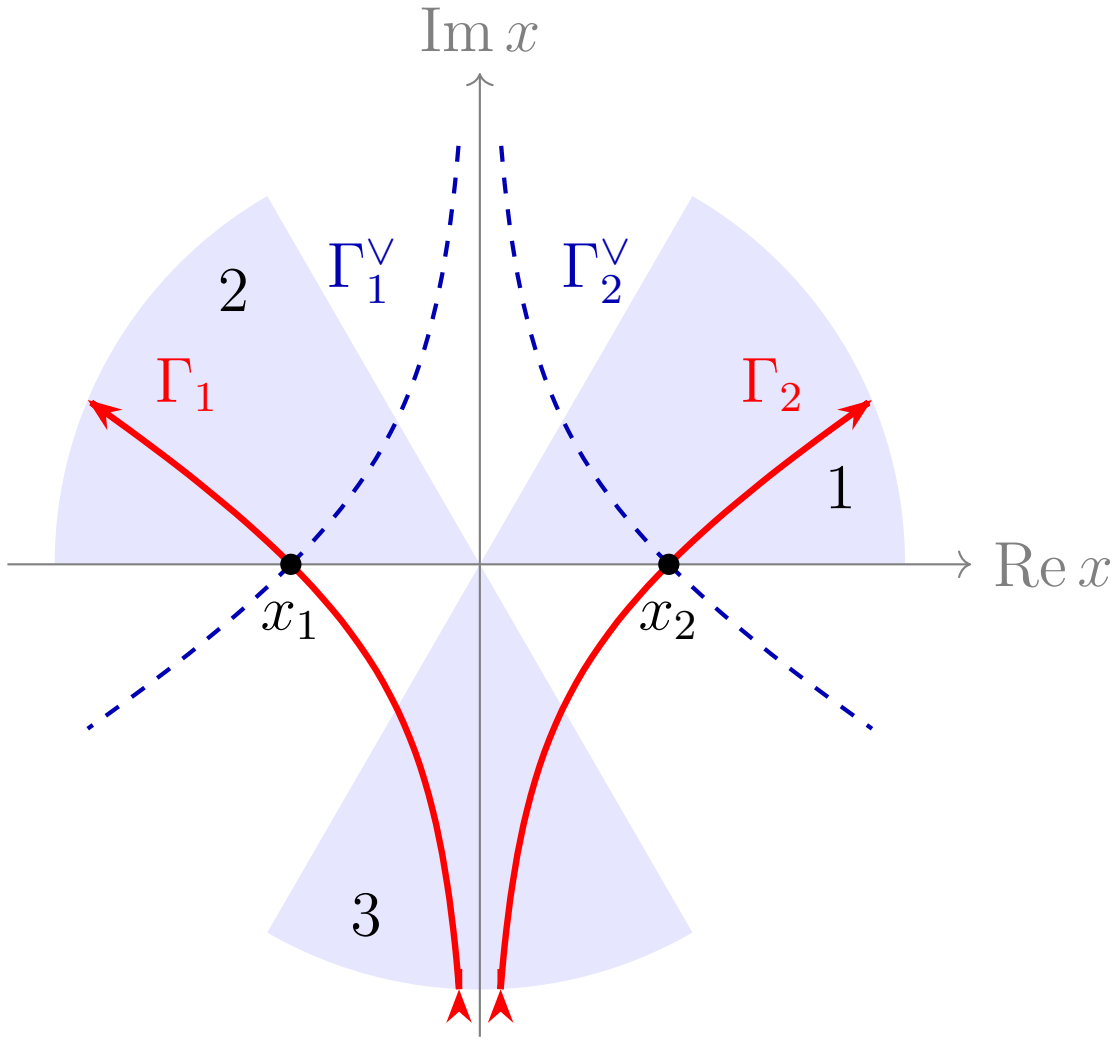
\begin{figure}[htbp]
\centering
\begin{tikzpicture}[scale=1.25]
\foreach \c/\l in {30/1, 150/2, 270/3} {
  \fill[blue!10] (0,0) -- (\c-30:2.25) arc (\c-30:\c+30:2.25) -- cycle;
  \node at (\c-18:1.95) {$\l$};
}
\draw[->,gray] (-2.5,0) -- (2.6,0) node[right] {$\textrm{Re}\, x$};
\draw[->,gray] (0,-2.5) -- (0,2.6) node[above] {$\textrm{Im}\, x$};
\draw[very thick,red,-{Stealth[length=2.2mm]}] (1.001,0.001) -- (1.058,0.057) -- (1.116,0.112) -- (1.175,0.166) -- (1.234,0.219) -- (1.295,0.272) -- (1.356,0.323) -- (1.418,0.374) -- (1.480,0.425) -- (1.542,0.475) -- (1.605,0.524) -- (1.669,0.573) -- (1.733,0.621) -- (1.797,0.669) -- (1.861,0.716) -- (1.926,0.763) -- (1.991,0.810) -- (2.056,0.856) -- (2.075,0.870);
\draw[very thick,red,-{Stealth[length=2.2mm]}] (0.999,-0.001) -- (0.943,-0.058) -- (0.888,-0.116) -- (0.835,-0.176) -- (0.783,-0.236) -- (0.732,-0.298) -- (0.684,-0.362) -- (0.637,-0.427) -- (0.592,-0.493) -- (0.549,-0.560) -- (0.509,-0.629) -- (0.471,-0.700) -- (0.435,-0.771) -- (0.402,-0.844) -- (0.371,-0.918) -- (0.342,-0.993) -- (0.316,-1.068) -- (0.292,-1.145) -- (0.270,-1.221) -- (0.250,-1.299) -- (0.231,-1.377) -- (0.215,-1.455) -- (0.199,-1.534) -- (0.186,-1.612) -- (0.173,-1.691) -- (0.161,-1.770) -- (0.151,-1.850) -- (0.141,-1.929) -- (0.132,-2.009) -- (0.124,-2.088) -- (0.117,-2.168) -- (0.110,-2.248) -- (0.110,-2.248);
\draw[thick,blue!70!black,dashed] (1.001,-0.001) -- (1.058,-0.057) -- (1.116,-0.112) -- (1.175,-0.166) -- (1.234,-0.219) -- (1.295,-0.272) -- (1.356,-0.323) -- (1.418,-0.374) -- (1.480,-0.425) -- (1.542,-0.475) -- (1.605,-0.524) -- (1.669,-0.573) -- (1.733,-0.621) -- (1.797,-0.669) -- (1.861,-0.716) -- (1.926,-0.763) -- (1.991,-0.810) -- (2.056,-0.856) -- (2.075,-0.870);
\draw[thick,blue!70!black,dashed] (0.999,0.001) -- (0.943,0.058) -- (0.888,0.116) -- (0.835,0.176) -- (0.783,0.236) -- (0.732,0.298) -- (0.684,0.362) -- (0.637,0.427) -- (0.592,0.493) -- (0.549,0.560) -- (0.509,0.629) -- (0.471,0.700) -- (0.435,0.771) -- (0.402,0.844) -- (0.371,0.918) -- (0.342,0.993) -- (0.316,1.068) -- (0.292,1.145) -- (0.270,1.221) -- (0.250,1.299) -- (0.231,1.377) -- (0.215,1.455) -- (0.199,1.534) -- (0.186,1.612) -- (0.173,1.691) -- (0.161,1.770) -- (0.151,1.850) -- (0.141,1.929) -- (0.132,2.009) -- (0.124,2.088) -- (0.117,2.168) -- (0.110,2.248) -- (0.110,2.248);
\draw[very thick,red,-{Stealth[length=2.2mm]}] (-1.001,0.001) -- (-1.058,0.057) -- (-1.116,0.112) -- (-1.175,0.166) -- (-1.234,0.219) -- (-1.295,0.272) -- (-1.356,0.323) -- (-1.418,0.374) -- (-1.480,0.425) -- (-1.542,0.475) -- (-1.605,0.524) -- (-1.669,0.573) -- (-1.733,0.621) -- (-1.797,0.669) -- (-1.861,0.716) -- (-1.926,0.763) -- (-1.991,0.810) -- (-2.056,0.856) -- (-2.075,0.870);
\draw[very thick,red,-{Stealth[length=2.2mm]}] (-0.999,-0.001) -- (-0.943,-0.058) -- (-0.888,-0.116) -- (-0.835,-0.176) -- (-0.783,-0.236) -- (-0.732,-0.298) -- (-0.684,-0.362) -- (-0.637,-0.427) -- (-0.592,-0.493) -- (-0.549,-0.560) -- (-0.509,-0.629) -- (-0.471,-0.700) -- (-0.435,-0.771) -- (-0.402,-0.844) -- (-0.371,-0.918) -- (-0.342,-0.993) -- (-0.316,-1.068) -- (-0.292,-1.145) -- (-0.270,-1.221) -- (-0.250,-1.299) -- (-0.231,-1.377) -- (-0.215,-1.455) -- (-0.199,-1.534) -- (-0.186,-1.612) -- (-0.173,-1.691) -- (-0.161,-1.770) -- (-0.151,-1.850) -- (-0.141,-1.929) -- (-0.132,-2.009) -- (-0.124,-2.088) -- (-0.117,-2.168) -- (-0.110,-2.248) -- (-0.110,-2.248);
\draw[thick,blue!70!black,dashed] (-1.001,-0.001) -- (-1.058,-0.057) -- (-1.116,-0.112) -- (-1.175,-0.166) -- (-1.234,-0.219) -- (-1.295,-0.272) -- (-1.356,-0.323) -- (-1.418,-0.374) -- (-1.480,-0.425) -- (-1.542,-0.475) -- (-1.605,-0.524) -- (-1.669,-0.573) -- (-1.733,-0.621) -- (-1.797,-0.669) -- (-1.861,-0.716) -- (-1.926,-0.763) -- (-1.991,-0.810) -- (-2.056,-0.856) -- (-2.075,-0.870);
\draw[thick,blue!70!black,dashed] (-0.999,0.001) -- (-0.943,0.058) -- (-0.888,0.116) -- (-0.835,0.176) -- (-0.783,0.236) -- (-0.732,0.298) -- (-0.684,0.362) -- (-0.637,0.427) -- (-0.592,0.493) -- (-0.549,0.560) -- (-0.509,0.629) -- (-0.471,0.700) -- (-0.435,0.771) -- (-0.402,0.844) -- (-0.371,0.918) -- (-0.342,0.993) -- (-0.316,1.068) -- (-0.292,1.145) -- (-0.270,1.221) -- (-0.250,1.299) -- (-0.231,1.377) -- (-0.215,1.455) -- (-0.199,1.534) -- (-0.186,1.612) -- (-0.173,1.691) -- (-0.161,1.770) -- (-0.151,1.850) -- (-0.141,1.929) -- (-0.132,2.009) -- (-0.124,2.088) -- (-0.117,2.168) -- (-0.110,2.248) -- (-0.110,2.248);
\fill (1,0) circle (1.6pt) node[below=3pt] {$x_2$};
\fill (-1,0) circle (1.6pt) node[below=3pt] {$x_1$};
\node[red] at (1.55,0.95) {$\Gamma_2$};
\node[red] at (-1.55,0.95) {$\Gamma_1$};
\node[blue!70!black] at (0.62,1.55) {$\Gamma^{\vee}_2$};
\node[blue!70!black] at (-0.62,1.55) {$\Gamma^{\vee}_1$};
\end{tikzpicture}
\caption{Lefschetz thimbles for $S(x)=x^3/3-x$ and $\hbar=1$, obtained by numerically solving the flow equation \eqref{flow_eq}. The saddle points are $x_1=-1$ and $x_2=1$. The thimbles $\Gamma_{1}, \Gamma_2$ (solid) consist of the downward flow lines starting from the saddle points, with the arrows indicating the direction of the flow; they end in the asymptotic regions (shaded) where the integral converges. The dual thimbles $\Gamma^{\vee}_1, \Gamma^{\vee}_2$ (dashed) consist of the upward flow lines, and go off to infinity outside the shaded regions. Each thimble intersects only its own dual thimble, at the saddle point. The real axis intersects each of $\Gamma^{\vee}_1$ and $\Gamma^{\vee}_2$ once, and hence is equivalent to $\Gamma_1+\Gamma_2$ in the homology (for suitable orientations of $\Gamma_1, \Gamma_2$).}
\label{fig.thimble}
\end{figure}

The {\it Lefschetz thimble} $\Gamma_{\alpha}$ associated with the saddle point $x_\alpha$ is defined to be the union of all the flow lines which start from $x_{\alpha}$, namely the set of points $x(0)$ for the solutions of \eqref{flow_eq} with the boundary condition $x(t)\to x_\alpha$ as $t\to -\infty$ (see Figure \ref{fig.thimble} for an example).
Note that the thimble is unchanged if we rescale the time variable $t$, or the Morse function $h$, by a positive number.

Suppose that we choose the coefficients of $S(x)$
to be generic, so that the flow from the saddle point $x_\alpha$ does not run into any other saddle point $x_\beta$.\footnote{When this happens the Lefschetz thimbles jump, and we need to take into account the Stokes phenomenon, see below.}
Then the flow should run off to infinity. Since $h$
strictly decreases along the flow, the thimble goes off to the asymptotic regions 
where $h\to -\infty$, and hence the integral 
\be
I_{\Gamma_{\alpha}}=
\int_{\Gamma_{\alpha}}  dx \,\,e^{\frac{iS(x)}{\hbar}} 
\ee
is always convergent.\footnote{More generally, consider the 
$n$-variable case $x_1, \dots, x_n$ with the action $iS(x_1, \dots, x_n)$ which is locally written around a non-degenerate saddle point (which we take to be at the origin for simplicity) as
$iS(x_1, \dots, x_n)/\hbar \sim (\textrm{constant})+ \sum_{i=1}^n x_i^2$. We then have
$h\sim (\textrm{constant})+ \sum_{i=1}^n \left((\textrm{Re}\, x_i)^2-(\textrm{Im}\, x_i)^2\right)$,
and hence $h$ has the same number $n$ of positive and negative directions (namely the Morse index of the saddle point is $n$). Since the dimension of the thimble is the same as the Morse index, we learn that
the thimble defines a middle-dimensional cycle in $\bC^n$, as appropriate for an integration cycle.}
Moreover, since the maximal value of $h$ on the thimble
is attained at $x=x_{\alpha}$, the integral is dominated by the neighborhood of $x_{\alpha}$ as $\hbar\to 0$,
and its asymptotic expansion is the perturbative expansion \eqref{I_pert} around the saddle point $x_{\alpha}$:
\be
I_{\Gamma_{\alpha}} \sim \exp\left(\frac{iS(x_{\alpha})}{\hbar} \right)  \times (\textrm{perturbative corrections}) \;.
\ee
In this way, Lefschetz thimbles make manifest the connection with the semiclassical expansion.

Just as the contours $\Gamma_{i,i+1}$ provide a basis of the convergent integration contours,
so do the Lefschetz thimbles $\Gamma_{\alpha}$ (note that in both cases we have $d-1$ independent contours).
This means that any convergent integration contour $\Gamma$ can be expanded inside the homology 
as 
\be
\Gamma=\sum_{\alpha} n_{\alpha} \Gamma_{\alpha} \;, \quad n_{\alpha} \in \bZ \;.
\label{Gamma_expand}
\ee
Given $\Gamma$, we can extract the integers $n_{\alpha}$ as follows.
By inverting the direction of the flow (namely by sending $t$ to $-t$ in \eqref{flow_eq}),
we can define the dual Lefschetz thimble $\Gamma^{\vee}_{\alpha}$ from the saddle point $\alpha$.
Since $h$ decreases along the thimble and increases along the dual thimble, a point in $\Gamma_{\alpha}\cap \Gamma^{\vee}_{\beta}$ lies on a flow line coming from $\alpha$ and, by the uniqueness of the flow, this flow line continues to $\beta$. For $\alpha=\beta$ the only such point is the saddle point itself. For $\alpha\neq \beta$ the intersection would require a flow line connecting two different saddle points. Monotonicity of $h$ alone does not exclude this. However, such connecting flow lines exist only for special values of the parameters (the Stokes walls discussed below), and here we choose a generic phase of $\hbar$ so that there are none.
The intersection numbers between the thimbles and the dual thimbles are therefore given by
\be
\langle \Gamma_{\alpha}, \Gamma^{\vee}_{\beta} \rangle=\delta_{\alpha, \beta} \;,
\ee
(with a suitable choice of orientations), and from \eqref{Gamma_expand} we find
\be
n_{\alpha}=\langle \Gamma, \Gamma^{\vee}_{\alpha} \rangle \;.
\ee
We therefore obtain
\be
I_{\Gamma}=\sum_{\alpha} n_{\alpha} I_{\Gamma_{\alpha}} \;,
\ee
which is the finite-dimensional counterpart of the trans-series expansion \eqref{transseries}.

When we vary the parameters, such as the phase of $\hbar$, it can happen that the flow from $x_{\alpha}$ hits another saddle point $x_{\beta}$.
Since $\textrm{Im}(iS/\hbar)$ is constant along the flow, this can happen only when $\textrm{Im}(iS(x_\alpha)/\hbar)=\textrm{Im}(iS(x_\beta)/\hbar)$.
When we cross such a ``Stokes ray'', the thimble jumps as $\Gamma_{\alpha}\to \Gamma'_{\alpha}=\Gamma_{\alpha}+ m_{\alpha\beta}\Gamma_{\beta}$, where $m_{\alpha\beta}$ is the signed count of the flow lines connecting $x_{\alpha}$ and $x_{\beta}$ ($m_{\alpha\beta}=\pm 1$ when there is a single such flow line). For a fixed cycle $\Gamma=n_{\alpha}\Gamma_{\alpha}+n_{\beta}\Gamma_{\beta}+\cdots$ we then have $\Gamma=n_{\alpha}\Gamma'_{\alpha}+(n_{\beta}-m_{\alpha\beta}n_{\alpha})\Gamma_{\beta}+\cdots$. In other words, when the thimble $\Gamma_{\alpha}$ jumps, it is the coefficient $n_{\beta}$ that jumps, in such a way that the integral $I_{\Gamma}$ itself is continuous.
This is the Stokes phenomenon, and any serious study of resurgence requires an understanding of it.

\subsection{Multi-Valued Actions} \label{subsec.multivalued}

In the CS theory the action is multi-valued, as discussed in section \ref{subsec.contours}. Let us see how the discussion above is modified in such a situation, in a simple finite-dimensional example \cite{Witten:2010cx}.
Consider the integral over a circle
\be
I_n=\int_{0}^{2\pi} d\theta\,\, e^{i S(\theta)} \;, \quad S(\theta)=n \theta -\lambda \sin\theta \;,
\label{Bessel_int}
\ee
with $\lambda>0$ and integer $n$. This is Bessel's integral, and we have $I_n=2\pi J_{n}(\lambda)$.
For a complex $\nu$ we write $S(\theta)=\nu \theta -\lambda \sin\theta$. The action is multi-valued on the circle, $S(\theta+2\pi)=S(\theta)+2\pi \nu$, and the integrand is single-valued only for integer $\nu$. The parameter $\nu$ plays the role of the level $k$ of the CS theory.
The integral over the fixed segment, $I_{\rm seg}(\nu):=\int_0^{2\pi}d\theta\, e^{iS(\theta)}$, is already an entire function of $\nu$ with $I_{\rm seg}(n)=I_n$. What we need to decide is therefore which holomorphic interpolation of the integer-level data $I_n$ to take. We will see that the choice of an integration cycle selects one.

As before we complexify the variable $\theta$. The complexification of the circle is $\bC/2\pi \bZ\simeq \bC^{\times}$, on which $S$ is still multi-valued. We therefore work on its universal cover, namely the complex $\theta$-plane without the identification $\theta\sim \theta+2\pi$. The saddle points are the solutions to $\cos\theta=\nu/\lambda$, namely
\be
\theta_{(\pm, m)}=\pm \theta_{*}+2\pi m \;, \quad \theta_{*}=\arccos(\nu/\lambda) \;, \quad m\in \bZ \;,
\ee
and each saddle point $\pm \theta_*$ on the circle lifts to infinitely many saddle points on the cover.
We assume $\nu\neq \pm \lambda$. For $\nu=\pm\lambda$ we have $S''=0$ at the saddle points, and the two saddle points $\pm\theta_*$ coalesce, so that the usual thimble expansion labeled by $(\pm, m)$ does not apply.
The thimbles are related by translation, $\Gamma_{(\pm, m)}=\Gamma_{(\pm, 0)}+2\pi m$, and hence
\be
I_{\Gamma_{(\pm, m)}}=e^{2\pi i \nu m}\, I_{\Gamma_{(\pm, 0)}} \;.
\ee

What about the integration cycle? The original contour $[0, 2\pi]$ is a closed cycle on the circle, but its lift to the cover is a segment with two endpoints, and is not a cycle.
We can however complete it into a cycle by attaching two vertical half-lines:
\be
\Gamma=(-i\infty \to 0) \cup [0, 2\pi] \cup (2\pi \to 2\pi-i\infty) \;.
\ee
The integral converges along the half-lines, since for $\theta=x+iy$ we have $\textrm{Re}(iS)=\lambda \cos x \sinh y -(\textrm{Re}\,\nu)\, y-(\textrm{Im}\,\nu)\, x\to -\infty$ as $y\to -\infty$ with $\cos x=1$.
The integral $I_{\Gamma}(\nu)$ is therefore another entire function of $\nu$.
For integer $\nu=n$ the integrand is periodic, and the contributions from the two half-lines (which are related by the translation by $2\pi$, with opposite orientations) cancel; we therefore have $I_{\Gamma}(n)=I_n$. For non-integer $\nu$ they do not cancel, so $I_{\Gamma}(\nu)$ and $I_{\rm seg}(\nu)$ are two different interpolations of the same integer-level data. The function $I_{\Gamma}(\nu)$ is closely related to the Schl\"afli integral representation of the Bessel function.

Choosing a different lifted cycle selects yet another interpolation: the translated cycle $\Gamma+2\pi m$ gives $e^{2\pi i \nu m} I_{\Gamma}$, which agrees with $I_{\Gamma}$ for integer $\nu$ but not otherwise. More generally, we could take any integer combination of such cycles whose coefficients sum to one. 
Expanding $\Gamma=\sum_{\pm, m} n_{(\pm, m)} \Gamma_{(\pm, m)}$ into thimbles, we obtain
\be
I_{\Gamma}=\sum_{\pm} \left( \sum_{m\in \bZ} n_{(\pm, m)} \, e^{2\pi i \nu m}\right) I_{\Gamma_{(\pm, 0)}} \;,
\ee
where the coefficients are integer combinations of the phases $e^{2\pi i \nu m}$. This has the same structure as \eqref{Z_lift} for the CS theory.

\subsection{Complexification} \label{subsec.complexification}

We need one more ingredient for a proper discussion of complex CS theory.
Instead of the integral \eqref{intS} let us consider an integral, 
now over the complex plane:
\be
I=\int_{\bC} dz\, d\zbar \,\, e^{\frac{i}{\hbar} S(z)+ \frac{i}{\bhbar} \widetilde{S}(\zbar)} \;,
\label{intS_c}
\ee
where $S$ and $\widetilde{S}$ are polynomials.
This is a closer analog of the path integral for the complex CS theory \eqref{ZAA},
where the gauge field $\mathcal{A}$ is already complex before discussing the issue of 
integration contours, and the action is a sum of holomorphic and anti-holomorphic pieces.

The integrand of \eqref{intS_c} is not holomorphic in $z$, and we cannot directly apply the discussion above. What we should do is again to complexify the variables.
This may sound confusing at first, since the variables $z, \zbar$ are already complex,
but there is no problem: we simply complexify the complex variables, 
and take $z$ and $\ztil$ to be two independent complex variables.
Note that $\ztil$ is not the complex conjugate $\zbar$ of $z$.
The non-perturbative definition of the integral is now 
\be
I_{\Gamma}=\int_{\Gamma\subset \mathbb{C}^2} dz\, d\ztil\,\, e^{\frac{i}{\hbar} S(z)+ \frac{i}{\bhbar} \widetilde{S}(\ztil)} \;,
\label{intS_c_Gamma}
\ee
where $\Gamma$ is a middle-dimensional (namely real two-dimensional) integration cycle in $\mathbb{C}^2$ spanned by $z, \ztil$.
The original integral \eqref{intS_c} corresponds to the choice $\Gamma=\{ \ztil=\zbar\}$, provided that the integral converges.

Since the exponent is the sum of a holomorphic function of $z$ and a holomorphic function of $\ztil$, the Morse function 
$h=\textrm{Re}(iS(z)/\hbar)+\textrm{Re}(i\widetilde{S}(\ztil)/\bhbar)$ is a sum, and the flow equations for $z$ and $\ztil$ decouple.
The saddle points are pairs $(\alpha, \widetilde{\beta})$ of the saddle points of $S$ and $\widetilde{S}$, and the 
Lefschetz thimbles are products $\Gamma_{\alpha}\times \widetilde{\Gamma}_{\widetilde{\beta}}$.
We therefore have
\be
I_{\Gamma}=\sum_{\alpha, \widetilde{\beta}} n_{\alpha, \widetilde{\beta}} \, I_{\Gamma_{\alpha}} \, \widetilde{I}_{\widetilde{\Gamma}_{\widetilde{\beta}}} \;,
\ee
where each term factorizes into the holomorphic and the anti-holomorphic pieces. However, the integers $n_{\alpha, \widetilde{\beta}}$ in general do not factorize as $n_{\alpha, \widetilde{\beta}}=n_{\alpha}\, \widetilde{n}_{\widetilde{\beta}}$,
and hence the full answer $I_{\Gamma}$ does not factorize. This is the finite-dimensional counterpart of the statement in Lecture 2 that the holomorphic factorization of the complex CS theory, which holds perturbatively, is in general broken non-perturbatively (see \eqref{Z_block}).

\bibliographystyle{nb}
\bibliography{CS_review}

\end{CJK*}  %

\end{document}